\documentclass[a4paper,11pt]{article}

\usepackage[T1]{fontenc}
\usepackage[utf8]{inputenc}
\usepackage{fullpage}
\usepackage{times}
\usepackage{microtype}
\usepackage{amsmath,amssymb,amsthm,mathtools}
\usepackage{booktabs}
\usepackage{float}
\usepackage{enumitem}
\usepackage[small]{caption}
\usepackage{authblk}
\usepackage{natbib}
\usepackage[hidelinks]{hyperref}
\usepackage[capitalize,nameinlink]{cleveref}
\usepackage{xcolor}
\usepackage{algorithm,algorithmic}
\usepackage{tikz}

\newtheorem{theorem}{Theorem}[section]

\newtheorem{proposition}[theorem]{Proposition}
\newtheorem{lemma}[theorem]{Lemma}

\theoremstyle{definition}
\newtheorem{definition}[theorem]{Definition}
\newtheorem{example}[theorem]{Example}

\newcommand{\one}{\mathbf{1}}

\allowdisplaybreaks
\title{\bf Online Fair Division of Mixed Manna with Predictions}

\author[1]{Nicholas Teh}
\affil[1]{University of Oxford, UK}

\date{}

\begin{document}

\maketitle

\begin{abstract}
In many applications, from content moderation to data labeling, items must be allocated as they arrive and may be goods for some agents but chores for others. We study which predictions allow online algorithms to allocate such mixed manna fairly, and what can be guaranteed if the predictions are wrong. We show that each agent's net value, i.e., her total value of goods minus her total cost of chores, suffices for proportionality up to one item (PROP1) and, for two agents, envy-freeness up to one item (EF1). However, if the arrivals can react to earlier decisions, any algorithm that is fair when the predicted net values are correct may leave some agent with almost none of her proportional share when they are wrong, even if all items are tiny. In contrast, given predictions of both totals, there is an algorithm that guarantees PROP1 on goods and on chores separately, up to an arbitrarily small amount, if the predictions are correct, and leaves each agent at most $\tilde O(\sqrt T)$ short of her proportional share on $T$ items with values in $[-1,1]$, however wrong they are. Finally, even if both totals are known, combining this separate fairness with fairness on all items together comes at a price: exactly half an item for two agents with identical valuations, and almost an entire item for many agents.
\end{abstract}

\section{Introduction}

Allocating resources and tasks fairly among agents with possibly differing preferences is a fundamental problem in society, with applications ranging from sharing computing resources in the cloud \citep{BeiLiLu22} to distributing content moderation tasks among reviewers \citep{AllouahKrZh23} to assigning data labeling tasks to annotators. In many of these applications, items arrive one at a time and must be allocated immediately and irrevocably. Agents may also disagree on whether an item is desirable: a labeling task in a specialized domain may be quick and rewarding for an expert annotator but tedious for a novice. Items that may be goods for some agents and chores for others are known as \emph{mixed manna} \citep{BogomolnaiaMoSa17,AzizCaIg22}.

Ideally, every agent likes her bundle at least as much as that of any other agent, a property known as \emph{envy-freeness} \citep{Foley67,Varian74}. With indivisible items, this cannot always be achieved: if a single chore is given to one of two agents, its recipient envies the other. A natural relaxation is \emph{envy-freeness up to one item (EF1)} \citep{LiptonMaMo04,Budish11}, which requires that any envy toward another agent can be eliminated by removing a good from the latter's bundle or a chore from her own. Similarly, \emph{proportionality up to one item (PROP1)} \citep{ConitzerFrSh17} requires that each of the $n$ agents receives at least her \emph{proportional share}, i.e., $1/n$ of her value for all items, after adding a good to her bundle or removing a chore from it. \citet{AzizCaIg22} extended both notions to mixed manna and showed that EF1 allocations always exist offline.

Online, however, no deterministic algorithm can guarantee EF1 or PROP1 without information about the future, even for two agents and only goods \citep{BenadeKaPr18,NeohPeTe26}. Yet the future is rarely completely unknown in practice: a platform can, for example, use past data to predict each annotator's total value for the next day. In the spirit of learning-augmented algorithms \citep{LykourisVa21,PurohitSvKu18,MitzenmacherVa22}, \citet{NeohPeTe26} asked which information makes fair online allocation possible. For goods, they showed that knowing each agent's total value suffices for PROP1 with any number of agents and for EF1 with two agents, and that knowing the multiset of each agent's values (\emph{frequency predictions}) suffices for every share-based guarantee that is achievable offline. Later work refined this picture for goods \citep{NeohTe26gaps,NeohTe26freq,Teh27} and for chores \citep{ChenTa26}, but not for mixed manna. Which predictions allow us to allocate mixed manna fairly online?

When goods and chores are mixed, they can cancel out, which raises three issues. First, there is no longer a single total to predict: an agent's total value of goods, her total cost of chores, and their difference, which we call her \emph{net value}, all carry different information. Second, wrong predictions can do more harm. If only goods arrive, the part of their total that is still to come can only shrink. For a net value, this part may never shrink, especially if the arrivals react to earlier decisions, as in performative prediction \citep{PerdomoZrMe20}. We call the amount by which an agent falls short of her proportional share her \emph{loss}, and say that predictions can be \emph{trusted} if a single algorithm is fair up to a constant number of items when they are correct and keeps every agent's loss small however wrong they are. Third, an allocation may be fair only on balance: if two agents have identical values and the goods and chores cancel out, giving all items to one agent is envy-free, even though she does all the chores and the other agent receives no goods. We therefore also consider fairness \emph{on goods} and \emph{on chores}, i.e., EF1 or PROP1 for each of the two separately.

In this paper, we show that net values suffice for PROP1 but cannot be trusted, whereas both totals suffice for PROP1 on goods and on chores and can be trusted as well. We also determine the price of combining these kinds of fairness.

\subsection{Our Results}

We assume additive valuations and, unless stated otherwise, an adversary that can react to the algorithm's decisions. Let $G_i$ and $C_i$ be agent $i$'s total value of goods and total cost of chores. \Cref{tab:overview} summarizes our results.

In \cref{sec:net}, we show that net values suffice for PROP1 with any number of agents and for EF1 with two agents (\cref{thm:net}), which extends results of \citet{NeohPeTe26} for goods and of \citet{ChenTa26} for chores. In \cref{sec:errors}, we consider net values that are only predicted. On the positive side, each agent loses at most one item plus $\frac{n-1}n$ of the error if her prediction is too high, or $\frac1n$ of the error if it is too low (\cref{thm:errors}). On the negative side, if an algorithm loses at most a constant number of items for correct predictions, then some agent can suffer almost this loss for wrong ones, even if all items are tiny (\cref{thm:net-fragile}). Intuitively, by alternating between goods and chores, the adversary can keep the value that is still to come nearly constant until some agent needs almost all of it, and then never send it. If all arrivals are fixed in advance, however, a randomized algorithm loses only $O(\log(nT))$ of $T$ items with high probability (\cref{thm:oblivious}).

In light of these results, we ask which other information suffices and can be trusted. In \cref{sec:which}, we show that for two agents, the only continuous functions of $G_i$ and $C_i$ that suffice for EF1 are, up to strictly monotone transformations, the net value $G_i-C_i$ and the \emph{absolute total} $G_i+C_i$ (\cref{thm:scalar}). For fairness on goods and on chores (\cref{sec:separate}), both totals suffice for PROP1 and, for two agents, for EF1, whereas no single continuous function of them allows even a constant approximation of EF1 (\cref{thm:separate}).

Moreover, both totals can be trusted: for any $\varepsilon>0$, there is an algorithm that is PROP1 on goods and on chores up to $\varepsilon$ if all predictions are correct, while agent $i$ never loses more than $\tilde O(\sqrt{Q_i+\varepsilon^2})$ for arbitrary predictions, where $Q_i$ is the sum of her squared values (\cref{thm:totals-robust}). For correct predictions, an agent thus loses at most one good and one chore, plus $2\varepsilon$. For goods, the main idea is to track, for each agent who is not yet satisfied up to one item, the share of her remaining predicted value that she still needs. If a lottery gives the item to each such agent with probability equal to her share, and otherwise to nobody, her share does not change in expectation, unless the item satisfies her no matter who receives it. Any change also matters less and less as the remaining value shrinks. Our algorithm derandomizes this lottery so that every item is allocated. For goods and for chores separately, each agent's guarantee depends only on her own prediction until some total exceeds its prediction by too much, after which only the bound for arbitrary predictions remains. Some dependence on others is unavoidable: if the predictions for one agent are wrong, no algorithm with such a bound is always fair to all others (\cref{thm:collective}). For two agents, absolute totals can also be trusted (\cref{thm:absolute-safe}).

In \cref{sec:clash}, we show that fairness for mixed manna conflicts with fairness on goods and on chores, even if both totals are known. For two agents with identical valuations, EF1 for one kind of fairness can only be combined with PROP1 for the other, no matter how small the items are. Intuitively, the first chore already decides which agent must be envy-free on goods. More generally, we determine the exact tradeoff for any two agents (\cref{thm:clash}). PROP1 is possible in all three senses, i.e., for mixed manna, on goods and on chores, for $n\le3$ but not for $n\ge5$, and combining both kinds of fairness costs at least an additional $1-3/\sqrt n$ of an item (\cref{thm:many}). Finally, in \cref{sec:freq}, we show that frequency predictions allow PROP1 in all three senses for every $n$, but EF1 only for $n=2$ (\cref{thm:freq}).

\begin{table}[t]
\centering
\footnotesize
\caption{What each kind of information allows online. \emph{Left:} fairness if the information is correct; ``impossible'' means that even for two agents, no constant approximations of EF1 on goods and on chores are possible together. Entries without a reference follow from others, as frequency predictions determine both totals, and these determine the first two numbers. \emph{Right:} upper bounds on agent $i$'s loss if the information is only predicted, where $Q_i=\sum_ov_i(o)^2$, and $\ell(\widehat V_i,V_i)$ is $\frac{n-1}n$ or $\frac1n$ of the error, which is almost tight (Thm.~\ref{thm:net-fragile}). In each row, a single algorithm achieves both bounds.}
\label{tab:overview}
\vskip 0.05in
\setlength{\tabcolsep}{3.5pt}
\newcommand{\cell}[1]{\begin{tabular}[c]{@{}l@{}}#1\end{tabular}}
\begin{tabular}{@{}llllll@{}}
\toprule
 & \multicolumn{3}{c}{Fairness if the information is correct} & \multicolumn{2}{c@{}}{Loss if it is only predicted}\\
\cmidrule(lr){2-4}\cmidrule(l){5-6}
Information & mixed manna & \begin{tabular}[b]{@{}l@{}}on goods and\\on chores\end{tabular} & in all three senses & if correct & if wrong\\
\midrule
\cell{Net value\\$G_i-C_i$} & \cell{PROP1; EF1 for $n=2$\\(Thm.~\ref{thm:net})} & \cell{impossible\\(Thm.~\ref{thm:separate})} & impossible & one item & \cell{$\ell(\widehat V_i,V_i)$ and one\\item (Thm.~\ref{thm:errors})}\\[10pt]
\cell{Absolute total\\$G_i+C_i$} & \cell{EF1 for $n=2$ (Thm.~\ref{thm:scalar}),\\not PROP1 for $n\ge44$\\(Thm.~\ref{thm:weighted})} & \cell{impossible\\(Thm.~\ref{thm:separate})} & impossible & \cell{half an item${}+\varepsilon$\\(for $n=2$)} & \cell{$\tilde O(\sqrt{Q_i+\varepsilon^2})$\\($n=2$; Thm.~\ref{thm:absolute-safe})}\\[14pt]
\cell{Both totals\\$G_i$ and $C_i$} & PROP1; EF1 for $n=2$ & \cell{PROP1;\\EF1 for $n=2$\\(Thm.~\ref{thm:separate})} & \cell{PROP1 for $n\le3$, not for\\$n\ge5$ (Thm.~\ref{thm:many});\\not EF1 (Thm.~\ref{thm:clash})} & \cell{one good and\\one chore${}+2\varepsilon$,\\if all are correct} & \cell{$\tilde O(\sqrt{Q_i+\varepsilon^2})$\\(Thm.~\ref{thm:totals-robust})}\\[15pt]
\cell{Frequency\\predictions} & PROP1; EF1 for $n=2$ & \cell{PROP1;\\EF1 for $n=2$} & \cell{PROP1; EF1 for $n=2$,\\not for $n\ge3$ (Thm.~\ref{thm:freq})} & \multicolumn{2}{l@{}}{\cell{as for both totals, by the\\same algorithm as there}}\\
\bottomrule
\end{tabular}
\end{table}

\subsection{Related Work}

Online fair division has been studied in many models \citep{AleksandrovWa20,AmanatidisAzBi23}; we refer to \cref{app:related} for further related work. Our algorithms for \cref{thm:net,thm:scalar,thm:separate,thm:clash,thm:freq} build on two tools of \citet{NeohPeTe26}: the threshold rule, which refines an algorithm of \citet{ZhouBaWu23}, and the online implementation of picking sequences.

In concurrent work, \citet{Chen26} also combined consistency and robustness for predicted totals of goods. Both the algorithm there and ours for \cref{thm:totals-robust} track, for each agent, the share of her remaining goods that she still needs, derandomize a lottery with a potential, and start a second stage once a total exceeds its prediction. The guarantees differ: \citet{Chen26} showed approximation factors for PROP1, such as order $1/\ln m$ for $m$ goods, a fixed number of agents and wrong totals, whereas our bounds are additive and depend on each agent's own $Q_i$, which is more informative for many items of similar value. Our algorithm also handles chores, and small excesses do not start its second stage.

For mixed manna, \citet{ChoiLiTe26} showed how to guarantee EF1 online after every item, for example, for identical valuations, and \citet{AmanatidisGiMa26} did so for valuations with few different values if decisions can be delayed. In contrast, we consider arbitrary additive valuations and immediate decisions, but require fairness only at the end.

\section{Preliminaries}\label{sec:prelim}

There are $n\ge2$ agents $1,\dots,n$. Items arrive one at a time; an \emph{instance} is a finite sequence of items, and $M$ denotes the set of all its items. Each agent $i$ has an additive valuation $v_i$ with $v_i(o)\in\mathbb R$ for each item $o$. Item $o$ is a \emph{good} for agent $i$ if $v_i(o)>0$ and a \emph{chore} for $i$ if $v_i(o)<0$, in which case $|v_i(o)|$ is its \emph{cost} to $i$. When an item arrives, the algorithm learns every agent's value for it and must give it to some agent immediately and irrevocably. An \emph{allocation} $A=(A_1,\dots,A_n)$ of a set of items $S$ is a partition of $S$ into $n$ possibly empty \emph{bundles}, where agent $i$ receives $A_i$. Let $G_i$ be the total value of agent $i$'s goods, $C_i$ the total cost of her chores, and $V_i=v_i(M)=G_i-C_i$ her \emph{net value}. For a set of items $S$, we write $G_i(S)$ and $C_i(S)$ for the totals of $S$.

\paragraph{Fairness.} Consider an allocation $A$ of the items $S$ that have arrived. For agent $i$, let $g_i$ be the largest value of a good of $i$ outside $A_i$, and $c_i$ the largest cost of a chore of $i$ in $A_i$, where each is $0$ if there is no such item.

\begin{definition}[\citealp{AzizCaIg22}]
An allocation $A$ of $S$ is \emph{EF1} (or EF1 \emph{for mixed manna}) if for all agents $i\ne j$, $v_i(A_i)\ge v_i(A_j)$ holds after removing from $A_j$ a good of $i$ or from $A_i$ a chore of $i$ (or without removing anything). It is \emph{PROP1} (for mixed manna) if $v_i(A_i)+\max\{g_i,c_i\}\ge v_i(S)/n$ for every agent $i$.
\end{definition}

\begin{definition}
An allocation $A$ of $S$ is \emph{EF1 on goods} if for all $i\ne j$, $G_i(A_i)\ge G_i(A_j)$ holds after removing at most one good of $i$ from $A_j$, and \emph{EF1 on chores} if $C_i(A_i)\le C_i(A_j)$ holds after removing at most one chore of $i$ from $A_i$. It is \emph{PROP1 on goods} if $G_i(A_i)+g_i\ge G_i(S)/n$ and \emph{PROP1 on chores} if $C_i(A_i)-c_i\le C_i(S)/n$ for every $i$.
\end{definition}

Here, agent $i$ considers the items in $A_j$ that are goods (or chores) for herself, rather than for $j$ as in the notion of \citet{AleksandrovWa20mm}. Neither kind of fairness implies the other: for two agents with identical values, giving three goods worth $1$ and three chores of cost $1$ to one agent is envy-free, but not PROP1 on goods or on chores. Giving two such goods to one agent and two such chores to the other is PROP1 on goods and on chores, but not PROP1.

\begin{lemma}\label{lem:two}
Let $n=2$. Agent $i$ is EF1 if and only if $2v_i(A_i)+\max\{g_i,c_i\}\ge v_i(S)$, EF1 on goods if and only if $2G_i(A_i)+g_i\ge G_i(S)$, and EF1 on chores if and only if $2C_i(A_i)-c_i\le C_i(S)$. In particular, EF1 implies PROP1, and EF1 on goods and on chores together imply PROP1.
\end{lemma}

The equivalences follow from $v_i(A_j)=v_i(S)-v_i(A_i)$, and the last claim from $g_i+c_i\le2\max\{g_i,c_i\}$. Thus, for $n=2$, EF1 is PROP1 with only half the removed item.

For $\alpha\in(0,1]$ and $\beta\ge1$, \emph{$\alpha$-EF1 on goods} requires $G_i(A_i)\ge\alpha G_i(A_j)$ after removing at most one good of $i$ from $A_j$, and \emph{$\beta$-EF1 on chores} requires $C_i(A_i)-c_i\le\beta C_i(A_j)$. Agent $i$'s \emph{loss} is $\frac1nv_i(S)-v_i(A_i)$, and she \emph{loses at most $b$ items} if it is at most $b\max_o|v_i(o)|$. An algorithm loses at most $b$ items if every agent does.

\paragraph{Information.} Before the first item arrives, the algorithm receives the specified information, such as the net values, but it is not told the number of items. If the items that have arrived so far are consistent with this information, the instance may end at that moment, which we call a \emph{possible end}. A guarantee must hold at every possible end of every instance. With net values, there may be many such moments, since goods and chores can cancel out. Our impossibility results also hold if the number of items is known, since items worth $0$ can be added. All our fairness notions are unchanged if one agent's values are multiplied by a positive number, so we may assume $V_i=\pm1$ if $V_i\ne0$ is known.

As in previous work, we consider deterministic algorithms against an \emph{adaptive} adversary, which chooses each item and when to stop after seeing the previous decisions of the algorithm. Fixing the instance in advance would not weaken this adversary against deterministic algorithms, but it would against randomized ones (\cref{thm:oblivious}). Our impossibility results also hold for randomized algorithms if fairness is required for every outcome \citep[Lemma~A.1]{NeohPeTe26}.

\section{Net Values Suffice}\label{sec:net}

We begin with accurate net values. In \cref{sec:net,sec:errors,sec:which}, EF1 and PROP1 refer to mixed manna.

\begin{theorem}\label{thm:net}
There exists an online algorithm that knows only the net values, takes $O(n)$ time per item, and returns, at every possible end, an allocation with $v_i(A_i)+\frac{n-1}{n}\max\{g_i,c_i\}\ge\frac{V_i}{n}$ for every agent $i$. In particular, this allocation is PROP1, and for two agents, it is EF1 and at least one agent is envy-free.
\end{theorem}

The fraction $\frac{n-1}{n}$ cannot be improved even offline, as a single chore shows, and for three or more agents, EF1 is impossible even for goods with known totals \citep{NeohPeTe26}. A natural first attempt is to scale each agent's values by her net value and run the algorithm of \citet{NeohPeTe26} for goods. However, net values can be negative or zero, and giving later items to an agent who is already satisfied is no longer harmless (\cref{ex:dump}). Our \emph{net-value algorithm} (\cref{alg:net} in \cref{app:net}) scales the values such that $V_i\in\{-1,0,1\}$. Initially, every agent is \emph{active}.

\paragraph{Some agent has a positive net value.} Let $P$ be the set of agents with net value~$1$. The other agents are satisfied by any bundle worth at least $0$ to them, so they only receive items that are worth at least $0$ to them and at most $0$ to every agent in $P$. Every other item $o$ goes to an active agent in $P$ who values it most. Before that, an agent $i\in P$ becomes inactive if $v_i(A_i)+\frac{n-1}n\max\{g_i,v_i(o)\}\ge\frac1n$, unless she is the last active one. An inactive agent stays satisfied, since her bundle does not change and $g_i$ can only grow. Suppose that $i\in P$ is active at a possible end, and for another agent $j\in P$ with a nonempty bundle, let $h$ be $j$'s last item. Both agents were active when $h$ arrived, so $j$ was not yet satisfied, i.e., $v_j(A_j\setminus\{h\})+\frac{n-1}{n}v_j(h)<\frac1n$. Every item of $A_j$ went to $j$ while $i$ was active, so the same inequality holds with $v_i$ in place of $v_j$. Summing over $j$ shows that enough value is left for $i$, whatever the signs of the values. If no net value is positive but some are $0$, then $P$ consists of one such agent.

\paragraph{All net values are negative.} Each item is offered to the active agents in decreasing order of value. An agent who would violate the bound by accepting it becomes inactive, and the last active agent must accept every item. To see that she is satisfied, join every other agent $r$ to the recipient of the chore that $r$ rejected by an edge whose weight is the cost of this chore to $r$. The recipient was still active, so these $n-1$ edges form a tree. She dislikes the chore at least as much as $r$, so every agent's removed item (for $r$, the one in her last test) is at least as large as the weight of each edge incident to her. Since a forest has more vertices than edges, the $n$ removed items, each counted with the fraction $\frac{n-1}n$, cover the sum of these weights (\cref{app:net}).

\section{Inaccurate Net Values}\label{sec:errors}

In practice, net values have to be predicted, for example, from past instances. To run the net-value algorithm with predictions $\widehat V_i$, we divide agent $i$'s values by $|\widehat V_i|$ if $\widehat V_i\ne0$, and use the predicted signs. How much an agent can lose then depends on the direction of the error: for a prediction $q$ and a net value $t$, let $\ell(q,t)=\frac{n-1}{n}(q-t)$ if $q\ge t$, and $\ell(q,t)=\frac1n(t-q)$ if $q<t$.

\begin{theorem}\label{thm:errors}
Consider any online algorithm that is given only net-value predictions and satisfies the bound of \cref{thm:net} whenever they are correct. For any predictions, at every moment, every agent $i$ satisfies $v_i(A_i)+\frac{n-1}{n}\max\{g_i,c_i\}\ge\frac{V_i}{n}-\ell(\widehat V_i,V_i)$, where $V_i$ is computed from the items so far. For two agents, this means that $v_i(A_i)-v_i(A_j)+\max\{g_i,c_i\}\ge-|\widehat V_i-V_i|$.
\end{theorem}

Indeed, the instance could continue with many tiny items worth $\widehat V_i-V_i$ to each agent $i$ in total, making every prediction correct (\cref{app:errors-bound}). If the prediction is too high, the algorithm may be planning to give all of these goods to agent~$i$; if they never arrive, she misses their total value, while her proportional share is lower by only $\frac1n$ of it. If it is too low, she must already have a fair share of the predicted value, and only misses $\frac1n$ of the value beyond it.

\paragraph{Which predictions can be trusted?} The loss in \cref{thm:errors} can be a constant fraction of $\widehat V_i$ even if every item is tiny. In contrast, the \emph{least-squares rule} uses no predictions and gives each item to the agent for whom the resulting sum of all squared losses is smallest. If $Q_i=\sum_ov_i(o)^2\le Q$ for every agent~$i$, no agent loses more than $\sqrt Q$ (\cref{app:oblivious}; see also \citealp{BenadeKaPr18}), or $\sqrt T$ for $T$ items with values between $-1$ and $1$. We say that predictions can be \emph{trusted} if with a single algorithm, every agent $i$ loses at most a constant number of items (which may depend on $n$), plus any given $\varepsilon>0$, for correct predictions (\emph{consistency}), and at most $\tilde O(\sqrt{Q_i+\varepsilon^2})$ for arbitrary ones (\emph{robustness}), where $\tilde O$ hides logarithmic factors. Net values cannot be trusted.

\begin{theorem}\label{thm:net-fragile}
Let $n\ge2$, $b\ge1$, $\tau\ne1$ and $\eta\in(0,1]$. Suppose that an online algorithm is given only predictions of the net values, and that every agent loses at most $b$ items whenever they are correct. Then for all predictions $\widehat V_i>0$ and every $\mu>0$, there is an instance with $V_i=\tau\widehat V_i$ and $\sqrt{Q_i}\le\mu\widehat V_i$ for all $i$ in which some agent $i$ has $v_i(A_i)\le\frac{V_i}n-(1-\eta)\,\ell(\widehat V_i,V_i)$.
\end{theorem}

Some agent can therefore suffer almost the full loss of \cref{thm:errors} no matter how small the items are, and this loss can exceed $\sqrt{Q_i}$ by an arbitrarily large factor, even ignoring logarithmic factors (\cref{app:comparison}). For example, if the net values of two agents are half as large as predicted, one of them may end up with almost nothing. The theorem also holds if all predictions are negative, but not for two predictions with different signs (\cref{app:fragile}). The conclusion remains true if more items may be lost for correct predictions, as long as this loss is smaller than the bound of the least-squares rule by a factor of $100n/\eta$ (\cref{thm:fragile-general}).

To see why the theorem holds, divide agent $i$'s values by $\widehat V_i$. After the items $S$, let $s_i=1-v_i(S)$ be her \emph{missing value}, which must still arrive for her prediction to be correct, and let $\rho_i=(\frac1n-v_i(A_i))/s_i$ be the share of it that she still needs. The adversary alternates between goods and chores, which keeps the missing values nearly constant. Since tiny items could make the predictions correct at any moment, $\sum_i\rho_i$ can exceed $1$ only by a tiny amount. Meanwhile, the adversary lets the agents' values differ slightly, depending on their shares. These differences work like bets against the algorithm, as in game-theoretic probability \citep{ShaferVo19}: for a suitable convex function $\varphi$ and missing values of about $s$, the quantity $s(\sum_i\rho_i-1)+\sum_i\varphi(\rho_i)$ increases with every two items, \emph{whatever the algorithm does}. The first term cannot become large, so the second one grows until some agent needs almost all of her missing value (or almost nothing, if the predictions are too low). Then, the net values move away from their predictions, and this agent loses almost $\frac{n-1}n$ (or $\frac1n$) of the error.

\paragraph{Arrivals that do not react.} These bets require an adversary that sees every decision. If the items and their order are fixed in advance, randomization avoids most of the loss.

\begin{theorem}\label{thm:oblivious}
Let $\delta\in(0,\frac12]$ and $K_t=18\ln(2nt/\delta)$. Given $\delta$ and arbitrary predictions $\widehat V_i$, some randomized online algorithm satisfies the following after every number $t$ of items, where $V_i$ refers to these items. (i)~Against an adaptive adversary, every agent $i$ has $v_i(A_i)\ge\frac{V_i}n-\ell(\widehat V_i,V_i)-(K_t+1)\max_o|v_i(o)|$. (ii)~If the items and their order are fixed in advance, then with probability at least $1-\delta$, no agent ever loses more than $K_t$ items.
\end{theorem}

The algorithm first uses the \emph{balancing rule}, which ignores the predictions and gives each item to a random agent, but favors agents who are behind by giving them goods slightly more often and chores slightly less often. This extends a random walk of \citet{AlweissLiSa21} and suffices for~(ii). If the loss of an agent would become too large, the algorithm switches permanently to the net-value algorithm with the predicted net values of the remaining items (\cref{app:oblivious}). The predictions only protect against arrivals that react to the algorithm, at the price of losing up to $K_t+1$ items even if they are correct. For suitably normalized values, the least-squares rule loses at most $2\sqrt t$ items against any adversary, so $K_t$ is smaller only for many items ($t>14{,}000$ for $n=2$ and $\delta=0.1$). For at most $T$ items, $K_t$ can be improved to $O(\sqrt{\log(nT/\delta)})$ by an algorithm that is not known to be efficient \citep{HalpernPsVe25}.

\section{Which Single Numbers Suffice?}\label{sec:which}

Since net values cannot be trusted, we now ask which other numbers suffice. A natural candidate for two agents is the \emph{absolute total} $G_i+C_i$. Call an item \emph{favorable} to agent $i$ if it is a good for $i$ in her own bundle or a chore for $i$ in the other agent's bundle. Then $v_i(A_i)-v_i(A_j)$ is the total absolute value of favorable items minus that of the remaining items, and EF1 requires this difference to become nonnegative after removing one item that is not favorable. If the agents' values for an item do not have the same sign, it can be made favorable to every agent who does not value it at $0$. Every other item is favorable to exactly one agent; for these, the rule of \citet{NeohPeTe26} for scaled absolute values yields EF1. Essentially, no other number suffices.

\begin{theorem}\label{thm:scalar}
Let $f\colon[0,\infty)^2\to\mathbb R$ be continuous. Given only $f(G_i,C_i)$ for each of two agents $i$, an online algorithm can guarantee EF1 if and only if $f(G,C)=h(G-C)$ or $f(G,C)=h(G+C)$ for a strictly monotone function $h$.
\end{theorem}

Here, $f$ is the same for both agents, and continuity is necessary, since a single real number could otherwise encode both totals. In particular, $G_i+\lambda C_i$ suffices if and only if $\lambda=\pm1$. For positive $\lambda\ne1$, the adversary first sends an odd number of items worth $x$ or $-x$ to both agents, and then a similar one that is worth slightly more in absolute value to the agent with more favorable items and slightly less to the other agent. It can then end with a good or a chore, one of which is smaller and the other larger than all previous items, and sends the larger one if and only if both agents have equally many favorable items (\cref{lem:odd}).

For $\lambda>0$, PROP1 is impossible for large $n$ (for $n\ge44$ if $\lambda\ge1$). If $\lambda\le0$ and $\lambda\ne-1$, some agent may lose order $\sqrt T$ of $T$ items, as without information (\cref{thm:weighted}). If $f$ has continuous, nonzero partial derivatives and $f(G_i,C_i)$ suffices for PROP1 for every $n$, then $f$ is a strictly monotone function of the net value (\cref{prop:functions}).

\section{Fairness on Goods and on Chores}\label{sec:separate}

For fairness on goods and on chores, one number per agent is not enough, but both totals suffice.

\begin{theorem}\label{thm:separate}
If the algorithm knows $G_i$ and $C_i$ for each agent, it can guarantee PROP1 on goods and on chores for any number of agents, and EF1 on both for two agents. However, for any continuous $f$, no online algorithm given only $f(G_i,C_i)$ for each of two agents guarantees $\alpha$-EF1 on goods and $\beta$-EF1 on chores for any $\alpha>0$ and $\beta\ge1$.
\end{theorem}

For the positive result, items that are goods for some agent are allocated by the threshold rule of \cref{sec:net} with goods values scaled by $G_i$, and items that every agent dislikes by the rule for negative net values with costs scaled by $C_i$. For the negative result, some value of $f$ is consistent with every goods total or with every chores total in a given interval (\cref{lem:level}). In the first case, the adversary announces this value, violates fairness on goods as without information, and makes the announcement correct with a final chore.

\paragraph{A robust algorithm.} With predicted totals, the threshold rule can again suffer the full effect of the errors (\cref{app:separate-proof}). However, since the rest of a total can only shrink, both totals can be trusted.

Consider the goods first, and let $\rho_i$ be the share of agent $i$'s remaining goods, according to her prediction, that she still needs. If each item is given to agent $i$ with probability $\rho_i$, and otherwise to nobody, then $\rho_i$ does not change in expectation, unless the item satisfies her up to one item no matter who receives it. A change of $\rho_i$ matters only in proportion to the remaining value, which shrinks over time, so the total effect on her loss is only about $\sqrt{Q_i}$, no matter how wrong her prediction is. To derandomize this lottery, the algorithm uses a potential $\Phi_i$ that becomes large only if $\rho_i$ moves further away from $\frac1n$ than the values so far would explain. Since $\sum_i(\rho_i+\omega\Phi_i)$ does not increase in expectation in the lottery, it remains at most~$1$ for some recipient, where $\omega$ is tiny and $\varepsilon$ makes room for the additional terms. Among all such recipients, we choose as in the least-squares rule. For chores, $\rho_i$ is the share of the remaining chores that agent $i$ can still take, and the inequalities are reversed (\cref{tab:lottery}). Once a total exceeds its prediction by too much, the algorithm ignores all predictions for this side (goods or chores) and uses a similar potential (\cref{app:robust}).

\begin{table}[t]
\centering
\small
\caption{The lottery behind the robust algorithm. For goods, only agents who are not yet satisfied up to one item matter.}
\label{tab:lottery}
\vskip 0.05in
\setlength{\tabcolsep}{3.5pt}
\begin{tabular}{@{}lll@{}}
\toprule
 & Goods & Chores\\
\midrule
Share $\rho_i$ of the rest & that $i$ still needs & that $i$ can still take\\
Fairness requires & $\sum_i\rho_i\le1$ & $\sum_i\rho_i\ge1$\\
Probability for $i$ & $\rho_i$ & $\rho_i/\sum_j\rho_j\le\rho_i$\\
Expected new $\rho_i$ & $\rho_i$, or $i$ is satisfied & at least $\rho_i$\\
Algorithm ensures & $\sum_i(\rho_i+\omega\Phi_i)\le1$ & $\sum_i(\rho_i-\omega\Phi_i)\ge1$\\
\bottomrule
\end{tabular}
\end{table}

\begin{theorem}\label{thm:totals-robust}
Let $\varepsilon>0$. Given predictions of $G_i$ and $C_i$ for each agent, some online algorithm guarantees the following for every agent $i$ at every moment, where all quantities refer to the items so far, $W$ is the largest goods or chores total of an agent, and $K=4\sqrt{\ln(n(2+2W/\varepsilon))}$.\\
(i)~Until some agent $j$'s goods total first exceeds its prediction by more than $\frac12\sqrt{Q_j+\varepsilon^2}$, $G_i(A_i)+g_i\ge\frac{G_i}n-\ell(\widehat G_i,G_i)-\varepsilon$. Until this first happens for a chores total, $C_i(A_i)-c_i\le\frac{C_i}n+\ell(-\widehat C_i,-C_i)+\varepsilon$. For two agents, $g_i$ and $c_i$ can be replaced by $\frac12g_i$ and $\frac12c_i$.\\
(ii)~For any predictions, both $\frac{G_i}n-G_i(A_i)$ and $C_i(A_i)-\frac{C_i}n$ are at most $K\sqrt{Q_i+\varepsilon^2}$, so $v_i(A_i)\ge\frac{V_i}n-2K\sqrt{Q_i+\varepsilon^2}$.
\end{theorem}

If all predictions are correct, the final allocation is therefore PROP1 on goods and on chores up to $\varepsilon$ and, for two agents, EF1 on both up to $2\varepsilon$. Both hold exactly if all values are integers and $\varepsilon=\frac1{2n}$. For mixed manna, it follows that $v_i(A_i)+g_i+c_i\ge\frac{V_i}n-2\varepsilon$, i.e., an agent loses at most one good and one chore, plus $2\varepsilon$. As long as no total has been much higher than predicted, each agent's guarantee degrades only in proportion to her own errors. For arbitrary predictions, an agent loses only $\tilde O(\sqrt T)$ on $T$ items with values between $-1$ and $1$. The factor $K$ is about $12$ for $n=5$ and $W=1000\,\varepsilon$, compared to $1$ for the least-squares rule.

\paragraph{Dependence on others.} Once a total exceeds its prediction by more than in~(i), all agents lose this guarantee for that side. No robust algorithm can entirely avoid such a dependence on the predictions of others.

\begin{theorem}\label{thm:collective}
For every $n\ge2$ and $b\ge1$, there is $c>0$ with the following property. Suppose that an online algorithm is given predictions of $G_i$ and $C_i$, and that every agent whose own predictions are correct loses at most $b$ items if the predictions of at most one other agent are wrong. Then for every $\mu>0$, there are an instance with only goods and an agent $j$ such that $v_j(o)\le\mu V_j$ for every item $o$, but $v_j(A_j)\le(\frac1n-c)V_j$.
\end{theorem}

Since $\sqrt{Q_j}\le\sqrt\mu\,V_j$, the loss of agent $j$ is much larger than $\sqrt{Q_j}$ for small $\mu$. Intuitively, the other agents, whose predictions may still become correct, must receive enough of the remaining goods, even if these are worth little to them and a lot to $j$ (\cref{app:collective}). In our algorithm, only predictions that are too low by more than in~(i) weaken the guarantees of others (on the same side), so predictions that are too high are safer, and it matters who controls them.

\paragraph{Absolute totals.} A similar algorithm works for absolute totals (\cref{app:robust}), so one of the numbers in \cref{thm:scalar} can be trusted.

\begin{theorem}\label{thm:absolute-safe}
Let $\varepsilon>0$. For two agents, there exists an online algorithm that is given predictions $\widehat T_i$ of $T_i=G_i+C_i$ and guarantees the following for both agents $i$ at every moment, where $W$ is the largest absolute total of an agent so far and $K=4\sqrt{\ln(4+4W/\varepsilon)}$. Until some absolute total $T_j$ first exceeds its prediction by more than $\frac12\sqrt{Q_j+\varepsilon^2}$, $v_i(A_i)+\frac12\max\{g_i,c_i\}\ge\frac{V_i}2-\frac12|\widehat T_i-T_i|-\varepsilon$. For any predictions, $v_i(A_i)\ge\frac{V_i}2-K\sqrt{Q_i+\varepsilon^2}$.
\end{theorem}

\section{Simultaneous Fairness}\label{sec:clash}

Offline, a variant of the double round-robin algorithm of \citet{AzizCaIg22} is EF1 in all three senses for any number of agents (\cref{lem:drr}). Online, this is impossible even for two agents with identical valuations and known totals.

To see why, let $G_i=\frac92$ and $C_i=1$ for both agents, and let the first item be a chore of cost $1$. Let $d$ be its recipient, $j$ the other agent, and $D$ the final difference between the goods values of $d$ and $j$. No good will be worth more than the chore, so $d$ is EF1 for mixed manna only if she is envy-free on goods, i.e., $D\ge0$, and $j$ is EF1 on goods only if $D\le1$. The second item is a good worth $\frac12$. If $j$ receives it, four goods worth $1$ follow; if $d$ receives it, five goods worth $\frac45$ follow. In both cases, $D$ cannot end between $0$ and $1$. While an online algorithm can make \emph{some} agent envy-free (\cref{thm:net}), the first chore here decides which agent this must be. We now determine the exact price.

\begin{theorem}\label{thm:clash}
Consider two agents with known positive totals $G_i$ and $C_i$. Let $\kappa\in(0,1]$ be the smaller of $\frac{G_1C_2}{G_2C_1}$ and $\frac{G_2C_1}{G_1C_2}$, and let $a,b\in[\frac12,1]$. There exists an online algorithm that guarantees $G_i(A_i)+a\,g_i\ge\frac{G_i}2$, $C_i(A_i)-a\,c_i\le\frac{C_i}2$ and $v_i(A_i)+b\max\{g_i,c_i\}\ge\frac{V_i}2$ for both agents $i$ if and only if
\begin{equation}\label{eq:tradeoff}
a+b\ge\tfrac32\quad\text{and}\quad2b-1\ge(1-\kappa)(2-a-b).
\end{equation}
Otherwise, the third inequality cannot be guaranteed even together with only one of the first two, no matter how small the items are relative to $G_i$ and $C_i$.
\end{theorem}

\begin{figure}[t]
\centering
\begin{tikzpicture}[font=\footnotesize]
\begin{scope}[x=0.83cm,y=1cm]
\draw[->] (-2.35,0)--(3.3,0);
\foreach \a/\b in {-2.2/-0.8,-0.2/1.2,1.8/3.2}{\draw[line width=3.2pt,blue!35] (\a,0)--(\b,0);}
\draw[line width=3.2pt,blue!75!black] (-0.2,0)--(1.2,0);
\foreach \x in {-0.5,1.5}{\fill[red!75!black] (\x,0) circle (2.2pt);}
\draw (-0.2,0.12)--(-0.2,-0.12) node[below] {$1-2b$};
\draw (1.2,0.12)--(1.2,-0.12) node[below] {$2a$};
\node[above,blue!75!black] at (0.5,0.1) {both satisfied};
\draw[<->,red!75!black] (-0.5,0.62)--(1.5,0.62) node[midway,above] {$2$};
\node at (0.5,-1.0) {$D=G_d(A_d)-G_d(A_j)$};
\end{scope}
\begin{scope}[shift={(3.6,-1.0)},x=4.1cm,y=3.7cm]
\fill[blue!12] (0.5,0)--(0.5,0.5)--(0,0.5)--cycle;
\fill[blue!30] (0,0.5)--(0.25,0.25)--(0.5,0.1667)--(0.5,0.5)--cycle;
\draw[->] (0,0)--(0.59,0) node[below] {$a$};
\draw[->] (0,0)--(0,0.59) node[left] {$b$};
\draw (0,0.5)--(0.5,0.5)--(0.5,0);
\draw[thick,blue!75!black] (0,0.5)--(0.5,0);
\draw[thick,blue!75!black] (0.25,0.25)--(0.5,0.1667);
\draw[thick,blue!75!black,densely dashed] (0.375,0.125)--(0.5,0.1);
\node[below] at (0,0) {$\frac12$}; \node[below] at (0.5,0) {$1$};
\node[left] at (0,0.02) {$\frac12$}; \node[left] at (0,0.5) {$1$};
\node at (0.34,0.37) {all $\kappa$};
\node at (0.13,0.17) {none};
\end{scope}
\end{tikzpicture}
\caption{The tradeoff in \cref{thm:clash}. \emph{Left:} Identical valuations; agent~$d$ received the first chore. Both agents are satisfied only if $D$ ends in the dark interval. If $a+b<\frac32$, there is a gap between this interval and its translates by $2$ (light), and the adversary makes $D$ end in such a gap (dots). \emph{Right:} The dark pairs $(a,b)$ are achievable for all totals, and the light ones depending on $\kappa$: all of them for $\kappa=1$, and those above the dashed line for $\kappa=\frac12$.}
\label{fig:tradeoff}
\end{figure}
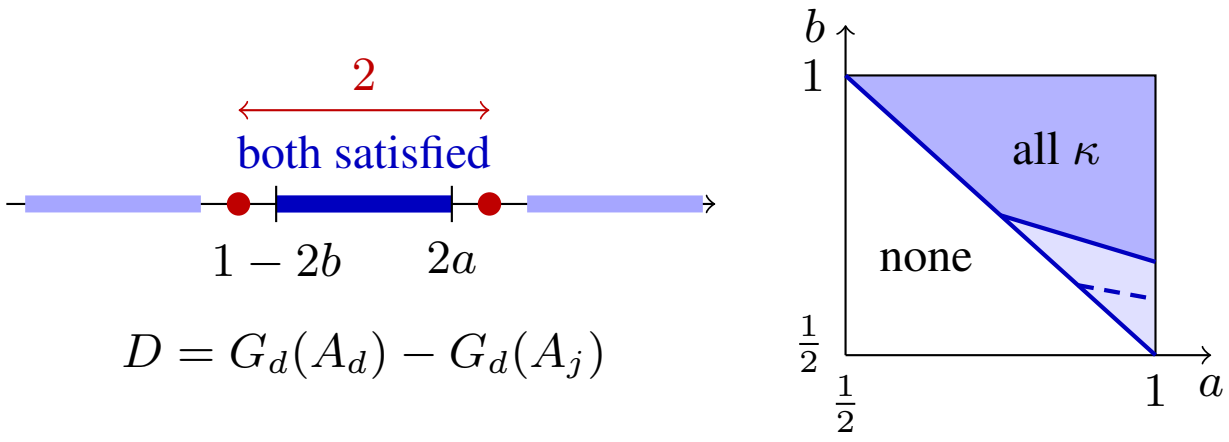

By \cref{lem:two}, $a=\frac12$ means EF1 on goods and on chores, and $b=\frac12$ means EF1 for mixed manna, whereas $a=1$ and $b=1$ mean PROP1. If the agents have the same ratio of goods to chores, for example, if their valuations are identical, then $\kappa=1$, and the condition is $a+b\ge\frac32$. The conflict costs exactly half an item: EF1 for one kind of fairness can only be combined with PROP1 for the other. If the ratios differ, however slightly, then $b=\frac12$ is impossible for every $a$, so EF1 for mixed manna cannot even be combined with PROP1 on goods or on chores. Still, the price stays moderate (\cref{fig:tradeoff}, right): $a=b=\frac34$ is always possible, and for $a=1$, the smallest possible $b$ is $\frac{2-\kappa}{3-\kappa}<\frac23$.

For identical valuations, the guarantees for $d$ and $j$ confine $D$ to an interval of length $2a+2b-1$ (\cref{fig:tradeoff}, left). A good worth almost $1$ changes $D$ by almost $1$ or $-1$, so if many such goods arrive, the parity of their number determines $D$ up to multiples of~$2$. Hence, after a few small goods, the adversary can make $D$ end outside the interval if its length is less than $2$, i.e., if $a+b<\frac32$. If the ratios differ, an advantage on one side can be offset by different amounts on the other, which can shorten the interval further. Conversely, our algorithm first settles one side, where the ratios determine who loses part of an item, and then sets each agent's threshold on the other side accordingly (\cref{app:clash-two}).

The conflict is even more severe in relative terms. For identical valuations, EF1 for mixed manna cannot be combined with $\alpha$-EF1 on goods for any $\alpha>0$, or with $\beta$-EF1 on chores for any $\beta\ge1$ (\cref{prop:relative}).

\paragraph{More agents.} For two agents, PROP1 is possible in all three senses by \cref{thm:clash}. For many agents, combining both kinds of fairness costs almost an entire item.

\begin{theorem}\label{thm:many}
Consider $n\ge3$ agents with known totals.\\
(i)~For $n=3$, an online algorithm can guarantee PROP1 for mixed manna, on goods and on chores. For $n\ge5$, no online algorithm guarantees PROP1 for mixed manna together with PROP1 on goods, or with PROP1 on chores.\\
(ii)~The smallest $b$ for which some online algorithm guarantees PROP1 on goods and on chores together with $v_i(A_i)+b\max\{g_i,c_i\}\ge\frac{V_i}n$ for every agent $i$ is at least $2-\frac3{\sqrt n}$ and at most $2-\min\{\frac3n,\frac2{n-2}\}$.\\
Both impossibility results hold however small the items are.
\end{theorem}

For $b=2$, the inequality in~(ii) already follows from PROP1 on goods and on chores, so for many agents, one can hardly do better than treating the two sides separately. For four agents, the smallest $b$ is between $1$ and $1.25$, and for five, between $1.1$ and $1.4$ (\cref{tab:bounds}). For the lower bound, about $\sqrt n$ chores arrive first, and the agents who receive them need additional goods. By choosing slightly different values for different agents, the adversary shifts these needs until rounding them up to whole items requires more goods than there are. For the upper bound, our algorithm maintains proportional fractional allocations of goods and of chores, and gives each split item to one agent such that the fractions that any agent loses add up to at most~$b$ (\cref{app:more}).

\section{Frequency Predictions}\label{sec:freq}

Frequency predictions, i.e., each agent's multiset of values, resolve the conflict for PROP1 and, for two agents, for EF1.

\begin{theorem}\label{thm:freq}
With frequency predictions, an online algorithm can guarantee PROP1 for mixed manna, on goods and on chores for any number of agents, and EF1 in all three senses for two agents. For $n\ge3$, however, even with identical predictions, no online algorithm guarantees EF1 for mixed manna together with $\beta$-EF1 on chores for any $\beta\ge1$, or with $\alpha$-EF1 on goods for any $\alpha>0$.
\end{theorem}

The algorithm sorts all agents' values in the same order, as if the agents agreed on the best items \citep{BouveretLe16}, and lets them pick chores in the order $1,\dots,n$ and goods in reverse order. This allocation can be implemented online so that each agent receives items that are at least as good for her \citep{NeohPeTe26,NeohTe26freq}. Unlike in \cref{sec:clash}, the algorithm can decide in advance who is envy-free on which side. For the impossibility on chores, one large good and $n$ chores suffice, as the predictions do not reveal how the agents' values align (\cref{app:freq}).

\section{Conclusion}\label{sec:conclusion}

In this paper, we have studied which predictions allow online algorithms to allocate mixed manna fairly, and which can be trusted. Net values suffice for PROP1 but cannot be trusted, since goods and chores can cancel out. Both totals can be trusted, as the part of a total that is still to come can only shrink. Overall, our results suggest predicting both totals rather than only their difference, and too high rather than too low. If the arrivals do not react to the algorithm, simple rules without predictions already keep the loss small.

An interesting open question is whether, for three or more agents, both totals can be trusted for PROP1, rather than only up to one good and one chore. It is also open whether both totals allow PROP1 in all three senses for $n=4$, and whether absolute totals suffice for PROP1 if $3\le n\le43$.

\clearpage
\appendix

\bibliographystyle{plainnat}
\bibliography{bib}

\clearpage
\paragraph{Overview.} \Cref{app:related} discusses further related work. \Crefrange{app:net}{app:freq} contain our proofs in the order of the main text. \Cref{lem:general} extends the guarantee of the net-value algorithm to arbitrary numbers in place of the net values and to unequal shares. It implies \cref{thm:net} and is also used for \cref{thm:oblivious,thm:separate}. The proof of \cref{thm:net-fragile} relies on the bets of \cref{lem:bet}, which gain a little in every round whatever the algorithm does, and the proofs of \cref{thm:totals-robust,thm:absolute-safe} on potential functions that derandomize a lottery. Finally, the impossibility results for simultaneous fairness, \cref{thm:clash,thm:many}, use \cref{lem:steer,lem:push}, which exploit the fact that every agent receives a whole number of items. Auxiliary symbols such as $\beta$, $\gamma$, $\delta$ and $K$ are defined anew in each proof.

\section{Further Related Work}\label{app:related}

\paragraph{Online fair division.} The study of online fair division was initiated by \citet{AleksandrovAzGa15}, who were motivated by food banks; see the survey of \citet{AleksandrovWa20}. Without information about the future, \citet{BenadeKaPr18} showed that envy can grow with the number of items, and \citet{NeohPeTe26} showed that EF1 and PROP1 cannot be guaranteed even for two agents. Later work also studied tradeoffs between fairness and efficiency \citep{ZengPs20,BenadeKaPr24} and items that can only be given to some of the agents \citep{BiburgerMeSh26}. \citet{Teh27beyond} considered valuations that are not additive. For two agents and $T$ goods that each increase the value of a bundle by at most $1$, the smallest envy that can be guaranteed is then of order $T$ if the adversary can react to the decisions, and of order $\sqrt T$ in expectation otherwise. The lower bounds hold even if every good has at most one substitute for each agent and the agents' total values are known. Since EF1 would imply an envy of at most $1$, known totals thus do not suffice for EF1 without additivity, even for two agents. To circumvent the impossibility results, several papers allowed the algorithm to revisit past decisions \citep{HeHoPs19,HuangTe26,HuangTe26chores}, restricted the valuations, for example, to two different values \citep{AmanatidisLoMa25,WangWe26} or a few different costs \citep{SongTaWa25} for each agent, or used randomization against an adversary that fixes the instance in advance \citep{ChooFuNe26,NeohTe26gaps,CohenTeWo26,ChenLo26}. Against such an adversary, \citet{HalpernPsVe25} used an algorithm for multicolor discrepancy to guarantee envy of order $\sqrt{\log T}$ for $T$ items and a fixed number of agents. Multicolor discrepancy generalizes the problem of keeping signed sums of vectors small online, for which \citet{KulkarniReRo24} proved the best possible order $\sqrt{\log T}$ and \citet{AdenAli26} recently gave an algorithm that takes linear time. None of these algorithms limits the loss if the adversary can react to the decisions, which \cref{thm:oblivious} achieves with predictions of the net values. The algorithm there uses a simpler rule based on the random walk of \citet{AlweissLiSa21}, and we discuss in \cref{app:oblivious} how the stronger results can replace this rule. \citet{AmanatidisGiMa26} allowed decisions to be delayed with a buffer of bounded size, and obtained EF1 after every item if each agent has few different values, also for mixed manna.

\paragraph{Additional information.} Normalized valuations, where each agent's total value is known, were studied for divisible goods \citep{GkatzelisPsTa21,BarmanKhMa22}, including predicted totals for maximizing the Nash welfare \citep{BanerjeeGkGo22}, for public goods \citep{BanerjeeGkHo23}, and for maximin share guarantees for goods and for chores \citep{ZhouBaWu23}. With identical valuations, knowing the totals corresponds to semi-online scheduling with a known total size \citep{KellererKoSp97,TanWu07,AlbersHe12}, as \citet{ZhouBaWu23} observed; see the survey of \citet{DwibedyMo22}, and \citet{HuangSe23} for an offline reduction from chores allocation to scheduling. \citet{TanHe07} studied semi-online scheduling on two identical machines when parameters such as the total size are only known approximately. \citet{NeohPeTe26} systematically compared normalization and frequency predictions for goods. Our algorithms build on their threshold rule (\cref{sec:net,sec:which,sec:separate,sec:clash}), which refines an algorithm of \citet{ZhouBaWu23}, and on their online implementation of picking sequences, which we combine with the itemwise matching of \citet[Lemma~2.2]{NeohTe26freq} (\cref{sec:freq}). \citet{Teh27} asked how many bits of information about the future are needed. For two agents and goods, one agent's total suffices for EF1 if one additional bit tells the algorithm which agent this is, and for any fixed number of agents, the number of bits needed for EF1 is at most logarithmic in the number of goods. The information there can depend on the values of all agents and on the arrival order, whereas we ask which numbers suffice if each of them is a fixed function of one agent's totals (\cref{thm:scalar}). Ordered instances were introduced by \citet{BouveretLe16}, and are the hardest instances for maximin shares of goods offline \citep{BouveretLe16,BarmanKr20}.

\paragraph{Inaccurate information.} For inaccurate totals of goods, \citet{NeohPeTe26} assumed that an interval is known for each agent's total and scaled her values by its lower end. For two agents, the envy that remains after removing one good is then at most the length of the interval. The bound of \cref{thm:errors} holds more generally for every algorithm with the guarantee of \cref{thm:net}, and shows that for two agents, predicting the midpoint of the interval instead of its lower end halves the bound on the remaining envy. In all of these results, the loss grows with the prediction error. \Cref{thm:totals-robust} avoids this for totals, both of goods and of chores, whereas it is unavoidable for net values by \cref{thm:net-fragile}. In the terminology of algorithms with predictions \citep{LykourisVa21,PurohitSvKu18}, a single algorithm can be both consistent and robust for totals, but not for net values. In a similar vein, \citet{AngelopoulosDuJi24} studied online algorithms with advice that may be untrusted, i.e., chosen by an adversary. For some problems, such as ski rental, the best possible tradeoff between consistency and robustness is known exactly \citep{WeiZh20,AngelopoulosDuJi24}. \Cref{thm:fragile-general} is a result in this direction for net values: the smaller the loss for correct predictions, the larger the fraction of the loss $\ell$ that some wrong predictions cause. \citet{ElenterAnDu24} observed that algorithms with an optimal tradeoff can lose much of their guarantee already for tiny errors. In contrast, the guarantee in \cref{thm:totals-robust}(i) degrades only in proportion to the error until some total exceeds its prediction by more than a small amount.

In concurrent work, \citet{Chen26} also studied consistency and robustness for predicted totals of goods, where the prediction error is multiplicative and unknown. The guarantees there are approximation factors for PROP1: for a fixed number of agents, an algorithm that achieves a constant factor smaller than $1$ for correct totals can keep a factor of order $1/\ln m$ for $m$ goods and arbitrary errors, whereas exact PROP1 for correct totals leaves a factor of order at most $m^{-1/(n+1)}$. Similarly, for maximin shares when goods can be exchanged later, \citet{HuangTe26} showed that exact guarantees for correct predictions can rule out any positive guarantee for wrong ones. Consistency and robustness have also been combined for other kinds of predictions. For goods and predictions of each agent's largest value, \citet{DuSu26} gave an algorithm that achieves a factor of $\frac12$ for PROP1 if the predictions are correct and of order $1/\log(nm)$ if they are arbitrarily wrong. For maximin shares of chores that can be exchanged later, \citet{HuangTe26chores} predicted the number of chores modulo a fixed period.

The algorithm of \citet{Chen26} and ours have a similar structure: both keep track of the share of her remaining goods that each agent still needs, derandomize a lottery with an exponential potential, and switch to a second stage for all agents if some total exceeds its prediction. The main differences are that our potential bounds each agent's loss in terms of her own $Q_i$, that small excesses do not start our second stage, that the inequalities are reversed for chores, and that we need additional rules for large items to lose only half an item for two agents.

Our guarantees are additive and therefore complement these results. \Cref{thm:totals-robust}(ii) gives agent $i$ almost her full share of the goods if $nK\sqrt{Q_i+\varepsilon^2}$ is small compared to $G_i$, but it says nothing about an agent whose share is smaller than this bound on her loss. In that case, a factor for PROP1 is more informative, and it does not depend on the number of goods if the predictions are correct. On the other hand, an additive guarantee is more informative if the goods are numerous and of similar value, and it remains meaningful if goods and chores partly cancel out. For instance, if two agents share $T$ goods worth $1$ each, both receive at least $\frac T2-\tilde O(\sqrt T)$, however wrong the predictions are.

\paragraph{Recent work on goods or on chores.} Approximate PROP1 has been studied without information and with predictions of each agent's largest value \citep{ChooFuNe26,DuSu26,NeohTe26gaps}. Among other results, \citet{NeohTe26gaps} showed that without information, no constant approximation of PROP1 is possible for goods and no factor better than $n$ for chores. \citet{ChenTa26} studied normalized goods and chores, including PROP1 for any number of agents and EF1 for two agents with chores. For frequency predictions, \citet{NeohTe26freq} showed that positive approximations of EF1 for goods exist exactly when there are at most four agents. They also bounded how much an approximation of epistemic envy-freeness up to any good degrades if the frequency predictions are noisy. \citet{MelissourgosPr26} studied approximate envy-freeness up to any good (EFX) \citep{GourvesMoTl14,CaragiannisKuMo19,PlautRo20} with predictions of all values, and \citet{CohenTeGo26} used predictions for online fair division with budget constraints, where separate predictions of the values and of the sizes of the goods allow less than joint ones. In concurrent work, \citet{ChenZh26} studied online maximin share guarantees for goods when each agent's share is known. There too, lower estimates of the shares allow positive guarantees, whereas upper estimates alone do not. In the same setting, \citet{BerlinEdFe26} showed that the best possible factor is $1/\ln n$ up to lower-order terms as $n$ grows, even if the agents' totals are known as well. All of these works consider goods or chores, but not mixed manna.

\paragraph{Predictions for other online problems.} Frequency predictions have also been used for online knapsack \citep{ImKuMo21} and bin packing \citep{AngelopoulosKaSh23}. For algorithms with predictions in general, we refer to \citet{LykourisVa21}, \citet{PurohitSvKu18} and the survey of \citet{MitzenmacherVa22}. Our loss in \cref{sec:errors} follows the idea of \citet{AnandGePa20} that predictions can be trained with a loss tailored to the online algorithm (see also \citealp{AnandGeKu21}). Predictions in the form of intervals or distributions have been studied for other online problems, such as ski rental \citep{DiakonikolasKoTz21,SunHuCh24}. The totals can be viewed as a small amount of advice in the sense of advice complexity \citep{BoyarFaKu17}, although they are real numbers rather than bits. Since each of them depends on the values of a single agent, they can be predicted separately for each agent.

\paragraph{Temporal fair division and unknown horizons.} In temporal fair division, the allocation must be fair after every item, and the items are often known in advance \citep{CooksonEbSh25,ElkindLaLa25}. If all values are known in advance, \citet{Chen26temporal} showed that PROP1 can be guaranteed after every item both for goods and for chores. For chores and three or more agents, however, \citet{Chen26temporal} and \citet{Teh27chores} showed that EF1 cannot be guaranteed after every item, not even up to a constant factor. \citet{ChoiLiTe27} showed that for three agents, EF1 after every item can be impossible for goods and for chores even if the agents almost agree on the value of every item. They also determined how much efficiency is lost when it is possible: for goods, the best total value under this requirement can be smaller than the optimum by a factor of up to $\frac{2R}{R+1}$ for two agents, but up to $R$ for three, where $R$ is the largest ratio between two agents' values for the same item. \citet{GoldbergRoTe26} studied how to minimize the sum of the largest envy after each good. \citet{ChoiLiTe26} studied mixed manna in this model. Two of their algorithms do not need to know the items in advance and are EF1 after every item: one for at most two types of items, and one for agents whose values agree after scaling them by known factors, which includes identical valuations. By \cref{thm:clash}, even for identical valuations, no online algorithm that knows the totals can combine EF1 for mixed manna with EF1 on goods or on chores. In our model, fairness is required only at the end, but the algorithm does not know when this is. With net values, this amounts to fairness at every possible end, which is weaker than fairness after every item but stronger than fairness at a known end. Without knowledge of the horizon, \citet{KahanaSeHa26} gave guarantees that hold after every item, up to an additive term that grows with the number of items. Uncertainty about the number of arrivals has also been studied in online resource allocation \citep{BalseiroKrKu23}.

\paragraph{Other sequential decision-making models.} In online house allocation, every agent receives a single item, earlier assignments can be changed when a new item arrives, and subsidies eliminate the remaining envy. \citet{TehCoCe26} studied how small the total subsidy can be, both without information about the future and with predictions. Fairness over time has also been studied in repeated matching, where the same items are matched to the agents in every round \citep{LimNeTe26}, in temporal slot assignment, where projects are assigned to time slots \citep{ElkindKrTe22}, and in temporal voting, where the agents jointly choose a candidate or a committee in every round \citep{Lackner20,BulteauHaPa21}; see \citet{ElkindObTe24} and \citet{Teh24} for overviews. Work on temporal voting has considered welfare and strategic behavior \citep{NeohTe24,ElkindNeTe24}, proportional representation \citep{ElkindObPe25,PhillipsElTe26,Teh26price,Teh26fjr,HazonScTe26,Teh27core}, undesirable candidates such as public chores \citep{NeohTe25,ElkindNeTe25} and changes between the committees of different rounds \citep{ZechBoEl24}. For proportional representation, \citet{Teh27core} showed that the core, a demanding requirement that \citet{PhillipsElTe26} adapted to this setting, is never empty. \citet{Teh27budget} studied participatory budgeting with a separate budget in every round, and showed that extended justified representation over all rounds can be achieved without increasing the total budget if each round may exceed its own budget by less than the cost of its most expensive project. In these voting models, every decision can affect all agents, whereas each of our items is given to a single agent.

\paragraph{Mixed manna offline.} The term mixed manna is due to \citet{BogomolnaiaMoSa17}, who studied competitive division of divisible items. For indivisible items, \citet{AzizCaIg22} introduced EF1 and PROP1 for mixed manna. They showed that EF1 allocations always exist, for example, via their double round-robin algorithm, and that EF1 can be combined with Pareto optimality for two agents. \citet{BhaskarSrVa21} extended the existence of EF1 allocations to more general valuations, and \citet{AzizMoSa20} showed that PROP1 can always be combined with Pareto optimality. For agents with different weights, \citet{GargSh24} studied relaxations of weighted envy-freeness for mixed manna, and \citet{Teh26} and \citet{LinLiTa26} independently showed that weighted EF1 allocations always exist. \citet{AzizBuLu26} proved that a lottery over EF1 allocations can be envy-free in expectation. \citet{AleksandrovWa20mm} introduced envy-freeness by parts, which requires EF1 for mixed manna together with EF1 for the allocation restricted to the items that each bundle's owner values positively, and to those that she values negatively, and showed that a modified double round-robin algorithm achieves it. Our notions of fairness on goods and on chores differ in that agent $i$ compares the items in $A_j$ that are goods (or chores) for $i$ rather than for $j$. The two notions coincide when every item is a good for all agents or a chore for all agents, and \cref{lem:drr} is the counterpart of their result for our notions. Two kinds of fairness have also been combined in repeated allocation, where \citet{IgarashiLaNa24} studied fairness over all rounds together with fairness in every single round. We refer to \citet{LiuLuSu24} for a survey on mixed fair division. To the best of our knowledge, fairness on goods and on chores has not been studied in an online setting.

\section{Proofs for Section~\ref{sec:net}}\label{app:net}

\Cref{alg:net} is the net-value algorithm of \cref{sec:net}, where each agent's values are divided by $|V_i|$ if $V_i\ne0$. The set $P$ is nonempty if some agent has a nonnegative net value, in which case the threshold rule applies. Otherwise, all net values are negative.

\begin{algorithm}[ht]
\caption{Net-value algorithm (scaled, $V_i\in\{-1,0,1\}$)}
\label{alg:net}
\begin{algorithmic}[1]
\STATE $P\gets\{i:V_i=1\}$; if $P=\emptyset$ and some agent $z$ has $V_z=0$, then $P\gets\{z\}$
\STATE all agents are active
\FOR{each arriving item $o$}
  \IF{$P\ne\emptyset$, $v_i(o)\le0$ for all $i\in P$, and $v_j(o)\ge0$ for some $j\notin P$}
    \STATE give $o$ to such an agent $j$
  \ELSIF{$P\neq\emptyset$}
    \STATE each active $i\in P$ becomes inactive if $v_i(A_i)+\frac{n-1}{n}\max\{g_i,v_i(o)\}\ge\frac1n$, unless no active agent in $P$ would remain; then one with the smallest left-hand side stays active
    \STATE give $o$ to an active $i\in P$ with the largest $v_i(o)$
  \ELSE
    \REPEAT
      \STATE let $r$ be an active agent with the largest $v_r(o)$
      \STATE if $r$ is the only active agent, or $v_r(A_r\cup\{o\})+\frac{n-1}{n}\max\{g_r,c_r\}\ge-\frac1n$ where $c_r$ takes $o$ into account, give $o$ to $r$; else $r$ becomes inactive
    \UNTIL{$o$ has been given to an agent}
  \ENDIF
\ENDFOR
\end{algorithmic}
\end{algorithm}

We prove a more general statement, which also covers inaccurate predictions and will be used again for \cref{thm:oblivious,thm:separate}. For each agent $i$, let $q_i$ be an arbitrary number, $w_i\ge0$ a share, and $b_i\in[0,1]$, where $\sum_iw_i=1$ and $\sum_i(1-b_i)\le1$. Consider the following variant of \cref{alg:net}. Agent $i$'s values are divided by $|q_i|$ if $q_i\ne0$. The set $P$ consists of the agents with $w_iq_i>0$, or, if there are none and some agent $z$ has $(1-w_z)q_z\ge0$, of one such agent $z$. Finally, agent $i$ uses $w_i$ and $b_i$ in place of $\frac1n$ and $\frac{n-1}n$ in her threshold and in her test, i.e., in lines~7 and~12. For $q_i=V_i$, $w_i=\frac1n$ and $b_i=\frac{n-1}n$, this is \cref{alg:net}.

\begin{lemma}\label{lem:general}
At every moment, every agent $i$ satisfies $v_i(A_i)+b_i\max\{g_i,c_i\}\ge\min\{w_iq_i,\ V_i-(1-w_i)q_i\}$, where $V_i$ is her net value for the items so far.
\end{lemma}

In words, agent $i$'s bundle is worth at least $w_iq_i$ to her or the other bundles are worth at most $(1-w_i)q_i$, up to a fraction $b_i$ of one item. The shares play the role of the weights in weighted fair division \citep{ChakrabortyIgSu21,Suksompong25}: for $q_i=V_i$, the bound at a possible end becomes $v_i(A_i)+b_i\max\{g_i,c_i\}\ge w_iV_i$. For $b_i=1$, this is weighted PROP1, which \citet{AzizMoSa20} combined with Pareto optimality offline, and for $b_i<1$, it is a stronger requirement.

\begin{proof}
Dividing agent $i$'s values and $q_i$ by the same positive number does not change the claim, so we assume that $q_i\in\{-1,0,1\}$.

\emph{Case 1: $P\ne\emptyset$.} An agent $i\notin P$ has $w_iq_i\le0$ and only receives items worth at least $0$ to her, so $v_i(A_i)\ge0\ge w_iq_i$. Let $i\in P$. Agents outside $P$ only receive items that are worth at most $0$ to every agent in $P$, so $V_i-v_i(A_i)\le\sum_{j\in P\setminus\{i\}}v_i(A_j)$. If $P=\{i\}$, then $v_i(A_i)\ge V_i\ge V_i-(1-w_i)q_i$, since $(1-w_i)q_i\ge0$ by the definition of $P$. Otherwise, $q_j=1$ for every $j\in P$.

Suppose first that $i$ became inactive when some item $o$ arrived. Let $B$ be her bundle and $g$ her largest outside good just before $o$ arrived, so that $v_i(B)+b_i\max\{g,v_i(o)\}\ge w_i$. Some other agent stayed active, so $o$ went to another agent, and $i$ received nothing afterwards. Therefore, $A_i=B$, and since $o$ and all items outside $B$ lie outside $A_i$, we have $g_i\ge\max\{g,v_i(o)\}$. Thus $v_i(A_i)+b_ig_i\ge w_i=w_iq_i$.

Suppose now that $i$ is active. Consider any $j\in P\setminus\{i\}$ with $A_j\ne\emptyset$, and let $h_j$ be the last item that $j$ received. When $h_j$ arrived, $j$ stayed active. If $j$ had met the threshold, then all active agents would have met it and $j$ would have been the one kept active, so $i$, who was active, would have become inactive. Hence $j$ did not meet the threshold. Since $A_j\setminus\{h_j\}$ was $j$'s bundle at that moment and the maximum in the threshold is at least $v_j(h_j)$, we obtain $v_j(A_j\setminus\{h_j\})+b_j\,v_j(h_j)<w_j$. Every item of $A_j$ was given to $j$ while $i$ was active, so $j$ valued it at least as much as $i$, and because $b_j\ge0$, the same inequality holds with $v_i$ in place of $v_j$. Since $h_j$ lies outside $A_i$ and $g_i\ge0$, we have $(1-b_j)v_i(h_j)\le(1-b_j)g_i$, and therefore $v_i(A_j)\le w_j+(1-b_j)g_i$, which also holds if $A_j=\emptyset$. Summing over $j$ and using $\sum_jw_j=1$ and $\sum_j(1-b_j)\le1$, we obtain $V_i-v_i(A_i)\le\sum_{j\in P\setminus\{i\}}v_i(A_j)\le(1-w_i)+b_ig_i$, where the first inequality was shown above. This gives $v_i(A_i)+b_ig_i\ge V_i-(1-w_i)q_i$.

\emph{Case 2: $P=\emptyset$.} Then $(1-w_i)q_i<0$ for every agent $i$, so $q_i=-1$ and $w_i<1$. Call agent $i$ \emph{safe} if $v_i(A_i)+b_i\max\{g_i,c_i\}\ge-w_i$, where $-w_i=w_iq_i$. Initially, every agent is safe. While two or more agents are active, an agent receives an item only if her test succeeds, and this test computes exactly the left-hand side of her safety condition after receiving the item, since her largest outside good does not change. An agent who does not receive an item keeps her bundle, and her largest outside good can only grow. Every agent therefore remains safe as long as two or more agents are active, and an inactive agent remains safe forever. It remains to consider the only active agent $k$ once all other agents are inactive. Since $q_k=-1$, it suffices to show that $v_k(A_k)+b_k\max\{g_k,c_k\}>V_k+1-w_k$.

Every other agent $r$ became inactive when some item $o_r$ arrived: at that moment, at least two agents were active, $r$ had the largest value for $o_r$ among them, and receiving $o_r$ would have made her unsafe. Let $B_r$ be her bundle, which she keeps from then on, and let $x_r=-v_r(o_r)$. An item that $r$ values at least $0$ cannot make her unsafe, so $x_r>0$. Let $H_r$ be the value of $\max\{g_r,c_r\}$ computed in her test, so that $H_r\ge x_r$ and $v_r(B_r)-x_r+b_rH_r<-w_r$. After $r$ became inactive, $o_r$ was eventually given to some agent $s(r)$ who was active at that moment, so $s(r)$ became inactive later than $r$ or $s(r)=k$. Since $r$ had the largest value for $o_r$ among the active agents, $v_{s(r)}(o_r)\le-x_r$. Let $H_k=\max\{g_k,c_k\}$ at the current moment. If $s(r)=k$, then $H_k\ge c_k\ge x_r$; otherwise, $s(r)$ held $o_r$ when she became inactive, so $H_{s(r)}\ge x_r$.

Join every agent $r\ne k$ to $s(r)$ by an edge of weight $x_r$. Since every edge leads to an agent who became inactive later or to $k$, these $n-1$ edges form a tree on the $n$ agents (\cref{fig:tree}), and the value $H_u$ of every agent $u$ is at least the weight of every edge at $u$. We claim that $\sum_ub_uH_u\ge\sum_{r\ne k}x_r$. For $t>0$, the edges of weight at least $t$ form a forest. If this forest has at least one edge, and $U$ is the set of agents on its edges, then $|U|$ exceeds the number of its edges by at least one, every agent $u\in U$ has $H_u\ge t$, and $\sum_{u\in U}b_u\ge|U|-\sum_u(1-b_u)\ge|U|-1$ as $\sum_u(1-b_u)\le1$. Hence the sum of $b_u$ over the agents with $H_u\ge t$ is at least the number of edges of weight at least $t$. Integrating over $t>0$ gives the claim.

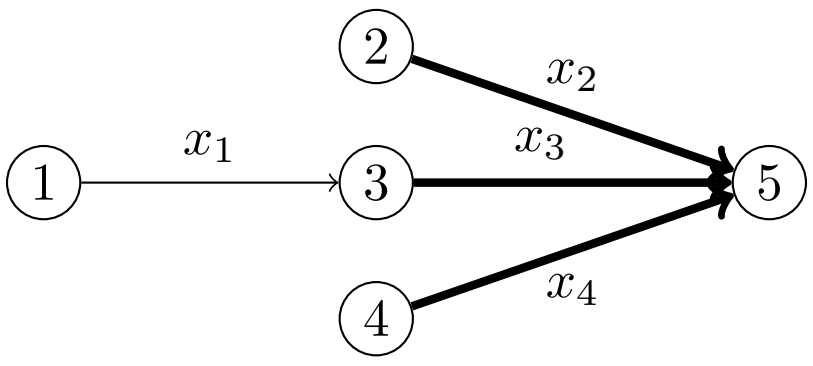
\begin{figure}[ht]
\centering
\begin{tikzpicture}[font=\small]
\foreach \name/\x/\y in {1/0/0,3/2.2/0,5/4.8/0,2/2.2/0.9,4/2.2/-0.9}{\node[circle,draw,inner sep=2pt] (\name) at (\x,\y) {$\name$};}
\draw[->] (1)--(3) node[midway,above] {$x_1$};
\draw[->,line width=1.6pt] (2)--(5) node[midway,above] {$x_2$};
\draw[->,line width=1.6pt] (3)--(5) node[pos=0.4,above] {$x_3$};
\draw[->,line width=1.6pt] (4)--(5) node[midway,below] {$x_4$};
\end{tikzpicture}
\caption{The tree in Case~2 of the proof of \cref{lem:general} for five agents who became inactive in the order $1,2,3,4$, so that $k=5$. An arrow leads from each agent $r\ne k$ to the agent $s(r)$ who received the chore that $r$ rejected, and its weight is the cost $x_r$ of this chore to $r$. Here, $x_1<t\le x_2,x_3,x_4$, so the edges of weight at least $t$ are the three thick ones, and the four agents on them have $H_u\ge t$.}
\label{fig:tree}
\end{figure}

Every item of $B_r$ was given to $r$ when $r$ had the largest value for it among the active agents, who included $k$, so $v_k(B_r)\le v_r(B_r)<x_r-b_rH_r-w_r$, where the second inequality is the condition under which $r$ became inactive. The bundles $B_r$ and $A_k$ contain all items so far. Using these bounds, $\sum_{r\ne k}w_r=1-w_k$ and the claim, we obtain
\[
v_k(A_k)+b_k H_k=V_k-\sum_{r\ne k}v_k(B_r)+b_k H_k>V_k+(1-w_k)-\sum_{r\neq k}x_r+\sum_u b_uH_u\ \ge\ V_k+1-w_k,
\]
which is the required inequality, as $H_k=\max\{g_k,c_k\}$.
\end{proof}

\begin{proof}[Proof of \cref{thm:net}]
\emph{The bound.} \Cref{lem:general} with $q_i=V_i$, $w_i=\frac1n$ and $b_i=\frac{n-1}n$ gives the bound, since at a possible end, both terms in the minimum are equal to $\frac{V_i}n$. For two agents, the bound reads $2v_i(A_i)+\max\{g_i,c_i\}\ge V_i$, which is EF1 by \cref{lem:two}. The fraction $\frac{n-1}n$ cannot be improved, even offline: if the only item is a chore of cost $1$ to every agent, its recipient $i$ has $v_i(A_i)=V_i=-1$ and $c_i=1$, so equality holds for her.

\emph{An envy-free agent.} With two agents, agent $i$ is envy-free if and only if $2v_i(A_i)\ge V_i$. If $|P|=1$, the agent $i\in P$ satisfies $v_i(A_i)\ge V_i\ge0$ by Case~1 of the proof of \cref{lem:general}, so she is envy-free. Otherwise, both agents have positive or both have negative net values. In these cases, as long as both agents are active, every item goes to the agent who values it more, so $v_1(A_1)\ge v_2(A_1)$ and $v_2(A_2)\ge v_1(A_2)$. If both are still active at the end, adding these inequalities and using $v_1(A_2)=V_1-v_1(A_1)$ and $v_2(A_1)=V_2-v_2(A_2)$ gives $2v_1(A_1)+2v_2(A_2)\ge V_1+V_2$, so one of the two agents is envy-free. Otherwise, let $r$ be the first agent to become inactive and $B$ her final bundle. The other agent $s$ receives every later item, so $v_s(A_s)=V_s-v_s(B)\ge V_s-v_r(B)$. Since $V_r=V_s$ after scaling, either $2v_r(B)\ge V_r$, or $2v_s(A_s)> V_s$.

\emph{Running time.} We maintain, for each agent, the value of her bundle, her largest outside good and her largest chore, which takes $O(n)$ time per item. If $P\neq\emptyset$, each threshold is checked in constant time. If $P=\emptyset$, whether an agent's test succeeds for the arriving item does not depend on which other agents become inactive before her. One pass therefore determines the agents whose tests succeed, and the item goes to the agent who comes first among them in the order of decreasing value for the item (or, if there is none, to the last active agent in this order). The active agents before her become inactive.
\end{proof}

The rule of \cref{alg:net} for negative net values resembles the algorithm of \citet{ZhouBaWu23} for maximin shares of chores, which also gives each chore to an active agent with the smallest cost, and all remaining chores to the last active agent. A difference is that in our rule, an agent becomes inactive only when receiving the current chore would violate her bound.

\paragraph{Keeping one agent active.} The following example shows that the rule of \citet{NeohPeTe26}, which gives all remaining items to agent~$1$ once all agents would become inactive, violates EF1 when chores are present.

\begin{example}\label{ex:dump}
Let $V_1=V_2=6$, and let items with values $(1,2)$, $(6,-2)$, $(-1,6)$ arrive, where the first number is agent~$1$'s value. The first two items go to agent~$2$, and agent~$1$ becomes inactive at the second. If the third item went to agent~$1$, she would value her bundle at $-1$ and agent~$2$'s bundle at $7$, and would still envy agent~$2$ after removing either her chore or the good of value $6$. \Cref{alg:net} keeps agent~$2$ active and gives her the third item.
\end{example}

In detail, after scaling, the values are $(\frac16,\frac13)$, $(1,-\frac13)$, $(-\frac16,1)$. At the first item, neither agent meets the threshold $\frac12$, and agent~$2$ values the item more. At the second item, agent~$1$ meets the threshold ($\frac12\max\{\frac16,1\}=\frac12$) and becomes inactive, so agent~$2$ receives it. At the third item, agent~$2$ meets the threshold ($\frac13-\frac13+\frac12\cdot1=\frac12$). If the item goes to agent~$1$, she values her bundle at $-\frac16$ and agent~$2$'s bundle at $\frac76$; removing the good of value $1$ or her own chore leaves envy. \Cref{alg:net} gives the item to agent~$2$; agent~$1$ then values the other bundle at $1$, and removing the good of value $1$ eliminates her envy.

\section{Proofs for Section~\ref{sec:errors}}\label{app:errors}

\subsection{Proof of Theorem~\ref{thm:errors}}\label{app:errors-bound}

\begin{proof}[Proof of \cref{thm:errors}]
Fix a moment, let $A$ be the current allocation, and let $V_i$, $g_i$ and $c_i$ refer to this moment. For a positive integer $N$, consider the instance that continues with $N$ further items, each of which has value $(\widehat V_i-V_i)/N$ to agent $i$, for every agent $i$. In this instance, every agent's net value is $\widehat V_i$, so the predictions are correct. Since the algorithm makes the same decisions on the items so far in both instances, its final allocation $A'$ in the longer instance extends $A$, and by assumption, $v_i(A'_i)+\frac{n-1}n\max\{g'_i,c'_i\}\ge\frac{\widehat V_i}{n}$, where $g'_i$ and $c'_i$ refer to $A'$. Each added item has absolute value $|\widehat V_i-V_i|/N$ to $i$, so the added items increase $\max\{g_i,c_i\}$ by at most this amount. Moreover, they increase $i$'s value for her bundle by at most $\widehat V_i-V_i$ if $\widehat V_i\ge V_i$, and do not increase it otherwise. Letting $N$ grow, we obtain $v_i(A_i)+\frac{n-1}n\max\{g_i,c_i\}\ge\frac{\widehat V_i}n-\max\{\widehat V_i-V_i,0\}$. The right-hand side is $\frac{V_i}n-\frac{n-1}n(\widehat V_i-V_i)$ if $\widehat V_i\ge V_i$, and $\frac{V_i}n-\frac1n(V_i-\widehat V_i)$ otherwise, so it equals $\frac{V_i}n-\ell(\widehat V_i,V_i)$ in both cases. For $n=2$, the bound reads $2v_i(A_i)+\max\{g_i,c_i\}-V_i\ge-|\widehat V_i-V_i|$, and $2v_i(A_i)-V_i=v_i(A_i)-v_i(A_j)$.
\end{proof}

\subsection{Proof of Theorem~\ref{thm:net-fragile}}\label{app:fragile}

We prove the following version of the theorem, which also bounds the size of the instances and compares the algorithm to the least-squares rule. If every agent's values are divided by $\widehat V_i$, each agent $i$ loses at most $\sigma\widehat V_i$ with this rule in the instances considered here.

\begin{theorem}\label{thm:fragile-general}
Let $n\ge2$, $\tau\ne1$ and $\eta\in(0,1]$. There is a number $C$ with the following property for all $\mu>0$, $\sigma\in(0,|1-\tau|]$ and all predictions $\widehat V_i>0$. Consider the instances with at most $C/\mu^2+C/\sigma^2$ items in which every agent $i$ satisfies $|v_i(o)|\le\mu\widehat V_i$ for every item $o$ and $\sqrt{Q_i}\le\sigma\widehat V_i$, where $Q_i=\sum_ov_i(o)^2$. Suppose that an online algorithm that is given only the predictions $\widehat V_i$ guarantees $v_i(A_i)\ge\frac{V_i}n-\frac{\eta}{100n}\,\sigma\widehat V_i$ for every agent $i$ in each of these instances in which all predictions are correct. Then in one of these instances, $V_i=\tau\widehat V_i$ for every agent $i$, and some agent $i$ has $v_i(A_i)\le\frac{V_i}n-(1-\eta)\,\ell(\widehat V_i,V_i)$.
\end{theorem}

This implies \cref{thm:net-fragile}: if an algorithm loses at most $b$ items whenever the predictions are correct, we let $\sigma=\min\{\mu,|1-\tau|\}$ and apply the theorem with a number $\mu'\le\mu$ in place of $\mu$ that satisfies $b\mu'\le\frac{\eta\sigma}{100n}$. The theorem also shows how consistency and robustness trade off: if an algorithm guarantees a loss of at most $c\,\sigma\widehat V_i$ for correct predictions, where $c\le\frac1{100n}$, then for wrong ones, it cannot guarantee a loss of less than $(1-100nc)\,\ell(\widehat V_i,V_i)$. We now prove \cref{thm:fragile-general}.

\paragraph{Setup.} Dividing agent $i$'s values by $\widehat V_i$, we may assume that $\widehat V_i=1$ for every $i$. We may also assume that $\mu\le1$. Indeed, for $\mu>1$, we can use the instances for $\mu=1$: since $\sigma\le|1-\tau|$ implies that $C+C/\sigma^2\le(1+|1-\tau|^2)C/\sigma^2$, only the number $C$ changes. Let $\chi=1$ if $\tau<1$ and $\chi=-1$ if $\tau>1$, and let $\Delta=\frac{\eta\sigma}{100n}$ be the loss that the algorithm may have when the predictions are correct. Consider a moment at which the items $S$ have arrived. As in \cref{sec:errors}, let $s_i=1-v_i(S)$ and $\rho_i=(\frac1n-v_i(A_i))/s_i$ be the value that is still missing for agent $i$'s prediction to be correct, and the share of it that she still needs. The adversary keeps the missing values nearly equal: it maintains a number $z\ne0$ with the sign of $\chi$ and numbers $\xi_i>0$ close to $1$ such that $s_i=\xi_iz$. Let $U=z\big(\sum_i\rho_i-1\big)$. If all $\xi_i$ are $1$, this is the value that all agents together still need beyond what is missing. We call an instance \emph{small} if it has at most $\frac C2\big(\frac1{\mu^2}+\frac1{\sigma^2}\big)$ items and every agent $i$ satisfies $|v_i(o)|\le\mu$ for every item $o$ and $Q_i\le\frac9{10}\sigma^2$. Let $B=3n(1+|1-\tau|)$. The first lemma shows that $U$ must stay tiny, since tiny items that make all predictions correct may follow.

\begin{lemma}\label{lem:slack}
Suppose that the instance so far is small and that every $s_i$ has the sign of $\chi$ and satisfies $|s_i|\le B$. If $\chi=1$, then $\sum_i\max\{\rho_i-\frac\Delta{s_i},0\}\le1$. If $\chi=-1$, then $\rho_i\ge-\frac\Delta{|s_i|}$ for every $i$ and $\sum_i\big(\rho_i+\frac\Delta{|s_i|}\big)\ge1$. In both cases, $U\le\Delta\sum_i\frac1{\xi_i}$.
\end{lemma}

\begin{proof}
Suppose that $k\ge\frac B\mu+\frac{10B^2}{\sigma^2}$ further items arrive, each worth $\frac{s_i}k$ to each agent $i$. They have absolute value at most $\mu$, and their squares add up to at most $\frac{\sigma^2}{10}$ for every agent. Since $C$ is large, we can choose $k$ such that this is one of the instances in the theorem. All predictions are now correct, so if agent $i$ receives a fraction $f_i$ of these items, then $v_i(A_i)+f_is_i\ge\frac1n-\Delta$, that is, $f_is_i\ge\rho_is_i-\Delta$. For $\chi=1$, this means that $f_i\ge\rho_i-\frac\Delta{s_i}$, and as the $f_i$ are nonnegative and add up to $1$, the claim follows. For $\chi=-1$, it means that $f_i\le\rho_i+\frac\Delta{|s_i|}$, and the claim follows in the same way. In both cases, multiplying $\chi\big(\sum_i\rho_i-1\big)\le\sum_i\frac\Delta{|s_i|}$ by $|z|$ gives the bound on $U$.
\end{proof}

The second lemma describes the bets. If the next item were worth $x\xi_i$ to each agent $i$, all missing values would change by the same factor. The adversary deviates from this slightly, by a number $\beta_i$ for each agent $i$.

\begin{lemma}\label{lem:bet}
Let $x,\beta_1,\dots,\beta_n$ be numbers such that $z+\beta_i$, $z-x$ and $z-x+\beta_i$ have the same sign as $z$ for every $i$. Suppose that the next item is worth $\frac{x}{z+\beta_i}s_i$ to each agent $i$, and let $z'=z-x$. Let $s_i'$, $\rho_i'$ and $U'$ be the values of $s_i$, $\rho_i$ and $U$ after the item has been allocated, where $U'$ is defined with $z'$, and let $R_i=1$ if agent $i$ receives the item and $R_i=0$ otherwise. Then
\[
s_i'=\frac{z'+\beta_i}{z+\beta_i}\,s_i,\quad\rho_i'-\rho_i=\frac x{z'+\beta_i}(\rho_i-R_i),\quad U'-U=-\sum_i\beta_i(\rho_i'-\rho_i).
\]
\end{lemma}

\begin{proof}
The first equation holds as $s_i'=s_i-\frac x{z+\beta_i}s_i$. The value that agent $i$ still needs decreases from $\rho_is_i$ by $R_i\frac x{z+\beta_i}s_i$. Dividing by $s_i'$ and multiplying by $z'+\beta_i$, we obtain
\begin{equation}\label{eq:one-item}
\rho_i'(z'+\beta_i)=\rho_i(z+\beta_i)-R_ix,
\end{equation}
which gives the second equation. Since exactly one $R_i$ is $1$, summing~\eqref{eq:one-item} over all agents gives $z'\sum_i\rho_i'-z\sum_i\rho_i=-x-\sum_i\beta_i(\rho_i'-\rho_i)$. The left-hand side is $U'+z'-U-z=U'-U-x$, which proves the third equation.
\end{proof}

Therefore, if $\beta_i=\varphi'(\rho_i)$ for a convex function $\varphi$, then $U+\sum_i\varphi(\rho_i)$ cannot decrease, whatever the algorithm does. For a number $\gamma>0$, we use the function $\varphi(\rho)=2\gamma\big(\rho+(1-\rho)\ln(1-\rho)\big)$ for $\rho<1$, with $\varphi'(\rho)=-2\gamma\ln(1-\rho)$, which is convex with $\varphi(0)=\varphi'(0)=0$. We have $\varphi(\rho)\le2\gamma\rho$ for $\rho\in[0,1)$, and $\varphi(-y)\le\gamma y^2$ for $y\ge0$, since $(1+y)\ln(1+y)\le y+\frac{y^2}2$. Let $\Phi=\sum_i\varphi(\rho_i)$. We choose $\varepsilon=\frac\eta4$ and $a=\frac\sigma9$ if $\chi=1$, and $\varepsilon=\frac\eta6$ and $a=\frac\sigma4$ if $\chi=-1$. In both cases, let $\gamma=\frac{\varepsilon a}8$, $\gamma_2=\frac{na}2$ and $d=c_0\min\{\mu,\sigma^2\}$, where the number $c_0>0$ depends only on $n$, $\tau$ and $\eta$ and is so small that $d\le\frac{\varepsilon a}{60}$ and $2.2d\le\mu$. Then $n\Delta=2.88\gamma$ if $\chi=1$ and $n\Delta=1.92\gamma$ if $\chi=-1$, and $\varepsilon\le\frac14$. The instance has four stages.

\paragraph{Stage 1: approaching the predictions.} Equal items of absolute value at most $d$ arrive, which are worth $1-\chi a$ in total to every agent. Afterwards, let $z=\chi a$, so that $s_i=z$ and $\xi_i=1$ for every $i$. Since all agents have the same values so far, their bundles are worth $1-\chi a$ in total, so $\sum_i\rho_i=1$ and $U=0$.

\paragraph{Stage 2: betting against the algorithm.} This stage consists of \emph{rounds} of two items, after which $z=\chi a$ again. Before each round, the stage ends if some agent $i$ has $\rho_i\ge1-\varepsilon$ (for $\chi=1$) or $\rho_i\le\frac\eta{2n}$ (for $\chi=-1$). For the first item of a round, the adversary uses \cref{lem:bet} with $x=\chi d$ and $\beta_i=\varphi'(\rho_i)$. Let $k$ be the agent who receives this item, and let
\[
e=\frac{\chi d}{\chi a+\beta_k},\quad A=1-\rho_k,\quad w=\frac{\gamma e^2}{A+e},\quad q=e+\frac w{\chi a+\beta_k},
\]
where $\rho_k$ and all $\beta_i$ refer to the start of the round. We will see that $e$, $A$ and $q$ are positive. For the second item, the adversary uses $x=-\chi d$, the same numbers $\beta_i$ for $i\ne k$, and $\beta_k-\frac wq$ instead of $\beta_k$. Let $l$ be the agent who receives the second item. The intuition is that whoever receives the first item now needs less, and the adversary uses this to offer her a slightly worse bet for the second item.

\emph{The effect of a round.} Let $\rho_i'$ be the needed shares after the first item, and $\rho_i^+$, $s_i^+$ and $\xi_i^+$ the values after the round. By~\eqref{eq:one-item}, an agent $i\ne k$ who does not receive the second item has $\rho_i^+=\rho_i$, and by \cref{lem:bet}, $s_i^+=s_i$ for every $i\ne k$. If $l\ne k$, then $\rho_l^+=\rho_l+\frac{\chi d}{\chi a+\beta_l}$. Finally, we have $\chi a+\beta_k-\frac wq=\frac{\chi d}q$ by the definition of $q$, so~\eqref{eq:one-item} and \cref{lem:bet} give $1-\rho_k'=\frac A{1-e}$ and $\xi_k^+=\frac{1-e}{1-q}\,\xi_k$. Moreover, $1-\rho_k^+=\frac{(1-q)A}{1-e}$ if $l=k$, and $\rho_k^+=(1-q)\rho_k'$ if $l\ne k$.

By \cref{lem:bet}, $U$ increases by $-\sum_i\varphi'(\rho_i)(\rho_i^+-\rho_i)+\frac wq(\rho_k^+-\rho_k')$ in the round. Therefore, $U+\Phi$ increases by $\frac wq(\rho_k^+-\rho_k')+\sum_i\delta_i$, where $\delta_i=\varphi(\rho_i^+)-\varphi(\rho_i)-\varphi'(\rho_i)(\rho_i^+-\rho_i)\ge0$. We claim that if $|\chi a+\beta_i|\ge\frac9{10}a$ for every $i$ and $A\ge\varepsilon$ at the start of the round, then $U+\Phi$ increases by at least $\frac{99}{100}wA$, which is at least $\frac{97}{100}\gamma e^2$. Under these conditions, $0<e\le\frac\varepsilon{54}$, so $wA=\frac{\gamma e^2A}{A+e}\ge\frac{54}{55}\gamma e^2$, which gives the second bound. For the first one, consider the two terms of the increase. If $l=k$, the first term is $\frac wq\cdot\frac{qA}{1-e}\ge wA$. If $l\ne k$, it is $-w\rho_k'$. In this case, $\rho_k$ decreases by $y=\rho_k-\rho_k'+q\rho_k'=e(1-\rho_k')+q\rho_k'=e+(q-e)\rho_k'$, and since $-\ln(1-u)\ge u+\frac{u^2}2$ for $u=\frac y{A+y}\in[0,1)$, we have $\delta_k=2\gamma\big((A+y)\ln(1+\frac yA)-y\big)\ge\frac{\gamma y^2}{A+y}$. If $(q-e)\rho_k'\ge0$, then $y\ge e$, so $\delta_k\ge w$, and the increase is at least $w(1-\rho_k')=\frac{wA}{1-e}$. Otherwise, let $\theta=\frac{|q-e|}e=\frac w{e|\chi a+\beta_k|}\le\frac{10\gamma e}{9aA}\le\frac{\varepsilon^2}{388A}$. Then $y=(1-\theta|\rho_k'|)e$, so $\delta_k\ge(1-2\theta|\rho_k'|)w$, and the increase is at least $w\big(\frac A{1-e}-2\theta|\rho_k'|\big)$. Since $|\rho_k'|\le\max\big\{1,\frac A{1-e}\big\}$ and $\varepsilon\le A$, we have $2\theta|\rho_k'|\le\frac A{100}$, which proves the claim. The same estimates give $|\ln\xi_k^+-\ln\xi_k|\le\frac{|q-e|}{1-\max\{e,q\}}\le\frac{1.03w}{|\chi a+\beta_k|}$. Hence $\xi_k$ can change only if $U+\Phi$ increases. More precisely, since this increase is at least $\frac{99}{100}wA$, $\ln\xi_k$ changes by at most $\frac{1.05}{A\,|\chi a+\beta_k|}$ times the increase of $U+\Phi$ in the round.

\emph{Bounds.} If the stage ends before its first round, then $U=0$ and $\xi_i=1$ for every $i$, which is all that we need in Stage~3. Suppose therefore that there is a round. We will see that before every round, all $\rho_i$ are at most $1-\varepsilon$ if $\chi=1$ and at most $1-\frac\eta5$ if $\chi=-1$. A round increases them by at most $\frac d{0.9a}\le\frac\varepsilon{54}$, so they are always less than $1$, and $\Phi$ is defined. We show by induction that $\sum_i|\ln\xi_i|\le\frac34$ at the start of every round and at the end of the stage. Since a single round changes this sum by less than $\frac1{100}$ by the estimates above, we may assume that it is at most $0.76$ at the moment that we consider. We also assume that the instance so far is small, and verify this below. Since $U+\Phi$ is nonnegative at the start of the stage and never decreases, $U\ge-\Phi$. \Cref{lem:slack} bounds $U$ from above.

If $\chi=1$, then $q\ge e$, so no $\xi_i$ ever decreases, and $\xi_i\ge1$. Hence $U\le n\Delta=2.88\gamma$. Let $X$ be the sum of the positive numbers $\rho_i$, and $Y$ the sum of the absolute values of the negative ones. By \cref{lem:slack}, $X\le1+\frac{n\Delta}a=1+0.36\varepsilon\le1.09$. Since $U=a(X-Y-1)$ and $\Phi\le2\gamma X+\gamma Y^2$, the bound $U\ge-\Phi$ gives $Y\le X-1+\frac\gamma a(2X+Y^2)\le\frac{5.06+Y^2}{32}$, so $Y\le0.16$ or $Y\ge31$. At the start of the stage, $U=0$ and thus $Y=X-1\le0.09$. Since a single round changes $Y$ by less than $1$, we always have $Y\le0.16$, and in particular, $\Phi\le2.3\gamma$. Before the stage ends, every $\rho_i$ lies between $-0.16$ and $1-\varepsilon$, so $A\ge\varepsilon$, and $-\frac a{100}\le\varphi'(\rho_i)\le\frac{\varepsilon a}4\ln\frac1\varepsilon\le\frac a{10}$.

If $\chi=-1$, then $q\le e$, so $\xi_i\le1$. Since $\sum_i\frac1{\xi_i}\le n-1+e^{0.76}\le1.57n$, we have $U\le1.57n\Delta\le3.1\gamma$. Before the stage ends, every $\rho_i$ is greater than $\frac\eta{2n}$, and $\Phi\le2\gamma\sum_i\rho_i$. Since $U=a(1-\sum_i\rho_i)$, the bound $U\ge-\Phi$ gives $\sum_i\rho_i\le\frac1{1-2\gamma/a}=\frac1{1-\eta/24}\le1+\frac\eta{23}$, and hence $\rho_i\le1+\frac\eta{23}-\frac{(n-1)\eta}{2n}\le1-\frac\eta5$ for every $i$. Thus, $A\ge\frac\eta5=\frac65\varepsilon$, and $0\le\varphi'(\rho_i)\le\frac{\eta a}{24}\ln\frac5\eta\le\frac a{10}$. When the stage ends, let $X$ and $Y$ be as above. By \cref{lem:slack}, every negative $\rho_i$ is at least $-\frac\Delta{|s_i|}$. At most one $\rho_i$ is negative, since only that of agent $k$ can decrease in a round, so $Y\le e^{0.76}\frac\Delta a\le0.05$. Now $a(1-X+Y)=U\ge-\Phi\ge-2\gamma X-\gamma Y^2$ gives $X\le1.1$. In all cases, we therefore have $\Phi\le2.3\gamma$.

We conclude that $U+\Phi$ increases by at most $5.4\gamma$ in total. By the bound on the change of $\ln\xi_k$ in a round, $\sum_i|\ln\xi_i|$ is thus at most $\frac{1.05\,\cdot\,5.4\gamma}{\varepsilon\,\cdot\,0.99a}\le\frac34$ if $\chi=1$, and at most $\frac{1.05\,\cdot\,5.4\gamma}{1.2\varepsilon\,\cdot\,0.9a}\le\frac34$ if $\chi=-1$, which completes the induction. Every round increases $U+\Phi$ by at least $\frac{97}{100}\gamma e^2$. Since $e\ge\frac d{1.1a}$ if $\chi=1$ and $e\ge\frac da$ if $\chi=-1$, there are at most $\frac{7a^2}{d^2}$ and $\frac{5.6a^2}{d^2}$ rounds, respectively. In particular, the stage ends. For $\chi=1$, no item of this stage has an absolute value greater than $e^{0.76}\cdot\frac{1.01d}{0.99}\le2.2d$ to any agent, and for $\chi=-1$, none greater than $1.12d$. Hence the squares of an agent's values in this stage add up to at most $14\cdot2.2^2a^2\le0.88\sigma^2$ if $\chi=1$ and to at most $11.2\cdot1.12^2a^2\le0.88\sigma^2$ if $\chi=-1$.

\paragraph{Stage 3: the net values move away from the predictions.} Let $j$ be an agent with $\rho_j\ge1-\varepsilon$ if $\chi=1$ and with $\rho_j\le\frac\eta{2n}$ if $\chi=-1$. The adversary sends items with $x=-\chi d'$, for some $d'\le d$, and uses \cref{lem:bet} with $\beta_j=\chi\gamma_2$ and $\beta_i=0$ for all other agents $i$. Then $\xi_i$ does not change for $i\ne j$, the ratio of $s_j$ and $z+\chi\gamma_2$ does not change either, and $U+\chi\gamma_2\rho_j$ stays constant. Thus, every item is worth $-\chi\xi_id'$ to each agent $i\ne j$ and $-\chi\frac{\xi_j}{1+n/2}d'$ to $j$, where $\xi_j$ refers to the start of this stage. The adversary chooses $d'$ and the number of items such that $s_j=1-\tau$ at the end. This is possible as $|s_j|\le2.2a<\sigma\le|1-\tau|$ at the start.

Consider the end of this stage. Since $|z|\le\frac{1+n/2}{\xi_j}|s_j|$, \cref{lem:slack} gives $U\le\Delta\sum_{i\neq j}\frac1{\xi_i}+\Delta\frac{1+n/2}{\xi_j}$, where the $\xi_i$ again refer to the start. This is at most $\frac32n\Delta=4.32\gamma$ if $\chi=1$, and at most $\big(1.57+\frac12e^{0.76}\big)n\Delta\le5.1\gamma$ if $\chi=-1$. Since $U\ge-2.3\gamma$ at the start, $\chi\rho_j$ has decreased by at most $\frac{7.4\gamma}{\gamma_2}\le\frac{2\varepsilon}n$. Hence $\rho_j\ge1-\varepsilon-\frac{2\varepsilon}n\ge1-\frac\eta2$ if $\chi=1$, and $\rho_j\le\frac\eta{2n}+\frac{2\varepsilon}n\le\frac\eta n$ if $\chi=-1$.

\paragraph{Stage 4: equal net values.} Finally, tiny items that are worth $0$ to $j$ bring the net value of every other agent to $\tau$. Since $v_j(A_j)=\frac1n-\rho_js_j$ and $s_j=1-\tau$, agent $j$ loses $\frac\tau n-v_j(A_j)=\big(\rho_j-\frac1n\big)(1-\tau)$. For $\chi=1$, this is at least $\big(\frac{n-1}n-\frac\eta2\big)(1-\tau)\ge(1-\eta)\frac{n-1}n(1-\tau)=(1-\eta)\,\ell(1,\tau)$. For $\chi=-1$, it is at least $\frac{1-\eta}n(\tau-1)=(1-\eta)\,\ell(1,\tau)$.

\paragraph{The size of the instance.} Since $\xi_i\le2.2$ always, and $\xi_j\ge1$ if $\chi=1$ and $\xi_j\ge\frac25$ if $\chi=-1$, the bounds above give $|s_i|\le B$ throughout. Therefore, in Stages~1, 3 and~4, the absolute values of an agent add up to at most $3B$ in total. If the items of these stages have absolute value of order $d$, there are $O(1/d)$ of them, and their squares add up to $O(d)$, where the constants depend only on $n$, $\tau$ and $\eta$. Since $d\le c_0\sigma^2$, the latter is at most $\frac{\sigma^2}{50}$ if $c_0$ is small enough. Hence $Q_i\le\frac9{10}\sigma^2$ always. Moreover, $\frac1d\le\frac1{c_0}\big(\frac1\mu+\frac1{\sigma^2}\big)$, and the number of items in Stage~2 is at most $\frac{14a^2}{d^2}\le\frac{\sigma^2}{c_0^2\min\{\mu,\sigma^2\}^2}\le\frac1{c_0^2}\big(\frac{|1-\tau|^2}{\mu^2}+\frac1{\sigma^2}\big)$. Hence the instance is small if $C$ is large enough, which completes the proof of \cref{thm:fragile-general}.\qed

Since the number of items is bounded, the adversary can add items worth $0$ at the end, so the theorem also holds if the algorithm knows the number of items.

\paragraph{Negative predictions.} If all predictions are negative, we scale them to $-1$. The missing values are then $s_i=-1-v_i(S)$, the needed shares are $\rho_i=(-\frac1n-v_i(A_i))/s_i$, and $\chi=1$ if and only if $\tau>1$. The items of Stage~1 are worth $-1-\chi a$ in total to every agent, and the rest of the proof is the same.

\paragraph{Predictions with different signs.} If some predictions are positive and others are negative, the loss can be smaller. For example, consider two agents with $\widehat V_1>0>\widehat V_2$, and suppose that $V_1\ge0\ge V_2$. The net-value algorithm gives an item to agent~$2$ only if it is not a good for agent~$1$ and not a chore for agent~$2$. Hence $v_1(A_1)\ge V_1\ge\frac{V_1}2$ and $v_2(A_2)\ge0\ge\frac{V_2}2$, so neither agent loses anything, no matter how large the errors are.

\subsection{Proof of Theorem~\ref{thm:oblivious}}\label{app:oblivious}

For the set $S$ of items so far, let $D_i=\frac1nv_i(S)-v_i(A_i)$ be agent $i$'s loss. We first show how to keep all of these losses small if the items are fixed in advance and have absolute value at most $1$. The following rule gives each item to a random agent. Agents who have fallen behind receive goods with a slightly higher and chores with a slightly lower probability.

\begin{lemma}\label{lem:balance}
Suppose that the items and their order are fixed in advance, and that all items have absolute value at most $1$. Let $\delta\in(0,\frac12]$, and let $\overline K_t=9\ln(2nt/\delta)$ for $t\ge1$. As long as $|D_i|\le \overline K_t$ for every agent $i$ when the $t$-th item $o$ arrives, let it go to agent $i$ with probability
\begin{equation}\label{eq:balance}
p_i=\frac1n+\frac1{2n\overline K_t}\Big(D_iv_i(o)-\frac1n\sum_jD_jv_j(o)\Big).
\end{equation}
Then with probability at least $1-\delta$, $|D_i|\le \overline K_t$ holds after $t$ items for every agent $i$ and every $t$.
\end{lemma}

\begin{proof}
The numbers $p_i$ add up to $1$ and lie in $[0,\frac2n]$, since the difference in parentheses is at most $2\overline K_t$ in absolute value. Let $D$ be the vector of the losses before the $t$-th item $o$ arrives, let $w_i=v_i(o)$, let $W$ be the diagonal matrix with entries $w_1,\dots,w_n$, and let $\mathcal A=W(I-\frac1n\mathbf 1\mathbf 1^\top)W$, where $\mathbf 1$ is the all-ones vector. This matrix is symmetric and positive semidefinite, and its eigenvalues are at most $1$, since $|w_i|\le1$. Let $c=2n\overline K_t$. If agent $r$ receives $o$, then $D_i$ changes by $\frac{w_i}n-w_i$ for $i=r$ and by $\frac{w_i}n$ otherwise. Therefore, the expected change of $D_i$ is $\frac{w_i}n-p_iw_i=-\frac{w_i}c\big(D_iw_i-\frac1n\sum_jD_jw_j\big)$, which means that the expected change of $D$ is $-\frac1c\mathcal AD$.

\emph{One step.} Let $\theta\in\mathbb R^n$ have Euclidean norm at most $\frac13$, let $u_i=\theta_iw_i$ and $\bar u=\frac1n\sum_iu_i$. The change of $\theta^\top D$ is $X=\bar u-u_r$. We have $|X|\le\frac23$, and hence $e^X\le1+X+\frac23X^2$. Moreover, $\mathbb E\,X^2=\sum_ip_i(u_i-\bar u)^2\le\frac2n\sum_i(u_i-\bar u)^2=\frac2n\theta^\top\mathcal A\theta$. Let $D'$ be the vector of the losses after the item, and let $\theta'=\big(I-\frac1c\mathcal A\big)\theta$. Then
\[
\mathbb E\,e^{\theta^\top D'}\le e^{\theta^\top D}\Big(1-\tfrac1c\theta^\top\mathcal AD+\tfrac4{3n}\theta^\top\mathcal A\theta\Big)\le\exp\Big(\theta'^\top D+\tfrac4{3n}\theta^\top\mathcal A\theta\Big).
\]

\emph{All steps.} We say that the rule \emph{stops} with the $t$-th item if $|D_i|>\overline K_t$ for some $i$ after this item, and it has not stopped before. Since $\overline K_t$ increases with $t$, \eqref{eq:balance} can be applied until the rule stops. Let $D^t$ be the vector of losses after $t$ items, and let $Z_t(\theta)$ be the expectation of $e^{\theta^\top D^t}$, where outcomes in which the rule has stopped before the $t$-th item was allocated count as $0$. We show by induction that $Z_t(\theta)\le e^{s_t|\theta|^2}$ for every $t\ge1$ and every $\theta$ with $|\theta|\le\frac13$, where $s_t=\frac{27}{20}\overline K_t$. Let $t\ge1$. We apply the bound for one step to all outcomes in which the rule has not stopped before the $t$-th item arrives. Since $|\theta'|\le|\theta|$, the claim for $t-1$, or $D^0=0$ if $t=1$, and $s_{t-1}\le s_t$ yield $Z_t(\theta)\le\exp\big(s_t|\theta'|^2+\frac4{3n}\theta^\top\mathcal A\theta\big)\le e^{s_t|\theta|^2}$. For the last inequality, note that $|\theta'|^2=|\theta|^2-\frac2c\theta^\top\mathcal A\theta+\frac1{c^2}|\mathcal A\theta|^2\le|\theta|^2-\frac1c\big(2-\frac1c\big)\theta^\top\mathcal A\theta$, since the eigenvalues of $\mathcal A$ lie in $[0,1]$. Since $\overline K_t\ge9\ln8$ and hence $c\ge74$, we have $\frac{s_t}c\big(2-\frac1c\big)=\frac{27}{40n}\big(2-\frac1c\big)\ge\frac4{3n}$.

\emph{The probability of stopping.} If the rule stops with the $t$-th item, then $e^{\theta^\top D^t}\ge e^{\overline K_t/3}$ for one of the $2n$ vectors $\theta=\pm\frac13e_i$, where $e_i$ is the $i$-th unit vector. The probability of this is therefore at most $2n\,e^{s_t/9-\overline K_t/3}=2n\,e^{-11\overline K_t/60}=2n\big(\frac\delta{2nt}\big)^{33/20}$. Since $\sum_{t\ge1}t^{-33/20}\le1+\int_1^\infty t^{-33/20}\,dt=\frac{33}{13}$, the probability that the rule ever stops is at most $\frac{33}{13}\big(\frac\delta{2n}\big)^{13/20}\delta\le\frac{33}{13}\big(\frac18\big)^{13/20}\delta<\delta$.
\end{proof}

For two agents, \eqref{eq:balance} is the self-balancing walk of \citet{AlweissLiSa21} for the vectors $\frac12(v_1(o),-v_2(o))$, up to constants. The lemma extends it to $n$ agents who only need their proportional shares.

\paragraph{Unknown scales.} If the values can be larger than $1$, we apply this rule to normalized values. Let $M_{i,t}$ be the largest absolute value of the first $t$ items to agent $i$, and let the \emph{normalized value} of the $t$-th item $o$ to her be $v_i(o)/M_{i,t}$, or $0$ if $M_{i,t}=0$. These values are known when $o$ arrives, their absolute values are at most~$1$, and they are fixed in advance if the items are. Let $B_{i,t}$ be agent $i$'s loss after $t$ items with respect to the normalized values. The $s$-th item changes $D_i$ by $M_{i,s}(B_{i,s}-B_{i,s-1})$, so summation by parts gives $D_i=M_{i,t}B_{i,t}-\sum_{s<t}(M_{i,s+1}-M_{i,s})B_{i,s}$ after $t$ items. Since $M_{i,s}$ does not decrease in $s$, this implies that $|D_i|\le2M_{i,t}\max_{s\le t}|B_{i,s}|$. Therefore, if the normalized losses never exceed the limits $\overline K_t$ in \cref{lem:balance}, then every agent loses at most $2\overline K_t=K_t$ items after every number $t$ of items. We call the rule of \cref{lem:balance} for normalized values the \emph{balancing rule}. The lemma and its proof extend to separate losses for each agent's goods and chores: we use the loss on the side of $o$ in~\eqref{eq:balance} and the limits $9\ln(4nt/\delta)$ instead of $\overline K_t$, since there are then $2n$ losses instead of $n$. In particular, if the items are fixed in advance, no predictions are needed to lose only $O(\log(nt/\delta))$ items on goods, on chores and for mixed manna at the same time.

\paragraph{Better bounds.} If the number of items is known to be at most $T$, the balancing rule can be replaced by the algorithm of \citet[Theorem~4]{HalpernPsVe25} for multicolor discrepancy, which builds on \citet{KulkarniReRo24}. Giving an item to agent $r$ adds the vector $\frac1n(w_1,\dots,w_n)-w_re_r$ to the vector of the normalized losses, where $w_i$ is the normalized value of the item to agent $i$ and $e_r$ is the $r$-th unit vector. For $r=1,\dots,n$, the average of these vectors is $0$, and their Euclidean norm is at most $1$, so their theorem applies. If the items are fixed in advance, then with probability at least $1-\delta$, every agent loses at most $46\sqrt{\ln(2nT/\delta)}$ items at every moment. Unlike the balancing rule, this algorithm is not known to be efficient. For two agents, however, the algorithm of \citet{AdenAli26} achieves a bound of the same order in linear time.

\paragraph{The algorithm.} In the \emph{first stage}, each item goes to the agent chosen by the balancing rule, as long as after this item, the $t$-th one, $|B_{i,t}|\le\overline K_t$ holds for every agent $i$. If the next item $o$ would violate this, the \emph{second stage} starts with $o$. Let $S$ be the set of items before $o$. From now on, the algorithm uses the variant of \cref{alg:net} in \cref{app:net} with the numbers $q_i=\widehat V_i-v_i(S)$, the shares $w_i=\frac1n$ and $b_i=\frac{n-1}n$, and the original values, and ignores the items in $S$.

\begin{proof}[Proof of \cref{thm:oblivious}]
\emph{Part (ii).} If the items and their order are fixed in advance, then until the second stage starts, the algorithm makes the same choices as the balancing rule would make alone. With probability at least $1-\delta$, the latter always keeps $|B_{i,t}|\le\overline K_t$ for every $i$. In this case, the second stage never starts, and every agent loses at most $K_t$ items after every $t$.

\emph{Part (i).} Let $M_i$ be the largest absolute value of an item so far to agent $i$. In the first stage, she loses at most $K_tM_i$ after $t$ items, which is less than claimed. Consider a moment in the second stage, after $t$ items in total, and let $V_i'$ and $A_i'$ refer to the items of this stage only. By \cref{lem:general}, $v_i(A_i')\ge\min\{\frac{q_i}n,\,V_i'-\frac{n-1}nq_i\}-\frac{n-1}nM_i$. The part of agent $i$'s bundle from the first stage is worth at least $\frac1nv_i(S)-K_tM_i$ to her, since $K_t$ increases with $t$. Together, these bounds give $v_i(A_i)\ge\frac1nv_i(S)+\min\{\frac{q_i}n,\,V_i'-\frac{n-1}nq_i\}-(K_t+1)M_i$. As $V_i=v_i(S)+V_i'$ and $q_i=\widehat V_i-v_i(S)$, the first two terms add up to $\min\{\frac1n\widehat V_i,\,V_i-\frac{n-1}n\widehat V_i\}$, which is $\frac{V_i}n-\ell(\widehat V_i,V_i)$.
\end{proof}

The algorithm takes $O(n)$ time per item. The proof of part~(i) works for every way of balancing the items in the first stage, and also if $\overline K_t$ is replaced by any other limit that does not decrease in $t$. Against an adaptive adversary, the term $\ell(\widehat V_i,V_i)$ in part~(i) is unavoidable even for algorithms that may lose $K_t+1$ items when the predictions are correct. To see this, let every prediction be $\widehat V$ and apply \cref{thm:fragile-general} with $\mu=1/\widehat V$ and a fixed $\sigma$. The theorem only considers instances with $O(\widehat V^2)$ items of absolute value at most $1$, for which $K_t+1=O(\log\widehat V)$ is less than $\frac{\eta}{100n}\sigma\widehat V$ if $\widehat V$ is large.

\paragraph{The least-squares rule.} A simple deterministic alternative is to give each item to the agent for whom $\sum_iD_i^2$ becomes smallest. If the recipient of an item $o$ were chosen uniformly at random, the change of $D_i$ would be $\frac1nv_i(o)-v_i(o)$ with probability $\frac1n$ and $\frac1nv_i(o)$ otherwise, which is $0$ in expectation, so $D_i^2$ would increase in expectation by $\big(\frac1n(1-\frac1n)^2+\frac{n-1}n\cdot\frac1{n^2}\big)v_i(o)^2=\frac{n-1}{n^2}\,v_i(o)^2$. The rule is at least as good, so at every moment and against every adversary, $\sum_iD_i^2\le\frac{n-1}{n^2}\sum_iQ_i$, where $Q_i=\sum_ov_i(o)^2$. In particular, if $Q_i\le Q$ for every agent, then nobody loses more than $\sqrt Q$. If the rule is applied to the normalized values, then no normalized loss exceeds $\sqrt t$ after $t$ items. Since $|D_i|\le2M_{i,t}\max_{s\le t}|B_{i,s}|$ as shown above, every agent then loses at most $2\sqrt t$ items. By \cref{thm:weighted}(ii), this order is best possible for every fixed $n$ without predictions, and even if each agent's total value of goods is known. Against an adaptive adversary, the best possible order of envy is also $\sqrt T$ for $T$ items \citep{HalpernPsVe25}.

\section{Proofs for Section~\ref{sec:which}}\label{app:which}

\subsection{Two Agents}\label{app:which-two}

\paragraph{Absolute totals for two agents.} Recall that item $o$ is favorable to agent $i$ if $o\in A_i$ and $v_i(o)>0$, or $o\notin A_i$ and $v_i(o)<0$. For two agents, $v_i(A_i)-v_i(A_j)$ is the sum of $|v_i(o)|$ over the items $o$ favorable to $i$ minus the sum over all other items, and the items that EF1 allows agent $i$ to remove (goods of $i$ in $A_j$ and chores of $i$ in $A_i$) are exactly the items with $v_i(o)\ne0$ that are not favorable to $i$. Hence, by \cref{lem:two}, agent $i$ is EF1 if and only if twice the absolute value of the items favorable to her, plus the largest absolute value of an item not favorable to her, is at least $G_i+C_i$. We divide agent $i$'s values by $G_i+C_i$ when this total is positive, and leave them unchanged otherwise.

\begin{algorithm}[ht]
\caption{Absolute-value algorithm (two agents; positive absolute totals scaled to $1$)}
\label{alg:abs}
\begin{algorithmic}[1]
\STATE both agents are active; $F_i$ denotes the absolute value of the items currently favorable to $i$, and $u_i$ the largest absolute value of an item not favorable to $i$, or $0$ if there is none
\FOR{each arriving item $o$}
  \IF{$v_1(o)v_2(o)\le0$}
    \STATE give $o$ to agent~$1$ if $v_1(o)>0$ or $v_2(o)<0$, and to agent~$2$ otherwise
  \ELSE
    \STATE each active $i$ with $F_i+\frac12\max\{u_i,|v_i(o)|\}\ge\frac12$ becomes inactive, except that if no active agent would remain, an active agent with the smallest left-hand side stays active
    \STATE let $r$ be an active agent with the largest $|v_r(o)|$; give $o$ to $r$ if $o$ is a good for both agents, and to the other agent if $o$ is a chore for both
  \ENDIF
\ENDFOR
\end{algorithmic}
\end{algorithm}

\begin{lemma}\label{lem:absolute}
If $G_i+C_i$ is known for each of two agents $i$, then \cref{alg:abs} guarantees EF1.
\end{lemma}

\begin{proof}
An item with $v_1(o)v_2(o)\le0$ is favorable to every agent who does not value it at $0$. For example, if $v_1(o)>0>v_2(o)$, it goes to agent~$1$ and is a good in her bundle and a chore outside agent~$2$'s bundle. If one agent's absolute total is $0$, this rule makes every item of nonzero value favorable to the other agent, and both are envy-free. We may therefore assume that both absolute totals are positive and have been scaled to $1$.

Every item with $v_1(o)v_2(o)>0$ is favorable to exactly one agent, whom we call its \emph{holder}. \Cref{alg:abs} chooses the holder and allocates the item accordingly. The items of nonzero value that are not favorable to $i$ are exactly those held by the other agent $j$. If $i$ became inactive, she met the threshold, and the arriving item was held by $j$. Afterwards, her favorable value and $u_i$ can only grow, so $2F_i+u_i\ge1$ at the end.

Now suppose that $i$ is active at the end. If no item is held by $j$, then $F_i=1$. Otherwise, let $h$ be the last item held by $j$. Just before $h$ arrived, $j$ did not meet the threshold. Otherwise, since $i$ is still active at the end, $j$ would have become inactive at that moment and could not have become the holder of $h$. Since the maximum in the threshold is at least $|v_j(h)|$, this gives $F_j+\frac12|v_j(h)|<\frac12$. Every item held by $j$ was chosen while $i$ was active, so its absolute value to $j$ is at least its absolute value to $i$. The sum of these absolute values to $i$, counting only half of $h$, is therefore less than $\frac12$. The total absolute value of the items held by $j$ is then less than $\frac12+\frac12|v_i(h)|\le\frac12+\frac12u_i$. These are exactly the items of nonzero value that are not favorable to $i$, so $F_i+\frac12u_i>\frac12$. Thus $2F_i+u_i\ge1$ in every case, which is EF1.
\end{proof}

The proof also works for unequal shares: if $\frac12$ is replaced on the right-hand side of the threshold by numbers $w_1,w_2\ge0$ with $w_1+w_2=1$, then $F_i+\frac12u_i\ge w_i$ at the end for both agents. Moreover, it only uses the absolute values and which items are favorable to whom, so it also applies if only goods or only chores are considered.

\paragraph{Functions of the two totals.} We now prove \cref{thm:scalar}. If $f(G,C)=h(G+C)$ or $f(G,C)=h(G-C)$ for a strictly monotone $h$, the algorithm can compute $G_i+C_i$ or $V_i$ from $f(G_i,C_i)$, so sufficiency follows from \cref{lem:absolute,thm:net}. For necessity, we call an item \emph{common} if it is a good for both agents or a chore for both agents. As seen above, each common item is favorable to exactly one agent. For agent $i$, write $D_i=v_i(A_i)-v_i(A_j)$. By the identity at the start of this section, $D_i$ is the absolute value of the items favorable to $i$ minus that of the others, and $i$ is EF1 if and only if $D_i$ plus the largest absolute value of an item not favorable to her is nonnegative.

\begin{lemma}\label{lem:odd}
Consider two agents, and let $0<\varepsilon<x$. Suppose that an odd number of common items arrive, each of absolute value $x$ to both agents; let $a$ be the agent to whom more of them are favorable, and $b$ the other agent. Next, a common item of absolute value $x+\varepsilon$ to $a$ and $x-\varepsilon$ to $b$ arrives. If the instance can then end with a single common item of absolute value in $(0,x-\varepsilon)$ to both agents, and also with a single common item of absolute value greater than $x+\varepsilon$ to both agents, then the adversary can choose the last item so that the final allocation is not EF1.
\end{lemma}

\begin{proof}
After the first items, $D_a=dx$ and $D_b=-dx$ for an odd $d\ge1$. If $d\ge3$, or if $d=1$ and the next item is favorable to $a$, then afterwards $D_b\le-2x+\varepsilon$. The adversary then sends the item of absolute value less than $x-\varepsilon$, after which $D_b<-x$. Since every item has absolute value at most $x$ to $b$, she is not EF1. Otherwise, $d=1$ and the next item is favorable to $b$, so that $D_a=D_b=-\varepsilon$. The adversary then sends the item of absolute value greater than $x+\varepsilon$. The agent to whom it is not favorable has $D_i=-\varepsilon-y$, where $y$, its absolute value to her, is the largest absolute value of any item to her, so she is not EF1.
\end{proof}

\begin{proof}[Proof of \cref{thm:scalar}]
Suppose that some online algorithm guarantees EF1 for two agents when given $f(G_i,C_i)$.

\emph{$f$ is injective in each argument.} Fix $C_0\ge0$, and suppose that $s(G)=f(G,C_0)$ is not injective on $[0,\infty)$. We first find an open interval $I\subset(0,\infty)$ and a number $w>\sup I$ such that every $L\in I$ has some $U\ge w$ with $s(U)=s(L)$. Take $u<v$ with $s(u)=s(v)$. If $s$ is constant on $[u,v]$, let $I$ be an open interval whose closure lies in $(u,v)$, and let $w=v$. Otherwise, take $w\in(u,v)$ with $s(w)\ne s(u)$. By continuity, there is an open interval $I$ whose closure lies in $(u,w)$ and on which $s$ takes only values strictly between $s(u)$ and $s(w)$, and by the intermediate value theorem, each of these values is also taken in $(w,v)$.

Now choose $x>0$ and even integers $p\ge2$ and $q\ge0$ with $qx=C_0$ and $[px,(p+1)x]\subset I$; if $C_0>0$, take $x=C_0/q$ for a large even $q$. Let $L=(p+\frac12)x$, and take $U\ge w$ with $s(U)=s(L)$, so that $px<L<(p+1)x<U$. The adversary announces $s(L)$ for both agents and sends $q$ common chores and $p-1$ common goods, each of absolute value $x$ to both agents; this is an odd number of items. With $a$ and $b$ as in \cref{lem:odd}, a good worth $x+\varepsilon$ to $a$ and $x-\varepsilon$ to $b$ follows, so that both chores totals are $C_0$ and the goods totals are $px\pm\varepsilon$. A final good worth $L-px\mp\varepsilon$ makes both goods totals $L$, and one worth $U-px\mp\varepsilon$ makes both $U$; either way, the announcement is correct. For small $\varepsilon>0$, the former has value in $(0,x-\varepsilon)$ and the latter value greater than $x+\varepsilon$ to both agents, so \cref{lem:odd} gives a contradiction. Exchanging the roles of goods and chores shows in the same way that $C\mapsto f(G_0,C)$ is injective for every $G_0\ge0$.

A continuous injective function on an interval is strictly monotone. Moreover, as $f(1,C)-f(0,C)$ is continuous in $C$ and never $0$, the functions $G\mapsto f(G,C)$ are either all increasing or all decreasing, and the same holds for the functions $C\mapsto f(G,C)$. Replacing $f$ by $-f$ if necessary, we may assume that $f$ is strictly increasing in $G$.

\emph{$f$ increases in both totals.} Fix an odd $N\ge3$, $x>0$ and nonnegative integers $p,q$ with $p+q=N-1$, and let $P=(px,qx)$. We claim that $f(P+(x,0))=f(P+(0,x))$. Otherwise, let $e$ and $e'$ be the vectors $(1,0)$ and $(0,1)$, ordered so that $f(P+xe)<f(P+xe')$, and choose $y$ with $f(P+xe)<y<\min\{f(P+xe'),f(P+2xe)\}$. The adversary announces $y$ for both agents and sends $p$ common goods and $q$ common chores, each of absolute value $x$ to both agents, except that the last of these $N-1$ items has absolute value $x+\varepsilon$ to $a$ and $x-\varepsilon$ to $b$, with $a$ and $b$ as in \cref{lem:odd} after the first $N-2$ items. Afterwards, the two agents' totals are $P\pm\varepsilon e''$, where $e''$ is $(1,0)$ if the last item is a good and $(0,1)$ if it is a chore. Since $f(P)<f(P+xe)<y<f(P+xe')$ and $f(P+2xe)>y$, for small $\varepsilon>0$ and both points $P'=P\pm\varepsilon e''$, we have $f(P')<y<f(P'+(x-\varepsilon)e')$ and $f(P'+(x+\varepsilon)e)<y<f(P'+2xe)$. By the intermediate value theorem, the announcement can be made correct by a final item of absolute value in $(0,x-\varepsilon)$ to both agents, which is a good if $e'=(1,0)$ and a chore otherwise, and also by a final item of absolute value greater than $x+\varepsilon$ to both agents, which is a good if $e=(1,0)$ and a chore otherwise. This contradicts \cref{lem:odd} and proves the claim.

Hence, for $T>0$ and $x=T/N$, $f$ takes the same value at the points $(kx,(N-k)x)$ for $k=0,\dots,N$. Over all odd $N\ge3$, these points are dense in the segment $\{(G,C)\in[0,\infty)^2:G+C=T\}$, so by continuity, $f(G,C)=f(G+C,0)$, where $t\mapsto f(t,0)$ is strictly increasing.

\emph{$f$ increases in $G$ and decreases in $C$.} Since EF1 implies PROP1 for two agents by \cref{lem:two}, the algorithm satisfies the assumption of \cref{prop:functions}(a) with $K=1$, so $f(G,C)=h(G-C)$ for a strictly monotone $h$.
\end{proof}

\subsection{More Agents}\label{app:many}

For any number of agents, we ask how much can be guaranteed if only a weighted sum of the two totals is known for each agent.

\begin{theorem}\label{thm:weighted}
Consider online algorithms that are given only $G_i+\lambda C_i$ for each of $n\ge2$ agents $i$, where $\lambda\in\mathbb R$.
\begin{itemize}
\item[(i)] If $\lambda>0$ and $n$ is large enough, no algorithm guarantees PROP1, and not even $v_i(A_i)+(1+\varepsilon_\lambda)\max\{g_i,c_i\}\ge\frac{V_i}n$ for every agent $i$, where $\varepsilon_\lambda>0$ depends only on $\lambda$. If $\lambda\ge1$, PROP1 is impossible for all $n\ge44$.
\item[(ii)] If $\lambda\le0$ and $\lambda\ne-1$, there is a number $c>0$ that depends only on $n$ and $\lambda$ such that for every algorithm and every $T\ge1$, some agent loses at least $c\sqrt T$ items in some instance with at most $T$ items.
\end{itemize}
\end{theorem}

By \cref{thm:net}, $\lambda=-1$ allows PROP1 for every $n$. Up to a constant factor, the loss in~(ii) is as bad as without any information, since the least-squares rule loses at most $2\sqrt T$ items if it is applied to normalized values (\cref{app:oblivious}). The same is true if only $C_i$ is known, which follows by exchanging goods and chores in the proof of~(ii) for $\lambda=0$.

For $\lambda<0$, goods and chores can cancel out, and for $\lambda=0$, chores do not change $G_i+\lambda C_i$, so $G_i+\lambda C_i=0$ says nothing about what is still to come. Unless $\lambda=-1$, bets as in the proof of \cref{thm:net-fragile} then gain a little with every group of items that does not change this number.

We start with part~(ii), since we will use the same bets for other functions of the totals.

\begin{proof}[Proof of \cref{thm:weighted}(ii)]
All agents except one agent $r$ have the same valuation $u$, and we write $v$ for $v_r$. The adversary announces the number $0$ for every agent. Let $S$ be the set of items so far, and let $D=\frac1nv(S)-v(A_r)$ and $E=u(A_r)-\frac1nu(S)$. Thus, $D$ is $r$'s loss, and $E$ is the total loss of the other agents, whose bundles are worth $u(S)-u(A_r)$ together. Let $\gamma>0$ be a small number. The items arrive in \emph{rounds}. If $\lambda<0$, a round consists of a good that is worth $1+\gamma E$ to $r$ and $1$ to the other agents, followed by a chore that costs $r$ and the other agents $\frac1{|\lambda|}$ times as much, where $E$ refers to the moment before the round. If $\lambda=0$, a round consists of a single chore that costs $r$ and the other agents $1+\gamma E$ and $1$, respectively. The announcement is therefore correct after every round.

Let $\Delta$ be the change of $E$ in a round. An item that is worth $x$ to the other agents and $(1+\gamma E)x$ to $r$ changes $E$ by $(R-\frac1n)x$ and $D$ by $-(1+\gamma E)(R-\frac1n)x$, where $R=1$ if $r$ receives it and $R=0$ otherwise. Thus, $D$ changes by $-(1+\gamma E)\Delta$ in the round, so that $D+E+\frac\gamma2E^2$ increases by
\begin{equation}\label{eq:round}
-\gamma E\Delta+\tfrac\gamma2\big((E+\Delta)^2-E^2\big)=\tfrac\gamma2\Delta^2,
\end{equation}
whatever the algorithm does. Moreover, $|\Delta|\ge\theta$ for a number $\theta>0$ that depends only on $n$ and $\lambda$. For $\lambda=0$, we can choose $\theta=\frac1n$. For $\lambda<0$, let $R$ and $R'$ indicate in the same way whether $r$ receives the good and the chore, so that $\Delta=(R-\frac1n)-\frac1{|\lambda|}(R'-\frac1n)$. If $R=R'$, then $|\Delta|\ge\frac1n\big|1-\frac1{|\lambda|}\big|$, which is positive as $\lambda\ne-1$. Otherwise, the two terms have the same sign, and $|\Delta|\ge\frac1n$.

The adversary stops as soon as $|E|\ge\frac1{2\gamma}$, and at the latest after $N=\lceil(\gamma\theta)^{-2}\rceil$ rounds. We claim that $D\ge\frac3{16\gamma}$ or $E\ge\frac3{16\gamma}$ at the end. This is clear if $E\ge\frac1{2\gamma}$. By~\eqref{eq:round}, $D+E+\frac\gamma2E^2\ge0$. If $E\le-\frac1{2\gamma}$, then for small $\gamma$, also $E\ge-\frac1\gamma$, and hence $D\ge|E|-\frac\gamma2|E|^2\ge\frac3{8\gamma}$. If $|E|<\frac1{2\gamma}$, then all $N$ rounds have taken place, and by~\eqref{eq:round}, $D+E\ge N\frac{\gamma\theta^2}2-\frac\gamma2E^2\ge\frac1{2\gamma}-\frac1{8\gamma}=\frac3{8\gamma}$. This proves the claim, and hence some agent's loss is at least $\frac3{16(n-1)\gamma}$. Since $|\gamma E|<\frac12$ before every round, all values are bounded in terms of $\lambda$ alone, and there are at most $2N\le2+\frac2{(\gamma\theta)^2}$ items. For large $T$, we choose $\gamma$ such that this bound is $T$, which proves~(ii). For the remaining $T$, a single chore that costs every agent $1$ suffices if $c$ is small enough, since its recipient loses $1-\frac1n$.
\end{proof}

\begin{proof}[Proof of \cref{thm:weighted}(i)]
Let $\lambda>0$, $c=1+\frac1\lambda$, $n>c$ and $\varrho=\frac cn$. Let $\varepsilon\in(0,1)$ and $\xi\in[0,\varepsilon)$ be numbers with $n(\varepsilon-\xi)>1$ and
\begin{equation}\label{eq:many}
\frac{\varepsilon\ln(1/\varepsilon)}{-\ln(1-\varrho)}\ge1+n(\varepsilon+\xi).
\end{equation}
We show that no online algorithm guarantees $v_i(A_i)+(1+\xi)\max\{g_i,c_i\}\ge\frac{V_i}n$ for every agent $i$.

This implies part~(i). For PROP1, let $\xi=0$ and $\varepsilon=-\ln(1-\varrho)$, which is greater than $\frac1n$. Then \eqref{eq:many} says that $\varepsilon e^{1+n\varepsilon}\le1$. Both $\varepsilon$ and $n\varepsilon=c+\frac{c^2}{2n}+\frac{c^3}{3n^2}+\cdots$ increase with $c$ and decrease with $n$, and they tend to $0$ and $c$, respectively, as $n$ grows, so \eqref{eq:many} holds for all large $n$. For $c=2$ and $n=44$, we have $\varepsilon e^{1+n\varepsilon}<0.98$, so it holds whenever $\lambda\ge1$ and $n\ge44$. For the stronger claim, let $\varepsilon=e^{-1-c}$ and $0<\xi<\frac\varepsilon c$. As $n$ grows, the left-hand side of~\eqref{eq:many} divided by $n$ tends to $\frac{(1+c)\varepsilon}c=\varepsilon+\frac\varepsilon c$, and the right-hand side divided by $n$ tends to $\varepsilon+\xi$, so \eqref{eq:many} holds for all large $n$. Hence every positive number $\varepsilon_\lambda<\frac1ce^{-1-c}$ has the claimed property; for $\lambda=1$, this includes $\varepsilon_\lambda=0.024$.

\emph{Switching to chores.} The adversary announces $G_0=(2-\varepsilon+\xi)n$ for every agent and sends $2n-1$ goods, each worth at most $1$ to every agent. If the goods so far are worth $G_0-w$ to agent $i$, we say that $w$ is \emph{missing} for her. If the instance ends at this point with many tiny chores that cost her $\frac w\lambda$ in total, then the announcement is correct for her, and her net value is $G_0-w-\frac w\lambda=G_0-cw$. Since the chores do not increase the value of her bundle, she violates the guarantee if, before the chores,
\begin{equation}\label{eq:lost}
v_i(A_i)+1+\xi<\frac{G_0-cw}n,\quad\text{that is,}\quad v_i(A_i)+1<2-\varepsilon-\varrho w.
\end{equation}
After the $2n-1$ goods, the adversary ends the instance in this way, for all agents at the same time. Since there are only $2n-1$ goods, some agent has received at most one of them. We choose the values of the goods such that every such agent satisfies \eqref{eq:lost}.

\emph{The goods.} For a small $\eta>0$, let $E_0=\frac{1-\varepsilon-2\eta}\varrho$, and for $K\ge1$, let $x_K=1-\varepsilon-\eta-\varrho\max\{E_{K-1},0\}$ and $E_K=E_{K-1}-1+x_K$. Since the numbers $E_K$ decrease, $\eta\le x_K<1$ for every $K$. When $K$ goods are still to come, the next one is worth $x_K$ to each agent who has not received any good so far, $1$ to each agent who has received exactly one good, and $0$ to all other agents. The only exception is that a good is worth at most what is missing for the agent.

We show below that $E_{2n-1}\ge1-n(\varepsilon-\xi)$ if $\eta$ is small enough. Then $G_0\le E_{2n-1}+2n-1$, and since $E_K+K=(E_{K-1}+K-1)+x_K$, it follows by induction that at most $E_K+K$ is missing for an agent without any good when $K$ goods are still to come. If she receives none of the goods, then at most $E_0$ is missing in the end, and \eqref{eq:lost} holds as $1<1+2\eta=2-\varepsilon-\varrho E_0$. If she receives her only good when $K$ goods are still to come, including this one, then it is worth at most $x_K$ to her, and at most $E_{K-1}+K-1$ is missing afterwards. Since $K-1$ goods worth $1$ follow (or fewer, if nothing is missing any more), at most $w=\max\{E_{K-1},0\}$ is missing in the end, and \eqref{eq:lost} holds as $x_K+1=2-\varepsilon-\eta-\varrho w$.

\emph{The number of goods.} It remains to show that $E_{2n-1}>1-n(\varepsilon-\xi)$ for $\eta=0$, since the numbers $E_K$ depend continuously on $\eta$. For $\eta=0$, we have $E_0+\frac\varepsilon\varrho=\frac1\varrho$, and $E_K+\frac\varepsilon\varrho=(1-\varrho)\big(E_{K-1}+\frac\varepsilon\varrho\big)$ as long as $E_{K-1}\ge0$. Therefore, $E_K=\frac1\varrho\big((1-\varrho)^K-\varepsilon\big)$ up to the first index $K_0$ with $E_{K_0}\le0$. This gives $K_0\ge\frac{\ln(1/\varepsilon)}{-\ln(1-\varrho)}$, and hence $\varepsilon K_0\ge1+n(\varepsilon+\xi)$ by \eqref{eq:many}. If $K_0>2n-1$, then $E_{2n-1}>0>1-n(\varepsilon-\xi)$. Otherwise, $E_{K_0}=(1-\varrho)E_{K_0-1}-\varepsilon>-\varepsilon$, and from then on, each step decreases $E_K$ by $\varepsilon$, so that $E_{2n-1}>-\varepsilon-(2n-1-K_0)\varepsilon=\varepsilon K_0-2n\varepsilon\ge1-n(\varepsilon-\xi)$.
\end{proof}

\paragraph{Other functions.} The two proofs above also apply to nonlinear functions of $G_i$ and $C_i$, and show that for many agents, the net value is essentially the only number that suffices for PROP1.

\begin{proposition}\label{prop:functions}
Let $f\colon[0,\infty)^2\to\mathbb R$ be continuous, and consider online algorithms that are given only $f(G_i,C_i)$ for each of $n\ge2$ agents $i$.
\begin{itemize}
\item[(a)] Suppose that $f$ is nondecreasing in one argument and nonincreasing in the other. If some algorithm guarantees that every agent loses at most $K$ items, where $K$ depends only on $n$ and $f$, then $f(G,C)=h(G-C)$ for a strictly monotone function $h$.
\item[(b)] Suppose that $f$ is nondecreasing in both arguments, and that for some numbers $G_0>0$, $c>1$ and $w_0>0$, we have $f(G_0-w,(c-1)w)\ge f(G_0,0)$ for all $w\in[0,w_0]$. Then for every sufficiently large $n$, no algorithm guarantees PROP1.
\item[(c)] If $f$ has continuous partial derivatives that are never $0$, and if for every $n$, some algorithm guarantees PROP1, then $f(G,C)=h(G-C)$ for a strictly monotone function $h$.
\end{itemize}
\end{proposition}

Conversely, every function of the form in~(a) or~(c) suffices for PROP1 by \cref{thm:net}. The condition in~(b) does not hold for functions such as $\sqrt{G_i^2+C_i^2}$, whose partial derivative with respect to the second argument is $0$ at $(G_0,0)$.

\begin{proof}
For part~(a), we use the notation of the proof of \cref{thm:weighted}(ii), in particular $r$, $D$ and $E$.

\emph{Level curves with a slope other than $1$.} We first show that under the assumption of part~(a), $f$ has no point $P=(G_0,C_0)$ of the following kind: for some number $\varrho\ge0$ with $\varrho\ne1$ and some nondecreasing function $\zeta$ with $\zeta(t)=\varrho t+o(t)$ as $t\to0$,
\begin{itemize}
\item[(A)] $f(G_0+t,C_0+\zeta(t))=f(P)$ for all small $t\ge0$, or
\item[(B)] $f(G_0+\zeta(t),C_0+t)=f(P)$ for all small $t\ge0$.
\end{itemize}
By symmetry, we only consider~(A). Suppose that there is such a point, and let $x>0$ be tiny. The adversary announces $f(P)$ for every agent and first sends items that are worth the same to all agents and have absolute value at most $x$, with goods total $G_0$ and chores total $C_0$. Since the instance could end here, no agent loses more than $Kx$, and as the losses add up to $0$, we have $D=-E$ and $|E|\le nKx$. The adversary then plays rounds as in the proof of \cref{thm:weighted}(ii), with all values scaled by $x$. A round consists of a good that is worth $x+\gamma E$ to $r$ and $x$ to the other agents, followed by a chore that makes the announcement correct again: if the goods of all rounds so far are worth $t$ to an agent, then the chores of all rounds so far cost her $\zeta(t)$. We fix $\gamma$, and thus the maximum number of rounds, and let $x$ tend to $0$. Then the chore costs each agent $\varrho$ times her value of the good in the same round, up to an error of $o(x)$. Up to such errors, $D$ and $E$ thus change as before, with $\varrho$ in place of $\frac1{|\lambda|}$, and as $D+E+\frac\gamma{2x}E^2\ge0$ at the start of the rounds, some agent loses at least $\frac{3x}{16(n-1)\gamma}-o(x)$ in the end. For small $\gamma$, this contradicts the guarantee, since all values are at most $2\max\{1,\varrho\}x$ in absolute value.

In particular, $f$ is not constant on any horizontal or vertical segment, since otherwise the left or lower endpoint of the segment would be such a point, with $\zeta=0$. Therefore, $f$ is strictly monotone in each argument.

\emph{Part (a).} Replacing $f$ by $-f$ if necessary, let $f$ be increasing in $G$ and decreasing in $C$. Consider a point $(G_1,C_1)$ with $G_1,C_1>0$. For small $\delta>0$, we have $f(G_1,C_1-\delta)>f(G_1,C_1)>f(G_1,C_1+\delta)$, and by continuity, the same holds with $f(G,C_1-\delta)$ and $f(G,C_1+\delta)$ for every $G$ close to $G_1$. By the intermediate value theorem and strict monotonicity, there is then a unique $\psi(G)\in(C_1-\delta,C_1+\delta)$ with $f(G,\psi(G))=f(G_1,C_1)$; applying this with smaller $\delta$ and at other points of the curve shows that $\psi$ is continuous. It is also strictly increasing. Suppose that $\psi(G)-G$ is not constant for some such $\psi$. If $\psi$ has a derivative $\psi'(G_0)\ne1$ at some point $G_0$, then (A) holds for $C_0=\psi(G_0)$ and $\zeta(t)=\psi(G_0+t)-\psi(G_0)$. Otherwise, $\psi'=1$ almost everywhere, since monotone functions are differentiable almost everywhere, and therefore $\psi(G)-G$ is nondecreasing. Hence the inverse function of $\psi$ is Lipschitz with constant~$1$. Since it is not a translation, it has a derivative less than $1$ at some point, and (B) holds there. Both cases are impossible, so $\psi(G)-G$ is always constant. This means that near each point of $(0,\infty)^2$, $f$ is constant along the line through it on which $G-C$ is constant. Since the part of each such line within $(0,\infty)^2$ is connected, $f$ is constant on this part, and by continuity also at its endpoint on the boundary. Then $f(G,C)=h(G-C)$ for $h(t)=f(\max\{t,0\},\max\{-t,0\})$, which is strictly increasing.

\emph{Part (b).} We adapt the proof of \cref{thm:weighted}(i). Let $\beta=\min\{\frac{w_0}{G_0},\frac1{4c}\}$, and choose $\varepsilon\in(0,\frac12]$ such that $\ln(1+\frac{c\beta}\varepsilon)\ge2c$. Let $n$ be large, let $\varrho=\frac cn$, and measure all values in units of $\frac{G_0}{(2-\varepsilon)n}$, so that the goods total $G_0$ is $(2-\varepsilon)n$ units. The adversary announces $f(G_0,0)$ for every agent and sends $2n-1$ goods as before for $\xi=0$, but now with $E_0=\beta n$. Since $\varrho E_0=c\beta\le\frac14$, the numbers $x_K$ are positive for small $\eta$, and \eqref{eq:lost} holds for an agent without any good if $w\le E_0$. If $E_{2n-1}\ge1-n\varepsilon$, then as before, some agent $i$ satisfies \eqref{eq:lost} after these goods, where at most $\max\{E_{K-1},0\}$ for some $K$, and hence at most $\beta n$ units are missing for her, which is at most $w_0$ in the original scale. Let $w$ be the missing amount in the original scale. Since $f(G_0-w,0)\le f(G_0,0)\le f(G_0-w,(c-1)w)$, there is a number $z\in[0,(c-1)w]$ with $f(G_0-w,z)=f(G_0,0)$. The adversary ends the instance with many tiny items that cost agent $i$ in total $z$ and are goods for all other agents, which bring their goods totals to $G_0$. Then $i$'s net value is $G_0-w-z\ge G_0-cw$, so she violates PROP1 by \eqref{eq:lost}.

It remains to show that $E_{2n-1}>1-n\varepsilon$ for $\eta=0$. Again, $E_K+\frac\varepsilon\varrho=(1-\varrho)\big(E_{K-1}+\frac\varepsilon\varrho\big)$ as long as $E_{K-1}\ge0$, so the first index $K_0$ with $E_{K_0}\le0$ satisfies $(1-\varrho)^{K_0}\big(\beta n+\frac{\varepsilon n}c\big)\le\frac{\varepsilon n}c$, that is, $K_0\ge\frac{\ln(1+c\beta/\varepsilon)}{-\ln(1-c/n)}\ge\frac{2c}{-\ln(1-c/n)}$. For large $n$, this is at least $\frac32n\ge n+\frac1\varepsilon$, so that $\varepsilon K_0\ge1+n\varepsilon$, and the claim follows as before.

\emph{Part (c).} By continuity, each of the two partial derivatives has the same sign everywhere. Suppose that these two signs are equal. Replacing $f$ by $-f$ if necessary, we may assume that both derivatives are positive. Let $G_0>0$, and choose $c>1$ so large that the function $w\mapsto f(G_0-w,(c-1)w)$ has a positive derivative at $w=0$. Then the condition in~(b) holds for some $w_0>0$, so no algorithm guarantees PROP1 if $n$ is large, a contradiction. Hence the two signs are different, and the claim follows from part~(a) with $K=1$.
\end{proof}

\section{Proofs for Section~\ref{sec:separate}}\label{app:separate}

\subsection{Proof of Theorem~\ref{thm:separate}}\label{app:separate-proof}

Like the double round-robin algorithm of \citet{AzizCaIg22}, \cref{alg:sep} handles the items that every agent values negatively separately from the other items.

\begin{algorithm}[ht]
\caption{Separate algorithm (input: $G_i$ and $C_i$)}
\label{alg:sep}
\begin{algorithmic}[1]
\STATE all agents are active for goods and for chores; use scaled goods values $\max\{v_i(o),0\}/G_i$ and scaled costs $\max\{-v_i(o),0\}/C_i$, with value $0$ when the corresponding total is $0$
\FOR{each arriving item $o$}
  \IF{some agent values $o$ positively}
    \STATE each agent $i$ with $G_i>0$ who is active for goods and satisfies $G_i(A_i)+\frac{n-1}{n}\max\{g_i,v_i(o)\}\ge\frac1n$ becomes inactive for goods
    \STATE if some agent active for goods values $o$ positively, give $o$ to such an agent with the largest scaled value; otherwise, give $o$ to an agent with the largest scaled value
  \ELSIF{some agent values $o$ at $0$}
    \STATE give $o$ to such an agent
  \ELSE
    \REPEAT
      \STATE let $r$ be an agent active for chores with the smallest scaled cost of $o$
      \STATE if $r$ is the only agent active for chores, or $C_r(A_r\cup\{o\})-\frac{n-1}{n}c_r\le\frac1n$ where $c_r$ takes $o$ into account, give $o$ to $r$; otherwise, $r$ becomes inactive for chores
    \UNTIL{$o$ has been given to an agent}
  \ENDIF
\ENDFOR
\end{algorithmic}
\end{algorithm}

\begin{proof}[Proof of \cref{thm:separate}, algorithm]
We show that every agent $i$ satisfies $G_i(A_i)+\frac{n-1}{n}g_i\ge\frac{G_i}{n}$ and $C_i(A_i)-\frac{n-1}{n}c_i\le\frac{C_i}{n}$ at the end; for two agents, these are EF1 on goods and on chores by \cref{lem:two}. In the first branch of the algorithm, the recipient always values the item positively. An agent therefore receives her goods only through the first branch, items that she values at $0$ only through the second branch, and her chores only through the third branch.

\emph{Goods.} Fix $i$ with $G_i>0$. Each of $i$'s goods outside $A_i$ went through the first branch. If $i$ became inactive for goods when item $o$ arrived, her bound held after $o$ was allocated: either $o$ stayed outside her bundle, as in the proof of \cref{lem:general}, or she received $o$, in which case $v_i(o)+\frac{n-1}{n}g_i\ge\frac{n-1}{n}\max\{g_i,v_i(o)\}$. Afterwards, neither the value of her goods nor her largest outside good can decrease. If $i$ is active for goods at the end, then each of her goods in some $A_j$ was allocated while $i$ was active for goods and valued it positively. The second rule of line~5 was therefore not used, and the good went to an agent $j$ active for goods with at least the same scaled value. For each such $j$, let $h_j$ be the last item that $j$ received through the first rule of line~5; every good of $i$ in $A_j$ was received by $j$ in this way, at or before $h_j$. Since $j$ stayed active for goods when $h_j$ arrived, the scaled value of her goods at that moment plus $\frac{n-1}{n}$ times her scaled value of $h_j$ was below $\frac1n$. Since $j$'s scaled value of each good of $i$ in $A_j$ is at least $i$'s, $i$'s scaled value of her goods in $A_j$ other than $h_j$, plus $\frac{n-1}{n}$ times her scaled value of $h_j$ if it is one of her goods, is also below $\frac1n$. Because $h_j$ lies outside $A_i$, it follows that $i$'s scaled value of her goods in $A_j$ is less than $\frac1n+\frac1n g_i$, where $g_i$ is scaled as well. Summing over all $j\ne i$ and using that $i$'s scaled goods values add up to $1$, we obtain $G_i(A_i)+\frac{n-1}{n}g_i>\frac1n$ in scaled values, which is the bound. If $G_i=0$, the goods bound is immediate.

\emph{Chores.} The third branch is used only when the arriving item is a chore for every agent, so every $C_i$ is then positive. This branch is the rule of \cref{alg:net} for negative net values, applied to these common chores, with scaled costs and with largest outside goods replaced by $0$, and an agent receives chores only in this branch. By Case~2 of the proof of \cref{lem:general}, applied to the common chores, every agent satisfies the chores bound as long as two or more agents are active for chores, and afterwards, so does every agent except the only agent $k$ who is still active for chores. For $k$, Case~2 also shows that $v_k(A_k)+b_k\max\{g_k,c_k\}>V_k+1-w_k$; with $S'$ the set of common chores, this reads $C_k(A_k)-\frac{n-1}{n}c_k<C_k(S')-\frac{n-1}{n}$, and since $C_k(S')\le C_k=1$ after scaling, the bound holds for her as well. If $C_i=0$, the chores bound is immediate.
\end{proof}

\paragraph{Inaccurate totals.} If the totals are only predicted, \cref{alg:sep} can suffer the full effect of the errors. For example, suppose that $\widehat G_i=1$ for every agent, and that tiny goods of the same value to all agents arrive, with ties broken in favor of smaller indices. The agents then receive their shares one after another. If the instance ends when the goods have total value $\frac{n-1}n$, the last agent has nothing, so her loss is $\frac{n-1}{n^2}=\ell(\widehat G_i,G_i)$, up to the value of one good.

For the impossibility, we use the following fact about continuous functions.

\begin{lemma}\label{lem:level}
Let $f$ be continuous on $[a,b]\times[c,d]$. There is a number $L$ such that for every $x\in[a,b]$ some $y\in[c,d]$ satisfies $f(x,y)=L$, or for every $y\in[c,d]$ some $x\in[a,b]$ satisfies $f(x,y)=L$.
\end{lemma}

\begin{proof}
For $x\in[a,b]$, let $p(x)$ and $q(x)$ be the minimum and the maximum of $f(x,y)$ over $y\in[c,d]$. Both functions are continuous, since $f$ is uniformly continuous on the rectangle. Let $\bar p$ be the maximum of $p$ and $\underline q$ the minimum of $q$. If $\bar p\le\underline q$, choose $L\in[\bar p,\underline q]$; then $p(x)\le L\le q(x)$ for every $x$, and the intermediate value theorem gives the first alternative. If $\bar p>\underline q$, choose $x_1$ with $p(x_1)=\bar p$, $x_2$ with $q(x_2)=\underline q$, and $L$ with $\underline q<L<\bar p$. For every $y$, we have $f(x_2,y)\le\underline q<L<\bar p\le f(x_1,y)$, and the intermediate value theorem on the segment between $(x_1,y)$ and $(x_2,y)$ gives the second alternative.
\end{proof}

\begin{proof}[Proof of \cref{thm:separate}, impossibility]
Let $\alpha\in(0,1]$ and $\beta\ge1$, and choose $K>\max\{\frac1\alpha,\beta\}$. We use two adversaries with two agents, one with goods only and one with chores only. The first is a two-agent variant of the adversary that \citet{NeohPeTe26} used to show that without information, no online algorithm is $\alpha$-EF1 for goods, and the second is its counterpart for chores.

In the first adversary, a good worth $1$ to both agents arrives. Let $a$ be its recipient and $b$ the other agent. Next, a good worth $K$ to $a$ and $\frac1K$ to $b$ arrives. If $a$ receives it, $b$ holds nothing while $a$'s bundle is worth at least $\frac1K$ to her after removing any good, so $\alpha$-EF1 on goods is violated. Otherwise, a good worth $K$ to $a$ and $1$ to $b$ arrives. If $b$ receives it, $a$ holds $1<\alpha K$, where $K$ is her value of $b$'s bundle after removing a good; if $a$ receives it, $b$ holds $\frac1K<\alpha\cdot1$. In the second adversary, a chore of cost $1$ to both agents arrives. Again, let $a$ be its recipient and $b$ the other agent. Next, a chore with cost $\frac1K$ to $a$ and $K$ to $b$ arrives. If $a$ receives it, she holds two chores while $b$'s bundle costs her nothing, so $\beta$-EF1 on chores is violated. Otherwise, a chore with cost $1$ to $a$ and $K^2$ to $b$ arrives. If $a$ receives it, $C_a(A_a)-c_a=1>\frac\beta K=\beta C_a(A_b)$; if $b$ receives it, $C_b(A_b)-c_b=K>\beta=\beta C_b(A_a)$. In both adversaries, every agent's total lies in $[1,B]$ for $B=1+K+K^2$.

Apply \cref{lem:level} to $f$ on $[1,B]\times[1,B]$, and let $L$ be the resulting number. The algorithm is told that $f(G_i,C_i)=L$ for both agents. In the first case of the lemma, we run the adversary for goods. When it stops, we choose $y_i\in[1,B]$ with $f(G_i,y_i)=L$, where $G_i$ is agent $i$'s goods total, and send one final item with value $-y_i$ to each agent $i$. This item is a chore for both agents, so fairness on goods is still violated, and the announcement is correct. In the second case, we run the adversary for chores and finally send one good in the same way.
\end{proof}

\subsection{Proofs of Theorems~\ref{thm:totals-robust} and~\ref{thm:absolute-safe}}\label{app:robust}

The following function measures how far a needed share has moved away from $\frac1n$. It averages the exponential functions that are commonly used to derandomize concentration bounds over all rates $\lambda$, as in the method of mixtures for martingales \citep{DelaPenaKlLa04}. In this way, we do not need to know in advance how large the values will be. For $h>0$, $y\in\mathbb R$ and $R\ge0$, let
\[
\Phi_h(y,R)=\frac h{\sqrt{2\pi}}\int_0^\infty\exp\Big(\lambda y-\frac{\lambda^2(R+h^2)}8\Big)\,d\lambda.
\]

\begin{lemma}\label{lem:potential}
\begin{itemize}
\item[(a)] $\Phi_h(y,R)$ is increasing in $y$ and decreasing in $R$, and $\Phi_h(y,0)\le1$ for $y\le0$, with equality for $y=0$.
\item[(b)] If $y\ge0$, then $y^2\le\frac{R+h^2}2\big(\ln\Phi_h(y,R)+\frac12\ln(1+\frac R{h^2})\big)$.
\item[(c)] If a random variable $Y$ takes at most two values, which differ by $w$, and $\mathbb E\,Y\le y$, then $\mathbb E\,\Phi_h(Y,R+w^2)\le\Phi_h(y,R)$.
\end{itemize}
\end{lemma}

\begin{proof}
Part~(a) follows from $\int_0^\infty\exp(-\lambda^2h^2/8)\,d\lambda=\sqrt{2\pi}/h$. For part~(b), completing the square shows that the exponent is $\frac{2y^2}{R+h^2}-\frac{R+h^2}8\big(\lambda-\frac{4y}{R+h^2}\big)^2$. For $y\ge0$, its maximum over $\lambda$ is attained at a nonnegative number, so the integral is at least half of the integral over $\mathbb R$, which gives $\Phi_h(y,R)\ge\frac h{\sqrt{R+h^2}}\exp\big(\frac{2y^2}{R+h^2}\big)$. Taking logarithms proves~(b). For part~(c), Hoeffding's lemma \citep{Hoeffding63} gives $\mathbb E\exp(\lambda Y)\le\exp\big(\lambda y+\frac{\lambda^2w^2}8\big)$ for $\lambda\ge0$; multiplying by $\exp\big(-\frac{\lambda^2(R+w^2+h^2)}8\big)$ and integrating gives the claim.
\end{proof}

As in \cref{alg:sep}, the \emph{goods side} consists of the items that some agent values positively, each of which goes to such an agent, and the \emph{chores side} of the items that are chores for every agent. Any other item goes to an agent who values it at $0$.

\paragraph{Two stages.} On each side, let the \emph{excess} of agent $i$ be the amount by which her total on this side exceeds its prediction, or $0$ if it does not. The \emph{first stage} lasts as long as every agent $i$ has an excess of at most $\frac12\sqrt{Q_i+\varepsilon^2}$, where $Q_i$ is the sum of the squares of all her values so far. The \emph{second stage} starts with the first item that violates this condition and lasts until the end, even if the condition holds again later because $Q_i$ has grown. In the second stage, the algorithm uses the true values. In the first stage, it uses \emph{truncated} values, whose totals never exceed the predictions: if item $o$ arrives after the items $S$, its truncated value for agent $i$ is $\min\{v_i(o),\max\{\widehat G_i-G_i(S),0\}\}$ if $o$ is a good for her, $-\min\{|v_i(o)|,\max\{\widehat C_i-C_i(S),0\}\}$ if it is a chore for her, and $0$ otherwise. We may assume that no prediction is negative, since replacing a negative prediction by $0$ decreases both the prediction error and the excess.

\Cref{alg:robust} summarizes the algorithm. Its variables, which we define below, are separate for the two sides, so wrong predictions on one side do not weaken the guarantees on the other. Let $W$ be the largest goods or chores total of an agent at the current moment, and let $L=\ln\big(n(2+\frac{2W}\varepsilon)\big)\ge\ln4$, so that $K=4\sqrt L$ in \cref{thm:totals-robust}.

\begin{algorithm}[ht]
\caption{Algorithm for predictions of both totals (input: $\varepsilon>0$, and $\widehat G_i$ and $\widehat C_i$ for each agent $i$)}
\label{alg:robust}
\begin{algorithmic}[1]
\FOR{each arriving item $o$}
  \IF{some agent values $o$ positively}
    \STATE first stage for goods: an agent $k$ with $v_k(o)>0$ is \emph{allowed} if $\sum(\rho_i+\omega\Phi_i)\le1$ after $k$ receives $o$, where the sum is over all active agents $i$
    \STATE second stage for goods: an agent $k$ with $v_k(o)>0$ is allowed if $\sum_i\Phi_\varepsilon(E_i,Q_i')\le n$ after $k$ receives $o$
  \ELSIF{some agent values $o$ at $0$}
    \STATE every agent $k$ with $v_k(o)=0$ is allowed
  \ELSE
    \STATE first stage for chores: an agent $k$ with $a_k>0$ is allowed if $\sum_i(\omega\Phi_i-\rho_i)\le-1$ after $k$ receives $o$
    \STATE second stage for chores: an agent $k$ is allowed if $\sum_i\Phi_\varepsilon(E_i,Q_i')\le n$ after $k$ receives $o$
  \ENDIF
  \STATE give $o$ to an allowed agent, for example, to one for whom the sum of the squares of all losses becomes smallest, and update the variables of both sides
\ENDFOR
\end{algorithmic}
\end{algorithm}

\paragraph{Goods, first stage.} In this stage, agent $i$'s truncated goods values are divided by $\widehat G_i$, and all quantities refer to the resulting values. If $\widehat G_i=0$, all her truncated values are $0$, and she is ignored. Let $h_i=\varepsilon/\widehat G_i$ and $h_i'=\min\{h_i,\frac1n\}$, where $h_i'=\frac1n$ if $\widehat G_i=0$. At a given moment, let $X_i$ be the value of agent $i$'s goods in $A_i$, $t_i$ her value of all goods so far, $s_i=1-t_i\ge0$ the value that remains according to her prediction, and $H_i$ her largest value of a good outside $A_i$. She still \emph{needs} $N_i=\frac1n-h_i-X_i$, and we call her \emph{active} if $N_i>H_i$. Since $N_i$ never increases and $H_i$ never decreases, an agent who is not active remains so. For an active agent, let $\rho_i=\frac{N_i}{s_i}$, $R_i=\sum(\frac{x_i}{s_i'})^2$ and $\Phi_i=\Phi_{h_i}(\rho_i-\frac1n,\,R_i)$, where the sum is over the items so far, $x_i\ge0$ is $i$'s goods value of the item, and $s_i'$ is the value of $s_i$ just after the item arrived. Let $P=\sum(\rho_i+\omega\Phi_i)$, where the sum is over all active agents and $\omega=\frac1n\sum_jh_j'$. The algorithm gives each item of the goods side to an agent who values it positively and for whom the resulting value of $P$ is at most $1$. If there are several, any of them can be chosen.

We show by induction that there is always such an agent, so that $P\le1$ throughout this stage. In particular, this implies that $\rho_i\le1$, and hence $s_i\ge N_i>0$ for every active agent. Initially, exactly the agents with $h_i'<\frac1n$ are active; for them, $\rho_i=\frac1n-h_i'$ and $\Phi_i\le1$ by \cref{lem:potential}(a), so $P\le\sum_j(\frac1n-h_j')+\omega n=1$. Suppose that $P\le1$ before an item arrives, and consider an active agent $i$. If $x_i\ge N_i$, she is not active afterwards: if she receives the item, she needs nothing more, and otherwise, $H_i$ becomes at least $x_i$. If $x_i<N_i$, then $s_i'=s_i-x_i>0$, and if she is still active afterwards, her new $\rho_i$ is $\frac{N_i-x_i}{s_i'}$ if she receives the item and $\frac{N_i}{s_i'}$ otherwise. Let $P(k)$ be the value that $P$ would take if agent $k$ received the item and every active agent with $x_i<N_i$ remained active, and let $P(\emptyset)$ be the same value if nobody received the item. Since all terms are positive, the new value of $P$ is at most $P(k)$ if $k$ receives the item. Moreover, $P(k)\le P(\emptyset)$ for every agent $k$, with equality if $x_k=0$.

Suppose now that each active agent $i$ receives the item with probability $\rho_i$, and nobody receives it with the remaining probability, which is nonnegative as $\sum\rho_i\le P\le1$. For an active agent with $x_i<N_i$, the two possible new values of $\rho_i$ differ by $\frac{x_i}{s_i'}$, and the expected one is $\frac{N_i-\rho_ix_i}{s_i'}=\frac{\rho_i(s_i-x_i)}{s_i'}=\rho_i$. The needed share of such an agent, computed as if she remained active, therefore does not change in expectation in this lottery. Since $R_i$ increases by $(\frac{x_i}{s_i'})^2$, \cref{lem:potential}(c) shows that the expected new value of $\Phi_i$ is at most $\Phi_i$. Hence $P(k)$ is at most the current value of $P$ for some agent $k$ or for $k=\emptyset$. By the comparison with $P(\emptyset)$, this also holds for some agent $k$ who values the item positively, and the algorithm can give the item to her.

\emph{Part (i).} At every moment of this stage, an agent $i$ who is not active satisfies $X_i+H_i\ge\frac1n-h_i\ge t_i-\frac{n-1}n-h_i$, and an active agent satisfies $N_i\le s_i$, that is, $X_i\ge t_i-\frac{n-1}n-h_i$. Since $t_i$ corresponds to the total $\min\{G_i,\widehat G_i\}$ of the truncated values, and as truncation only reduces the values, both mean that $G_i(A_i)+g_i\ge\min\{G_i,\widehat G_i\}-\frac{n-1}n\widehat G_i-\varepsilon$ for the true values. The right-hand side is $\frac{G_i}n-\ell(\widehat G_i,G_i)-\varepsilon$, as claimed.

\emph{Part (ii).} Let $D_i=\frac{t_i}n-X_i$ be agent $i$'s loss for the scaled truncated values, and let $r_i^2$ be the sum of $h_i^2$ and of the squares of these values so far. We show that $D_i\le(\sqrt L+1)\,r_i$ at every moment of this stage. We first bound $\Phi_i$ independently of the predictions. For this, we claim that $\frac1n-\rho_j\le2h_j'(1+\frac W\varepsilon)$ for every active agent $j$, and $\frac1n\le2h_j'(1+\frac W\varepsilon)$ for every other agent $j$. This is clear if $h_j'=\frac1n$. Otherwise, $h_j'=h_j$, and we have $t_j\le h_j\frac W\varepsilon$. If $j$ is not active, then $\frac1n=N_j+h_j+X_j\le H_j+h_j+X_j\le h_j+t_j$. If she is active, then $\frac1n-\rho_j=\frac{h_j+X_j-t_j/n}{s_j}\le\frac{h_j+t_j}{s_j}$, which proves the claim if $s_j\ge\frac12$; if $s_j<\frac12$, then $1<2t_j\le2h_j\frac W\varepsilon$. Since $P\le1$, summing these bounds over all agents gives $\omega\sum\Phi_i\le1-\sum\rho_i\le2(1+\frac W\varepsilon)\sum_jh_j'=2n\omega(1+\frac W\varepsilon)$, where the first two sums are over the active agents. Hence $\Phi_i\le2n(1+\frac W\varepsilon)$, that is, $\ln\Phi_i\le L$ for every active agent $i$.

If $i$ is not active, then $D_i\le\frac1n-X_i=N_i+h_i\le H_i+h_i\le2r_i$. If she is active, then $D_i=N_i+h_i-\frac{s_i}n=s_i\big(\rho_i-\frac1n\big)+h_i$, which is at most $2r_i$ if $s_i\le r_i$ or $\rho_i\le\frac1n$. Since $L\ge\ln4>1$, the claim follows in these cases. Otherwise, since the remaining value has only decreased, $s_i^2R_i\le r_i^2-h_i^2$, and thus $s_i^2(R_i+h_i^2)\le r_i^2$. Furthermore, $R_i\le4t_i^2\le4h_i^2\frac{W^2}{\varepsilon^2}$ if $s_i\ge\frac12$, and $R_i\le\frac{r_i^2}{s_i^2}<1<4t_i^2$ if $s_i<\frac12$, so $\frac{R_i}{h_i^2}\le\frac{4W^2}{\varepsilon^2}$ in both cases. Since $\ln\Phi_i\le L$ and $\frac12\ln(1+\frac{4W^2}{\varepsilon^2})\le\ln(1+\frac{2W}\varepsilon)\le L$, \cref{lem:potential}(b) gives $s_i^2(\rho_i-\frac1n)^2\le\frac{r_i^2}2\cdot2L=L\,r_i^2$, and hence $D_i\le(\sqrt L+1)\,r_i$.

\paragraph{Chores, first stage.} In this stage, agent $i$'s truncated costs are divided by $\widehat C_i$. Let $h_i=\varepsilon/\widehat C_i$ and $h_i'=\frac{h_i}{1+h_i}$. Let $Y_i$ be the cost of agent $i$'s chores in $A_i$ and $t_i\le1$ her cost of all chores so far. We define $a_i=\frac1n+h_i-Y_i$, $s_i=1+h_i-t_i>0$, $\rho_i=\max\{a_i,0\}/s_i$ and $\Phi_i=\Phi_{h_i}(\frac1n-\rho_i,\,R_i)$, where $R_i$ is defined as before with the new $s_i$ and with $x_i\ge0$ for $i$'s cost of the item. Here, $\rho_i$ is the share of the remaining chores that $i$ can still take. If $\widehat C_i=0$, all truncated costs of agent $i$ are $0$, and we let $h_i'=a_i=\rho_i=\Phi_i=1$ throughout this stage, so that the arguments below hold for her as well. Let $P=\sum_i(\omega\Phi_i-\rho_i)$ with $\omega=\frac1{2n}\sum_jh_j'$, where the sum is over all agents. An item that is a chore for every agent goes to an agent with $a_i>0$ for whom the resulting value of $P$ is at most $-1$. Again, we show that there is always such an agent.

Since $\Phi_i>0$, $P\le-1$ implies that $\sum_i\rho_i\ge1$, so that some agent has $a_i>0$. Initially, $\rho_i=\frac1n+\frac{n-1}nh_i'\ge\frac1n+\frac12h_i'$ and $\Phi_i\le1$, so $P\le\omega n-1-\frac12\sum_jh_j'=-1$. If an item is given to an agent for whom it is not a chore, then no $a_i$ changes and no $s_i$ increases. Hence no $\rho_i$ decreases, no $\Phi_i$ increases by \cref{lem:potential}(a), and $P$ does not increase. Now let an item arrive that is a chore for every agent, and suppose that each agent $i$ received it with probability $\pi_i=\rho_i/\sum_j\rho_j\le\rho_i$. If $a_i>0$, the new value of $\rho_i$ would be $\frac{a_i}{s_i'}$ if she does not receive the item, and at least $\frac{a_i-x_i}{s_i'}$ otherwise. These two numbers differ by $\frac{x_i}{s_i'}$, and their expectation is $\frac{a_i-\pi_ix_i}{s_i'}\ge\frac{a_i-\rho_ix_i}{s_i'}=\rho_i$. Unlike on the goods side, this share may increase in expectation, which is in the agents' favor. If $a_i\le0$, then $\rho_i=0$ does not change, and $\Phi_i$ does not increase. By \cref{lem:potential}(a) and~(c), the expected new value of $P$ is at most its current value. Since only agents with $\pi_i>0$, and hence $a_i>0$, receive the item in this lottery, the algorithm can choose one of them.

\emph{Part (i).} A chore is only given to an agent $i$ with $a_i>0$, that is, $Y_i<\frac1n+h_i$. Therefore, at every moment of this stage, $Y_i-\bar c_i<\frac1n+h_i$, where $\bar c_i$ is the largest cost of a chore in $A_i$, or $0$ if there is none. Truncation reduces the total cost of any set of items to $i$ by at most her excess $C_i-\min\{C_i,\widehat C_i\}$. For the true values, we thus have $C_i(A_i)-c_i\le\frac1n\widehat C_i+\varepsilon+C_i-\min\{C_i,\widehat C_i\}=\frac{C_i}n+\ell(-\widehat C_i,-C_i)+\varepsilon$.

\emph{Part (ii).} Let $D_i=Y_i-\frac{t_i}n$, and let $r_i^2$ be the sum of $h_i^2$ and of the squares of agent $i$'s scaled truncated costs so far. We show that $D_i\le\big(\frac32\sqrt{\frac32L-\ln2}+\sqrt2\big)\,r_i$. The right-hand side is at least $2r_i$, as $L\ge\ln4$. The claim is therefore clear if $h_i\ge\frac12$, as $D_i\le t_i\le1$, and we may assume that $h_i<\frac12$. We first claim that $\rho_j-\frac1n\le2h_j'(1+\frac W\varepsilon)^2$ for every agent $j$. This is clear if $\widehat C_j=0$, since then $\rho_j=h_j'=1$, and if $a_j\le0$, since then $\rho_j=0$. Otherwise, $a_j-\frac{s_j}n=\frac{n-1}nh_j+\frac{t_j}n-Y_j\le h_j+t_j$ and $t_j\le h_j\frac W\varepsilon$, so $\rho_j-\frac1n\le\frac{h_j+t_j}{s_j}\le\frac{h_j}{s_j}(1+\frac W\varepsilon)$, which proves the claim if $s_j\ge\frac{1+h_j}2$. Otherwise, $1+h_j<2t_j\le2h_j\frac W\varepsilon$, so $1<2h_j'\frac W\varepsilon$, and the claim follows from $s_j\ge h_j$. Since $P\le-1$, summing over all agents gives $\omega\sum_i\Phi_i\le\sum_i(\rho_i-\frac1n)\le4n\omega(1+\frac W\varepsilon)^2$, so $\Phi_i\le4n(1+\frac W\varepsilon)^2\le\frac12e^{2L}$.

If $a_i>0$, then $Y_i=\frac1n+h_i-\rho_is_i$; otherwise, $\rho_i=0$ and $Y_i\le\frac1n+h_i+\bar c_i$. Since $\frac{1-t_i}n\le\frac{s_i}n$, it follows in both cases that $D_i\le s_i\big(\frac1n-\rho_i\big)+h_i+\bar c_i\le s_i\big(\frac1n-\rho_i\big)+\sqrt2\,r_i$, which is at most $2r_i$ if $s_i\le r_i$ or $\rho_i\ge\frac1n$. Otherwise, $s_i\le1+h_i\le\frac32$ gives $s_i^2(R_i+h_i^2)\le\frac94r_i^2$, and $\frac{R_i}{h_i^2}\le\frac{4W^2}{\varepsilon^2}$ holds as for goods. Since $\ln\Phi_i\le2L-\ln2$ and $\frac12\ln(1+\frac{4W^2}{\varepsilon^2})\le\ln(1+\frac{2W}\varepsilon)\le L-\ln2$, \cref{lem:potential}(b) gives $s_i^2(\frac1n-\rho_i)^2\le\frac98r_i^2\,(3L-2\ln2)$, which proves the bound on $D_i$.

\paragraph{Second stage.} From the first item of this stage on, the algorithm uses the true values and ignores the predictions. On the goods side, let $E_i$ be $\frac1n$ times agent $i$'s value of all goods in this stage minus her value of those that she received. On the chores side, let $E_i$ be her cost of the chores that she received in this stage minus $\frac1n$ times her cost of all chores in this stage. Let $Q_i'$ be the sum of the squares of her goods values, or of her costs, in this stage. An item goes to an agent for whom the resulting value of $\sum_i\Phi_\varepsilon(E_i,Q_i')$ is at most $n$, where the recipient has to value the item positively on the goods side. If the recipient were chosen uniformly at random, the expected change of every $E_i$ would be $0$, and its two possible values would differ by $i$'s value or cost of the item, so the expected sum would not increase by \cref{lem:potential}(c). On the goods side, receiving an item can only decrease the recipient's term, so the sum does not increase for some agent who values the item positively. On the chores side, items that go to agents for whom they are not chores do not increase any term. Since the sum is $n$ initially, there is always a suitable recipient. Since $\Phi_\varepsilon(E_i,Q_i')\le n$ and $Q_i'\le W^2$, \cref{lem:potential}(b) shows that if $E_i\ge0$, then $E_i^2\le\frac{Q_i'+\varepsilon^2}2\big(\ln n+\frac12\ln(1+\frac{W^2}{\varepsilon^2})\big)$, which is at most $\frac{L-\ln2}2(Q_i+\varepsilon^2)$. For the truncated values, the loss from the first stage is at most $\sqrt L+1$ times $\sqrt{Q_i+\varepsilon^2}$ for goods and at most $\frac32\sqrt{\frac32L-\ln2}+\sqrt2$ times this number for chores. For the true values, it is larger by at most agent $i$'s excess, and hence by at most $\frac12\sqrt{Q_i+\varepsilon^2}$. Adding $\frac12+\sqrt{\frac12(L-\ln2)}$ gives at most $2.8\sqrt L$ and $3.7\sqrt L$, respectively, as $L\ge\ln4$. Hence $\frac{G_i}n-G_i(A_i)\le K\sqrt{Q_i+\varepsilon^2}$ and $C_i(A_i)-\frac{C_i}n\le K\sqrt{Q_i+\varepsilon^2}$ at every moment for $K=4\sqrt L$. Together, these two bounds give $v_i(A_i)\ge\frac{V_i}n-2K\sqrt{Q_i+\varepsilon^2}$.

\paragraph{Two agents.} For $n=2$, we prove the remaining claim of \cref{thm:totals-robust}(i) together with \cref{thm:absolute-safe}. For an item $o$, let $x_i=\max\{v_i(o),0\}$ on the goods side, $x_i=\max\{-v_i(o),0\}$ on the chores side, and $x_i=|v_i(o)|$ for \cref{thm:absolute-safe}. Recall from \cref{sec:which} that an item is favorable to agent $i$ if it is a good for her in her own bundle or a chore for her in the other agent's bundle. An item that is a good for both agents or a chore for both agents, which we call \emph{common}, is favorable to exactly one agent of our choice, and every other item can be made favorable to every agent with a nonzero value for it. In each of the three cases, let $F_i$ be the sum of $x_i$ over the items that are favorable to $i$, $T_i$ the sum over all items so far, $u_i$ the largest $x_i$ of an item that is not favorable to $i$, and $\widehat T_i$ the prediction of $T_i$. We show that $F_i+\frac12u_i\ge\frac12T_i-\frac12|\widehat T_i-T_i|-\varepsilon$ at every moment of the first stage, and that $F_i\ge\frac12T_i-4\sqrt L\sqrt{Q_i+\varepsilon^2}$ at every moment. The first stage ends as above once the excess of an agent $i$, i.e., $\max\{T_i-\widehat T_i,0\}$, is larger than $\frac12\sqrt{Q_i+\varepsilon^2}$. These are the claimed bounds: on the goods side, $F_i=G_i(A_i)$ and $u_i=g_i$; on the chores side, $F_i=C_i-C_i(A_i)$ and $u_i=c_i$; and for \cref{thm:absolute-safe}, $F_i-\frac12T_i=v_i(A_i)-\frac12V_i$ and $u_i=\max\{g_i,c_i\}$. The second stage is the same as before, where $E_i$ is $\frac12$ times agent $i$'s value of all items in this stage minus her value of those that are favorable to her.

In the first stage, $x_i$ is replaced by its truncated value, i.e., by $\min\{x_i,\max\{\widehat T_i-T_i,0\}\}$ with $T_i$ taken before the item. This does not increase $u_i$ and $F_i$, and it changes $T_i$ to $\min\{T_i,\widehat T_i\}$. For the true values, the first bound thus follows from the same bound for the truncated values, which reads $F_i+\frac12u_i\ge\frac12T_i-\frac12(\widehat T_i-T_i)-\varepsilon$, and the loss $\frac12T_i-F_i$ is larger than for the truncated values by at most half of the excess, i.e., by at most $\frac14\sqrt{Q_i+\varepsilon^2}$. From now on, we only consider the truncated values in the first stage, but whether an item is common still depends on the true values. We divide agent $i$'s values by $\widehat T_i$, and $h_i$, $t_i$, $s_i$, $N_i$, $\rho_i$, $R_i$, $\Phi_i$ and $\omega$ are defined as on the goods side for $n=2$, with $F_i/\widehat T_i$ in place of $X_i$; if $\widehat T_i=0$, let $N_i=0$. As long as $N_1,N_2>0$, let $P=\sum_i(\rho_i+\omega\Phi_i)$ be the sum over both agents. Items that are not common are made favorable to both agents, and a common item is treated as follows.
\begin{enumerate}
\item[(1)] If $N_i\le0$ for some agent $i$, whom we fix from then on, the item is made favorable to the other agent.
\item[(2)] Otherwise, if $x_1<N_1$ and $x_2<N_2$, it is made favorable to an agent for whom the resulting value of $P$ is at most $1$.
\item[(3)] Otherwise, if some agent $i$ and the other agent $j$ satisfy $x_i\ge N_i$ and $N_j\le s_j-x_j$, it is made favorable to $i$.
\item[(4)] Otherwise, choose $w_1\ge\rho_1$ and $w_2\ge\rho_2$ with $w_1+w_2=1$. From this item on, the algorithm runs \cref{alg:abs} on the remaining items, with values $x_i/s_i$, where $s_i$ is taken before this item, and with $w_i$ in place of $\frac12$ on the right-hand side of the threshold.
\end{enumerate}
As long as $N_1,N_2>0$ and rule~(4) has not been used, $P\le1$, so that $N_i\le s_i$ and the shares in rule~(4) exist. Initially, this holds as on the goods side, and in the same way, there is always a suitable agent for rule~(2). If an item is not common and $x_i<N_i$, then $\rho_i$ becomes $\frac{N_i-x_i}{s_i-x_i}\le\frac{N_i}{s_i}$, and $R_i$ does not decrease, so $P$ does not increase.

\emph{Part (i).} We first show that $F_i+\frac12u_i\ge\frac12T_i-\varepsilon$ at the end if the predictions are correct. Suppose that rule~(4) is never used. If $N_1$ and $N_2$ remained positive until the end, then $s_i\ge N_i>0$ would contradict $s_i=0$. So consider the first moment at which $N_i\le0$ for some agent $i$, and let $j$ be the other agent. At this moment, $N_j\le s_j$: this is clear before the first item, it follows from the condition of rule~(3) if the last item was common, and otherwise, it was true before the last item and both sides have decreased by $x_j$. From then on, every item is favorable to $j$, so $N_j\le s_j$ remains true and $N_j\le0$ at the end. Hence $F_i\ge\frac12T_i-\varepsilon$ for both agents. If rule~(4) is used, then by the remark after the proof of \cref{lem:absolute}, the values of the items from then on that are favorable to $i$, together with half of the largest value of one that is not, add up to at least $w_is_i\ge\rho_is_i=N_i$, where $s_i$ and $N_i$ refer to the moment before rule~(4) was used. This gives $F_i+\frac12u_i\ge\frac12T_i-\varepsilon$.

Now consider any moment of the first stage. Since the truncated totals do not exceed the predictions, the instance of truncated values could continue with many tiny common items of total absolute value $\widehat T_i-T_i$ to each agent $i$, which make the predictions correct. They increase $F_i$ by at most $\widehat T_i-T_i$, and $u_i$ by an arbitrarily small amount. Since the bound just shown holds at the end of this longer instance, we have $F_i+\frac12u_i\ge\frac12\widehat T_i-\varepsilon-(\widehat T_i-T_i)=\frac12T_i-\frac12(\widehat T_i-T_i)-\varepsilon$ at the moment that we consider.

\emph{Part (ii).} The scaled loss in the first stage is $D_i=\frac12t_i-F_i/\widehat T_i=N_i+h_i-\frac12s_i\le N_i+h_i$, and $N_i$ never increases. As long as $N_1,N_2>0$ and rule~(4) has not been used, $D_i\le\sqrt L\,r_i+h_i$ holds as for active agents on the goods side. From the first moment at which $N_i\le0$ for some agent $i$, we have $D_i\le h_i\le r_i$; for the other agent $j$, the last item before this moment increases $D_j$ by at most $\frac12x_j$, and the later items do not increase it, so $D_j\le(\sqrt L+\frac32)\,r_j$. Finally, suppose that rule~(4) is used, and let $N_1,N_2,s_1,s_2,D_1,D_2$ refer to the moment before. Some agent $i$ has $x_i\ge N_i$, so her loss is at most $x_i+h_i\le\sqrt2\,r_i$ from then on. The other agent $j$ has $s_j<N_j+x_j$, so $N_j=D_j-h_j+\frac12s_j<D_j-h_j+\frac12(N_j+x_j)$. Hence $N_j<2(D_j-h_j)+x_j\le2\sqrt L\,r_j+x_j$, and her loss is at most $N_j+h_j\le(2\sqrt L+\sqrt2)\,r_j$ from then on. In all cases, adding $\frac14\sqrt{Q_i+\varepsilon^2}$ for the true values and the loss $\sqrt{\frac12(L-\ln2)}\sqrt{Q_i+\varepsilon^2}$ from the second stage gives at most $4\sqrt L\sqrt{Q_i+\varepsilon^2}$, as $L\ge\ln4$. This completes the proofs of \cref{thm:totals-robust,thm:absolute-safe}.\qed

\paragraph{Choosing among the allowed recipients.} The proof only requires that the potential stays below its bound, so the guarantees hold for every way of choosing among the allowed recipients. This means that any method that works well for typical instances can be combined with the guarantees of \cref{thm:totals-robust,thm:absolute-safe}. For example, one can take the recipient for whom the sum of the squares of all losses becomes smallest, as in the least-squares rule.

\paragraph{Remarks.} The function $\Phi_h$ can be expressed in terms of the error function, and only one agent's term depends on whether she receives the item, so the algorithms use $O(n)$ arithmetic operations and evaluations of the error function per item. If the agents' values have different scales, a separate tolerance $\varepsilon_i$ for each agent $i$ can be achieved by dividing agent $i$'s values by $\varepsilon_i$ and running the algorithm with $\varepsilon=1$. In all bounds for agent $i$, $\varepsilon$ is then replaced by $\varepsilon_i$, and in $K$, the ratio $\frac W\varepsilon$ becomes the largest ratio of an agent's total to her tolerance. The term $\varepsilon^2$ in~(ii) is necessary for this algorithm. For example, if two agents have predicted totals of $\varepsilon$ and receive $T$ equal goods worth $\frac\varepsilon{2T}$ each, then both agents are already satisfied up to $\varepsilon$, and all goods may go to the same agent. The other one loses $\frac\varepsilon4$, whereas $\sqrt{Q_i}=\frac\varepsilon{2\sqrt T}$.

\subsection{Proof of Theorem~\ref{thm:collective}}\label{app:collective}

Let $\gamma=\frac1{8n^3b}$, $T=\lceil\frac3{\gamma^2}\rceil$ and $P=4T^2$. The adversary predicts the goods total $P$ and the chores total $0$ for every agent, and sends only goods. The adversary first ensures that all agents except one agent $j$ together need slightly more than their fair share of what is missing for their predictions. Since these predictions may still become correct, the algorithm must then give these agents enough of the following goods, which are worth little to them but a lot to $j$.

\paragraph{Stage 1.} Let $r$ be one of the agents, let $L_i$ be the loss of agent $i$, and let $E=\sum_{i\ne r}L_i$. The adversary sends goods that are worth $1+\gamma E$ to $r$ and $1$ to every other agent, where $E$ refers to the moment before the good arrives. As in~\eqref{eq:round}, each of them increases $L_r+E+\frac\gamma2E^2$ by $\frac\gamma2\Delta^2\ge\frac\gamma{2n^2}$, where $\Delta$ is the change of $E$. This stage ends as soon as $|E|\ge\frac1{n\gamma}$, and at the latest after $T$ goods. We claim that at the end of this stage, some agent $j$ satisfies $\sum_{i\ne j}L_i\ge\frac1{2n^2\gamma}=4nb$. If $E\ge\frac1{n\gamma}$, this holds for $j=r$. If $E\le-\frac1{n\gamma}$, let $j$ be an agent with the smallest loss among all agents except $r$, so that $L_j\le-\frac{|E|}{n-1}$. Since $L_r+E\ge-\frac\gamma2E^2$ and $\gamma|E|\le\frac{1+\gamma}n$, the sum $\sum_{i\ne j}L_i=L_r+E-L_j$ is then at least $|E|\big(\frac1{n-1}-\frac{\gamma|E|}2\big)\ge|E|\big(\frac1{n-1}-\frac{1+\gamma}{2n}\big)\ge\frac{|E|}{2n}\ge\frac1{2n^2\gamma}$. Finally, if the stage ends after $T$ goods with $|E|<\frac1{n\gamma}$, then $L_r+E\ge\frac{\gamma T}{2n^2}-\frac\gamma2E^2\ge\frac1{n^2\gamma}$, and the claim holds for an agent $j$ with the smallest loss.

From now on, let $j$ be an agent as in this claim, and let $i$ always denote one of the other agents. All goods so far are worth between $\frac12$ and $\frac32$ to every agent, so the value $s_i$ that is missing for agent $i$'s prediction to be correct satisfies $P-\frac32T\le s_i\le P$. If all further goods are worth at most $\frac32$ to her as well and her predictions are correct in the end, she must receive a value of at least $\frac Pn-\frac32b$. In other words, she still needs $N_i=\frac Pn-\frac32b-G_i(A_i)$. Since her loss is $L_i=\frac{P-s_i}n-G_i(A_i)$, the needed share is $\rho_i=N_i/s_i=\frac1n+(L_i-\frac32b)/s_i$. Let $z=\sum_i\rho_i-\frac{n-1}n$. Since $|L_i|\le\frac32T$ and $|\frac1{s_i}-\frac1P|\le\frac{3T}{2Ps_i}$, replacing $s_i$ by $P$ in the formula for $\rho_i$ changes $\rho_i$ by less than $\frac bP$. At the end of Stage~1, we have $\sum_iL_i\ge4nb$, and therefore $z\ge\frac{4nb-\frac52(n-1)b}P\ge z_0$ for $z_0=\frac{nb}P$.

At every later moment at which all $s_i$ are positive, we must have $\sum_i\rho_i\le1$. Indeed, the instance could continue with $N$ goods that are worth $\frac{s_i}N$ to each agent $i$, for a large number $N$. The predictions of all these agents would then be correct, so each agent $i$ must receive at least the fraction $\rho_i$ of these goods, even though the predictions of $j$ may be wrong.

\paragraph{Stage 2.} Let $k_0=\lceil\frac1\mu\rceil$, let $\delta\in(0,\frac1P]$ be so small that $\delta'=\frac\delta{1-\delta}$ satisfies $\delta'k_0\le\frac{z_0}2$, and let $m\ge\frac32$ be a large number. The adversary now sends goods that are worth $\delta s_i$ to each agent $i$, where $s_i$ refers to the moment before the good arrives, and $m$ to $j$. Let $L$ be the loss of $j$ during this stage. If an agent $i$ receives the next good, let $R=1$, and if $j$ receives it, let $R=0$. Then the sum of the needed shares $\rho_i$ increases by $\delta'(\sum_i\rho_i-R)$, and $L$ increases by $m(R-\frac{n-1}n)$. Hence $z+\frac{\delta'}mL$ increases by $\delta'(\sum_i\rho_i-R)+\delta'(R-\frac{n-1}n)=\delta'z$ with every good.

Let $z_k$ and $L_k$ be the values of $z$ and $L$ after $k$ goods of this stage. We claim that $L_k>\frac{z_0}4mk$ for some $k\ge k_0$. Suppose not. We show by induction that $z_k\ge\frac{z_0}2q^k$ for every $k\ge0$, where $q=1+\frac{\delta'}2$. This contradicts $\sum_i\rho_i\le1$ for large $k$. Adding up the increases of $z+\frac{\delta'}mL$ gives $z_k\ge z_0+\delta'\sum_{l<k}z_l-\frac{\delta'}mL_k$. If $k\le k_0$, then $L_k\le mk$ and thus $z_k\ge z_0-\delta'k+\delta'k\frac{z_0}2\ge\frac{z_0}2(1+\delta'k)\ge\frac{z_0}2q^k$, where the last step holds as $\delta'k\le1$. If $k>k_0$, then $L_k\le\frac{z_0}4mk$ by assumption, and $\delta'\sum_{l<k}\frac{z_0}2q^l=z_0(q^k-1)$, so $z_k\ge z_0+z_0(q^k-1)-\frac{\delta'z_0k}4$. As $q^k-1\ge\frac{\delta'k}2$, this is at least $z_0+\frac{z_0}2(q^k-1)\ge\frac{z_0}2q^k$. This proves the claim.

The adversary ends this stage as soon as $k\ge k_0$ and $L_k>\frac{z_0}4mk$. It then sends one more good, which is worth $s_i$ to each agent $i$ and $1$ to $j$, so that the predictions of all agents except $j$ are correct. All goods outside Stage~2 are worth at most $\frac32T+1$ in total to $j$, so they reduce her loss by at most this amount, and $mk\le G_j\le\frac32T+1+mk$. Hence, if $m$ is large enough, $G_j(A_j)\le(\frac1n-c)G_j$ for $c=\frac{z_0}5$, which depends only on $n$ and $b$. Finally, every good is worth at most $m\le\frac{G_j}{k_0}\le\mu G_j$ to agent $j$. This completes the proof of \cref{thm:collective}.\qed

The number $c$ in this proof is of order $\frac1{n^{11}b^3}$ and does not depend on $\mu$. Since all values can be multiplied by a large number, the theorem also applies to guarantees with an additional tolerance~$\varepsilon$. Since the adversary sends only goods, the theorem also holds for predictions of absolute totals and two agents. The proof also shows that \cref{thm:totals-robust} cannot be strengthened as follows: in addition to the bounds in~(ii), the loss of an agent with correct predictions is at most a constant number of items plus $K$ times the square root of the sum of the squares of her values \emph{after} the first total has exceeded its prediction. Indeed, the values of all agents $i\ne j$ in Stage~2 can be so small that the sums of their squares are negligible, so no online algorithm has both guarantees.

\subsection{Net Values Versus Both Totals}\label{app:comparison}

This section justifies the remark about logarithmic factors after \cref{thm:net-fragile}. Predictions of the net values do not allow the guarantees that \cref{thm:totals-robust} gives for both totals, even though an agent may lose one good and one chore, plus $2\varepsilon$, when all predictions are correct. More precisely, no online algorithm that is given only predictions of the net values guarantees both $v_i(A_i)+g_i+c_i\ge\frac{V_i}n-2\varepsilon$ whenever they are correct and the last bound of \cref{thm:totals-robust}(ii) for all predictions. To see this, for a small $\sigma$, let every prediction be $\widehat V=\varepsilon/\sigma^2$, and apply \cref{thm:fragile-general} with $\tau=0$, $\eta=\frac12$ and $\mu=\sigma^2$. In the instances of the theorem, every item has absolute value at most $\mu\widehat V=\varepsilon$, so for correct predictions, the first guarantee allows a loss of at most $4\varepsilon=4\sigma^2\widehat V\le\frac{\eta}{100n}\sigma\widehat V$. Hence, in one of these instances, all net values are $0$, but some agent loses at least $\frac12\ell(\widehat V,0)\ge\frac14\widehat V$. However, since the instance has at most $2C/\sigma^4$ items, we have $W\le2C\varepsilon/\sigma^4$. The second guarantee therefore only allows a loss of $O\big(\sqrt{\log(n/\sigma)}\big)\,\sigma\widehat V$, which is smaller for small $\sigma$, a contradiction.

\section{Proofs for Section~\ref{sec:clash}}\label{app:clash}

\subsection{Two Agents}\label{app:clash-two}

\paragraph{Exchanging goods and chores.} Negate all values and exchange the two bundles. For each agent $i$, the difference $v_i(A_i)-v_i(A_j)$ is unchanged, and the goods of $i$ in the other bundle become chores of $i$ in her own bundle and vice versa, with the same absolute values. EF1 for mixed manna and the third inequality of \cref{thm:clash} are therefore preserved. In the new instance, agent $i$'s goods in her own bundle are worth $C_i-C_i(A_i)$, where $C_i(A_i)$ refers to the original instance, and her largest good outside her bundle is worth $c_i$. Hence $G_i(A_i)+a\,g_i\ge G_i/2$ in the new instance means $C_i(A_i)-a\,c_i\le C_i/2$ in the original one, and $\alpha$-EF1 on goods in the new instance means $\frac1\alpha$-EF1 on chores in the original one. Moreover, $G_i$ and $C_i$ are exchanged, which does not change $\kappa$. An impossibility result for one of the two sides thus also gives one for the other.

\paragraph{Sides.} We use the favorable items of \cref{sec:which} and treat the goods and the chores of each agent as two \emph{sides}. For agent $i$, the items favorable to her on the goods side are her goods in her bundle, worth $G_i(A_i)$, and those on the chores side are her chores in the other bundle, which cost her $C_i-C_i(A_i)$. Her largest unfavorable item on the goods side is worth $g_i$, and that on the chores side costs $c_i$. Since $v_i(A_i)-v_i(A_j)=2v_i(A_i)-V_i$, the inequalities in \cref{thm:clash} say that
\begin{itemize}
\item her favorable value on the goods side plus $a\,g_i$ is at least $\frac{G_i}2$, and her favorable value on the chores side plus $a\,c_i$ is at least $\frac{C_i}2$;
\item her favorable value on both sides plus $b\max\{g_i,c_i\}$ is at least $\frac{G_i+C_i}2$.
\end{itemize}
These conditions have the same form on both sides. An item that is a good for both agents lies on the goods side and is favorable to its recipient; an item that is a chore for both lies on the chores side and is favorable to the agent who does not receive it. Any other item can be made favorable to every agent who does not value it at $0$, as in \cref{alg:abs}.

\paragraph{Totals of zero.} \Cref{thm:clash} assumes that all totals are positive. If some total is $0$, there is no conflict: \cref{alg:sep} then guarantees the three inequalities even for $a=b=\frac12$. Indeed, it is EF1 on goods and on chores by \cref{thm:separate}, and by renaming the agents, we may assume that $G_1=0$ or $C_1=0$. If $G_1=0$, every item that agent~$2$ values positively goes to her, since the recipient in the first branch of the algorithm values the item positively. Both agents are then envy-free on goods. If $C_1=0$, every chore of agent~$2$ is worth at least $0$ to agent~$1$ and goes to agent~$1$, so both agents are envy-free on chores. In both cases, each agent is envy-free on one side and EF1 on the other, and since $v_i(A_i)-v_i(A_j)=\big(G_i(A_i)-G_i(A_j)\big)+\big(C_i(A_j)-C_i(A_i)\big)$, she is EF1 for mixed manna. By \cref{lem:two}, the three inequalities hold for $a=b=\frac12$.

\begin{proof}[Proof of \cref{thm:clash}, algorithm]
Suppose that \eqref{eq:tradeoff} holds. For each agent and each side, we divide the absolute values of her items of this side by her total on this side, so that every agent's total on every side is $1$. At some point, the algorithm decides how to allocate the rest of one side, and thereby which agent loses how much on it. Each agent's excess or shortfall on this side then determines how much she needs on the other side.

\emph{Pieces.} An item that is a good for both agents is one \emph{piece} on the goods side, and an item that is a chore for both is one piece on the chores side, valued by each agent at the scaled absolute value of her value. Any other item consists of one piece for each agent who does not value it at $0$, on the side of that agent's sign, valued only by her. If an item has two pieces, we process them in increasing order of the corresponding agents, and an item worth $0$ to both agents can be given to either one. The algorithm below assigns each piece to an agent, meaning that the piece should be favorable to her. Pieces of the first two kinds determine the recipient of their item. Items of the third kind are given as in \cref{alg:abs}, so that each of their pieces is favorable to the agent who values it, whatever the algorithm assigned. Compared with the assignment of the algorithm, this increases agent $i$'s favorable value on a side by the total value $t$ of such pieces, decreases her largest unfavorable item on that side by at most $t$, and does not affect the other agent. Since each condition that we prove says that the favorable value plus a fraction of the largest unfavorable item is at least a bound, it suffices to prove them for the assignment of the algorithm.

\emph{Algorithm.} The allocation rule is given in \cref{alg:two-clash}. For each side $s$ and agents $i,k$, let $U_{ik}^s$ be $i$'s total value for the pieces of side $s$ assigned to $k$, and let $m_i^s$ be her largest value for a piece of that side assigned to the other agent. In particular, $U_{ii}^s$ is her value for her own assigned pieces of side $s$. All these quantities are initially $0$. When a piece with nonnegative values $(p_1,p_2)$ is assigned to $k$, we add $p_i$ to $U_{ik}^s$ for both $i$, and replace $m_i^s$ by $\max\{m_i^s,p_i\}$ for $i\ne k$.

Initially, each piece is assigned to the agent who values it more. We change this rule at the first piece $o$ of a side $s$ for which this agent, say $r$, satisfies $U_{rr}^s+p_r\ge\frac12$, where $p_i$ is $i$'s value for $o$. Let $j$ be the other agent and $\theta=(\frac12-U_{rr}^s)/p_r$, where we will see that $\theta\in(0,1]$. If $o$ is assigned to $j$, then $r$ will lose the fraction $\theta$ of $o$ on this side, and otherwise, $j$ will lose at most the fraction $1-\theta$ of it. The largest fraction $\theta_i$ that agent $i$ may lose depends on the ratios of the totals. Let $\bar s$ be the other side, and let $\kappa_i$ be the unscaled total of agent $i$ on side $s$ divided by that on side $\bar s$. We define $\theta_i=\min\{a+b-1,\,\frac{2b-1}{1-\kappa}\}$ if $\kappa_i$ is larger than the other agent's ratio, and $\theta_i=a+b-1$ otherwise. If the two ratios differ, then $\kappa<1$ is the smaller ratio divided by the larger one. By~\eqref{eq:tradeoff}, $2(a+b-1)\ge1$ and $a+b-1+\frac{2b-1}{1-\kappa}\ge1$, so $\theta_1+\theta_2\ge1$. We assign $o$ to $j$ if $\theta\le\theta_r$, and to $r$ otherwise; all later pieces of side $s$ go to $j$. We then say that side $s$ is \emph{settled}. After assigning $o$, each agent's final value $X_i$ on side $s$ is known: $X_r=U_{rr}^s$ and $X_j=1-U_{jr}^s$. Put $d_i=\frac12-X_i$ and $\mu_i=m_i^s$ at this moment, and keep these quantities fixed. For the other side, define
\[
h_i(t)=\tfrac12+\max\big\{-at,\ \kappa_id_i-b\max\{\kappa_i\mu_i,t\}\big\}\quad(t\ge0).
\]
The first term in $h_i$ corresponds to the inequality for side $\bar s$, and the second one to the inequality for mixed manna, which also depends on the difference $d_i$ on side $s$. In other words, a shortfall on side $s$ increases the favorable value that agent $i$ needs on side $\bar s$.

For example, let $a=1$ and $b=\frac12$, let all totals be equal, and suppose that the first piece is a common good of scaled value $\frac35$ to each agent. Then $\theta=\frac56>\theta_1=\frac12$, so it is assigned to agent~$1$, and all later goods go to agent~$2$. Hence $(X_1,X_2)=(\frac35,\frac25)$, $(d_1,d_2)=(-\frac1{10},\frac1{10})$ and $(\mu_1,\mu_2)=(0,\frac35)$. For $t=\frac25$, the thresholds on chores are $h_1(t)=\frac15$ and $h_2(t)=\frac3{10}$, so the agent with fewer goods needs more favorable value on the chores side.

\begin{algorithm}[ht]
\caption{Algorithm for two agents with known positive totals (parameters $a$ and $b$ that satisfy \eqref{eq:tradeoff})}
\label{alg:two-clash}
\begin{algorithmic}[1]
\STATE scale each agent's values on each side by her total; initialize $U_{ik}^s=m_i^s=0$ for both sides and all $i,k$; no side has been settled
\FOR{each arriving item}
  \STATE form its pieces as above and process them in increasing agent order when there are two
  \FOR{each piece on side $q$, with values $(p_1,p_2)$}
    \IF{no side has been settled}
      \STATE let $r$ maximize $p_r$ and put $j=3-r$
      \IF{$U_{rr}^q+p_r<\frac12$}
        \STATE assign the piece to $r$ and update $U,m$
      \ELSE
        \STATE put $s=q$ and $\theta=(\frac12-U_{rr}^s)/p_r$; assign the piece to $j$ if $\theta\le\theta_r$, and to $r$ otherwise; update $U,m$
        \STATE side $s$ is now settled: every later piece of this side goes to $j$
        \STATE set $X_r=U_{rr}^s$, $X_j=1-U_{jr}^s$, $d_i=\frac12-X_i$, and $\mu_i=m_i^s$ for $i=1,2$; define $h_i$ as above
        \STATE both agents are active on the other side $\bar s$
      \ENDIF
    \ELSIF{$q=s$}
      \STATE assign the piece to $j$ and update $U,m$
    \ELSE
      \IF{both agents are active}
        \STATE if $U_{ii}^{\bar s}\ge h_i(\max\{m_i^{\bar s},p_i\})$ for some agent $i$, make one such agent inactive
      \ENDIF
      \STATE assign the piece to an active agent with largest $p_i$ and update $U,m$
    \ENDIF
  \ENDFOR
  \STATE give a common good to its assigned agent and a common chore to the other agent; for any other item $o$, give it to agent~$1$ if $v_1(o)>0$ or $v_2(o)<0$, and to agent~$2$ otherwise
\ENDFOR
\end{algorithmic}
\end{algorithm}

All remaining ties are broken in favor of the smaller index. The algorithm processes at most two pieces per item and takes constant time per item.

\emph{Some side is settled.} Otherwise, every piece would be assigned to an agent who values it at least as much as the other agent, so at the end, $U_{11}^s+U_{22}^s\ge1$ on each side $s$, and some agent $i$ would have $U_{ii}^s\ge\frac12$. However, side $s$ would then have been settled when she reached this value.

\emph{Side $s$.} Let $x=U_{rr}^s$ and $y=U_{jr}^s$ just before $o$ arrives. Every earlier piece of side $s$ was assigned to an agent who values it at least as much as the other agent, so $y\le x$, and $x<\frac12$ by the choice of $o$; in particular, $\theta\in(0,1]$. Also, $p_j\le p_r$. Let $k$ be the agent to whom $o$ is not assigned, let $k'$ be the other one, let $p=p_k$, and let $\varphi=\theta$ if $k=r$ and $\varphi=1-\theta$ if $k=j$. Then $\varphi\le\theta_k$: this is the rule of the algorithm for $k=r$, and for $k=j$, it holds as $\theta>\theta_r\ge1-\theta_j$. We claim that $d_k\le\varphi p$, $\mu_k\ge p$ and $d_{k'}\le-\varphi p$. The second inequality holds as $o$ is not assigned to $k$. If $k=r$, then $d_r=\frac12-x=\theta p_r=\varphi p$ and $d_j=y-\frac12\le x-\frac12=-\varphi p$. If $k=j$, then $d_j=y+p_j-\frac12\le x+p_j-\frac12=p_j-\theta p_r\le(1-\theta)p_j=\varphi p$ and $d_r=\frac12-x-p_r=-(1-\theta)p_r\le-\varphi p$. This proves the claim. Since $\varphi\le a+b-1\le a$, we obtain $X_i+a\,\mu_i\ge\frac12$ for both agents, which is the inequality for side $s$ (later pieces can only increase $r$'s largest unfavorable value on side $s$).

\emph{Properties of $h_i$.} Each $h_i$ is nonincreasing, and $\frac12-t\le h_i(t)\le\frac12$, because $a\le1$, $d_{k'}\le0$ and $d_k\le\varphi p\le(a+b-1)\mu_k\le b\mu_k$. We claim that $h_1(t)+h_2(t)+t\le1$ for every $t\ge0$. Let $z=\kappa_kp$, $\nu=\frac{\kappa_{k'}}{\kappa_k}$ and $M=\max\{z,t\}$. Since $d_k\le\varphi p$, $\mu_k\ge p$ and $d_{k'}\le-\varphi p$, we have $\kappa_kd_k-b\max\{\kappa_k\mu_k,t\}\le\varphi z-bM$ and $\kappa_{k'}d_{k'}-b\max\{\kappa_{k'}\mu_{k'},t\}\le-\nu\varphi z-bt$. Therefore, it suffices to show that each of the following four sums is at most $-t$:
\begin{align*}
(-at)+(-at)&\le-t,\\
(-at)+(-\nu\varphi z-bt)&\le-(a+b)t\le-t,\\
(\varphi z-bM)+(-at)&\le-t+(\varphi-b+1-a)M\le-t,\\
(\varphi z-bM)+(-\nu\varphi z-bt)&\le-t+\big(\max\{0,\varphi(1-\nu)\}-(2b-1)\big)M\le-t.
\end{align*}
The first two hold as $a,b\ge\frac12$, and the third as $\varphi\le a+b-1$. For the last one, we need $\varphi(1-\nu)\le2b-1$. This is clear if $\nu\ge1$. Otherwise, $\kappa_k$ is the larger ratio and $\nu=\kappa$, so $\varphi\le\theta_k\le\frac{2b-1}{1-\kappa}$. This proves the claim.

\emph{Side $\bar s$.} Let $Z_i$ and $m_i$ be the values of $U_{ii}^{\bar s}$ and $m_i^{\bar s}$ at the end. We show that $Z_i\ge h_i(m_i)$ for both agents. If $i$ became inactive, she met her condition at that moment and the piece went to the other agent. Afterwards, $U_{ii}^{\bar s}$ stayed fixed while $m_i^{\bar s}$ could only grow, so $Z_i\ge h_i(m_i)$ since $h_i$ is nonincreasing. Now let $i$ be active at the end, and let $i'$ be the other agent. If no piece of side $\bar s$ is assigned to $i'$, then $Z_i=1\ge h_i(m_i)$. Otherwise, let $u$ be the last piece of side $\bar s$ assigned to $i'$, with values $p_{i'}\ge p_i$. Every piece of $i'$ was assigned to her while $i$ was active and valued it at most as much as $i'$. If $u$ was assigned after side $s$ was settled, then both agents were active at that moment, and as $i$ is still active at the end and $u$ went to $i'$, no agent became inactive then, so $i'$ did not meet her condition. Since $h_{i'}$ is nonincreasing, this gives $Z_{i'}-p_{i'}<h_{i'}(p_{i'})$. If $u$ was assigned before, then $Z_{i'}<\frac12$, so again $Z_{i'}-p_{i'}<\frac12-p_{i'}\le h_{i'}(p_{i'})$. Hence $i$ values the pieces of side $\bar s$ assigned to $i'$ at less than $h_{i'}(p_{i'})+p_i\le h_{i'}(p_i)+p_i$, so $Z_i>1-h_{i'}(p_i)-p_i\ge h_i(p_i)\ge h_i(m_i)$, where the second inequality is $h_1(t)+h_2(t)+t\le1$ for $t=p_i$, and the third holds as $m_i\ge p_i$ and $h_i$ is nonincreasing.

\emph{Conclusion.} The first term in the definition of $h_i$ gives $Z_i+a\,m_i\ge\frac12$, which is the inequality for side $\bar s$. The second term gives $\kappa_iX_i+Z_i+b\max\{\kappa_i\mu_i,m_i\}\ge\frac{\kappa_i+1}2$. Multiplying by agent $i$'s unscaled total on side $\bar s$, we obtain that her favorable value on both sides plus $b\max\{g_i,c_i\}$ is at least $\frac{G_i+C_i}2$, which is the inequality for mixed manna.
\end{proof}

\paragraph{Impossibility.} By choosing the parity of the number of items of almost the same size, the adversary can control the difference between the agents' bundles on one side modulo $2$.

\begin{lemma}\label{lem:steer}
Let $0<\gamma\le1$ and $y\in\mathbb R$, and let $N$ be a sufficiently large number that depends only on $\gamma$. The adversary can send items, each with a size in $(0,1]$ and with total size $N$, so that whatever the algorithm does, the total size $D$ of the items that agent~$1$ receives minus that of the items that agent~$2$ receives finally satisfies $|D|>4$ or $|D-y-2h|<\gamma$ for some integer $h$.
\end{lemma}

\begin{proof}
Choose $L$ with $2^{-L}<\frac\gamma4$, and a multiple $y'$ of $2^{-L}$ with $|y-y'|\le2^{-L}$. For $\sigma=L,L-1,\dots,1$ in turn, the adversary sends one item of size $2^{-\sigma}$ if $D-y'$ is not a multiple of $2^{1-\sigma}$, and no item otherwise. Before step $\sigma$, $D-y'$ is a multiple of $2^{-\sigma}$, which holds for $\sigma=L$ since $D=0$. An item of size $2^{-\sigma}$ changes $D$ by $2^{-\sigma}$ or $-2^{-\sigma}$, so after step $\sigma$, $D-y'$ is a multiple of $2^{1-\sigma}$, whichever agent receives the item. Hence, after step $1$, $D=y'+m$ for an integer $m$. Let $P<1$ be the total size of these items, so that $|D|\le P$.

Next, $k$ items of size $\xi=\frac{N-P}k$ arrive, where $k\in\{\lceil N-P\rceil,\lceil N-P\rceil+1\}$ is chosen with $k\equiv m\pmod2$. Then the total size is $N$, and $0\le1-\xi=\frac{k-(N-P)}k<\frac2{N-1}$. If agent~$1$ receives $t$ of them, the final difference is $D=y'+m+z\xi$ with $z=2t-k$, and $m+z$ is even as $z\equiv k\equiv m\pmod2$. If $|z|\ge6$, then $|D|\ge6\xi-1>4$ for large $N$. Otherwise, $D$ differs from $y+m+z$ by at most $2^{-L}+|z|(1-\xi)<\frac\gamma4+\frac{10}{N-1}<\gamma$ for large $N$.
\end{proof}

\begin{proof}[Proof of \cref{thm:clash}, impossibility]
Suppose that \eqref{eq:tradeoff} does not hold. We show that no online algorithm guarantees the second and the third inequality. The statement for the first and the third follows by exchanging goods and chores. Since \eqref{eq:tradeoff} does not hold, $0\le\min\{a+b-1,\frac{2b-1}{1-\kappa}\}<2-a-b\le1$, where the second term is $\infty$ if $\kappa=1$. Thus, we can choose $\theta\in(0,1)$ strictly between the minimum and $2-a-b$. Then $\min\{a+b-\theta,\,2b-(1-\kappa)\theta\}<1$ and $a+b-1+\theta<1$. Let $\gamma\in(0,1]$ be so small that both inequalities still hold if we add $3\gamma$ to the left-hand sides, and let $N$ be large. We rename the agents so that $\frac{G_2}{C_2}=\kappa\frac{G_1}{C_1}$.

\emph{Goods.} The goods arrive first. We scale each agent's values so that $G_1=G_2=N$. Every good is worth the same to both agents, and the adversary uses \cref{lem:steer} with $y=-2\theta$, where the size of a good is its value. Let $\lambda=\frac N2-G_1(A_1)$ be the amount by which agent~$1$ falls short of half the value of the goods. Since the goods have the same value to both agents, this amount is $-\lambda$ for agent~$2$. The difference in \cref{lem:steer} is $D=-2\lambda$, so $|\lambda|>2$, or $\lambda$ is within $\frac\gamma2$ of $\theta-h$ for some integer $h$. Hence $\lambda\ge\theta-\frac\gamma2$ or $\lambda\le\theta-1+\frac\gamma2$.

\emph{Case 1: $\lambda\ge\theta-\frac\gamma2$.} The adversary sends chores that cost agent~$1$ at most $1$ each. Since the scaled chores totals satisfy $C_1=\kappa C_2$, it can let every chore cost agent~$2$ exactly $\frac1\kappa$ times as much as agent~$1$. Let $\lambda'=C_1(A_1)-\frac{C_1}2$ at the end; then $C_2(A_2)-\frac{C_2}2=-\frac{\lambda'}\kappa$. The third inequality for agent~$1$ gives $\lambda+\lambda'\le b$, since all her items have absolute value at most $1$. For agent~$2$, all items have absolute value at most $\frac1\kappa$, so the second inequality gives $-\frac{\lambda'}\kappa\le\frac a\kappa$, and the third one gives $-\lambda-\frac{\lambda'}\kappa\le\frac b\kappa$. Hence $\lambda'$ must lie in the interval between $-\min\{a,\,b+\kappa\lambda\}$ and $b-\lambda$. The length of this interval is $\min\{a+b-\lambda,\,2b-(1-\kappa)\lambda\}$. As $\lambda\ge\theta-\frac\gamma2$, this is at most $\min\{a+b-\theta,\,2b-(1-\kappa)\theta\}+\frac\gamma2<1-2\gamma$, and the interval lies in $[-1,1+\frac\gamma2]$.

\emph{Case 2: $\lambda\le\theta-1+\frac\gamma2$.} The adversary sends chores that cost agent~$2$ at most $1$ each and agent~$1$ exactly $\kappa$ times as much. Let $\lambda'=C_2(A_2)-\frac{C_2}2$ at the end; then $C_1(A_1)-\frac{C_1}2=-\kappa\lambda'$. The third inequality for agent~$2$ gives $-\lambda+\lambda'\le b$, and the second one for agent~$1$ gives $-\kappa\lambda'\le a\kappa$. Hence $\lambda'$ must lie in the interval between $-a$ and $b+\lambda\le b-1+\theta+\frac\gamma2$. Its length is at most $a+b-1+\theta+\frac\gamma2<1-2\gamma$, and it lies in $[-1,1]$.

\emph{Chores.} In both cases, $\lambda'$ must lie in an interval that is contained in $[-1,\frac32]$ and has length less than $1-2\gamma$. Therefore, there is a number $y'$ such that for every integer $h$, no number within $\gamma$ of $y'+h$ lies in this interval. In Case~1, the adversary uses \cref{lem:steer} with $y=2y'$, where the size of a chore is its cost to agent~$1$. The difference in the lemma is then $D=2\lambda'$, so $|\lambda'|>2$, or $\lambda'$ is within $\frac\gamma2$ of $y'+h$ for some integer $h$. In both cases, $\lambda'$ lies outside the interval, a contradiction. In Case~2, the adversary does the same with $y=-2y'$ and the costs to agent~$2$, for which $D=-2\lambda'$.

Since $N$ can be arbitrarily large, whereas the scaled chores totals are $N$ times numbers that depend only on the given totals and all items have absolute value at most $\frac1\kappa$, the items can be arbitrarily small relative to $G_i$ and $C_i$.
\end{proof}

\paragraph{Relative guarantees.} For identical valuations, the two kinds of fairness conflict even if one of them is only required up to an arbitrary constant factor.

\begin{proposition}\label{prop:relative}
Even for two agents with identical valuations and known totals, no online algorithm guarantees EF1 for mixed manna together with $\alpha$-EF1 on goods for any $\alpha>0$, or together with $\beta$-EF1 on chores for any $\beta\ge1$.
\end{proposition}

\begin{proof}
For goods, both agents have the same values, and the first item is a chore of cost $1$. Let $d$ be its recipient and $j$ the other agent. All later items are goods with total value $1$, so that $G_i=C_i=1$. Since no good is worth more than the chore, $d$ is EF1 for mixed manna if and only if $G_d(A_d)\ge G_d(A_j)$, that is, if and only if her goods are worth at least $\frac12$. Let $0<\varepsilon<\min\{\frac12,\frac{\alpha}{\alpha+2}\}$. The first good has value $\varepsilon$. If $d$ receives it, a good of value $1-\varepsilon$ follows, which she must receive since $\varepsilon<\frac12$. Then $j$ holds no good, while $d$'s goods are worth $\varepsilon>0$ to $j$ after removing one of them. Otherwise, two goods of value $\frac{1-\varepsilon}2<\frac12$ follow, and $d$ must receive both. Then $j$'s goods are worth $\varepsilon<\alpha\cdot\frac{1-\varepsilon}2$, where $\frac{1-\varepsilon}2$ is her value of $d$'s goods after removing one of them. In both cases, $j$ is not $\alpha$-EF1 on goods.

The statement for chores follows by exchanging goods and chores, as described at the beginning of this subsection.
\end{proof}

\subsection{More Agents}\label{app:more}

\Cref{thm:many} follows from the next two theorems, which give explicit bounds.

\begin{theorem}\label{thm:three}
For $n\ge3$ agents, there exists an online algorithm that, given $G_i$ and $C_i$ for each agent $i$, guarantees PROP1 on goods and on chores as well as $v_i(A_i)+b\max\{g_i,c_i\}\ge\frac{V_i}n$ for every agent $i$, where $b=2-\min\big\{\frac3n,\frac2{n-2}\big\}$.
\end{theorem}

\begin{theorem}\label{thm:five}
Let $n\ge2$, and suppose that an online algorithm that knows $G_i$ and $C_i$ for each agent $i$ guarantees $v_i(A_i)+b\max\{g_i,c_i\}\ge\frac{V_i}{n}$ for every agent $i$, together with PROP1 on goods or together with PROP1 on chores. Then $b\ge2-\frac rn-\frac1r$ for every integer $r$ with $1\le r<n$. This holds even if the number of items is known and all agents have the same totals, however small the items are relative to the totals.
\end{theorem}

\begin{proof}[Proof of \cref{thm:many}]
For $n=3$, \cref{thm:three} gives $b=1$, and for $n\ge5$, \cref{thm:five} with $r=2$ gives $b\ge\frac32-\frac2n>1$. This proves part~(i). In part~(ii), the upper bound is \cref{thm:three}. Conversely, the integer $r=\lceil\sqrt n\,\rceil$ satisfies $r<n$ and $\frac rn+\frac1r\le\frac{\sqrt n+1}n+\frac1{\sqrt n}=\frac2{\sqrt n}+\frac1n\le\frac3{\sqrt n}$, so \cref{thm:five} gives $b\ge2-\frac3{\sqrt n}$.
\end{proof}

\paragraph{Upper bound.} We now prove \cref{thm:three}. The algorithm maintains a fractional allocation that is proportional on each side, and uses it to decide which agent receives each arriving item. At most $n-1$ items on each side are split in the fractional allocation, and we choose their recipients so that no agent loses too much. Rounding a fractional allocation in which few items are split is a common way to obtain PROP1 offline \citep{BarmanKr19,AzizMoSa20}. Online, however, the recipient of each split item must be chosen when it arrives, without knowing which items will be split later.

\emph{The fractional allocation.} The \emph{goods side} consists of the items that some agent values positively, and the \emph{chores side} of the items that every agent values negatively. Any other item goes to an agent who values it at $0$. On the goods side, agent $i$'s normalized value for item $o$ is $\max\{v_i(o),0\}/G_i$ (or $0$ if $G_i=0$), and on the chores side, her normalized cost is $-v_i(o)/C_i$ (if this side is not empty, every $C_i$ is positive). On each side separately, every agent is initially active. Each unassigned part of an item goes to an active agent with the largest normalized value on the goods side, or the smallest normalized cost on the chores side. If another agent is active, we stop assigning to her when the normalized values (or costs) of her parts on this side add up to $\frac1n$, make her inactive on this side, and continue with the remaining part. If she reaches $\frac1n$ just as the whole item has been assigned, we also assign a part of size $0$ to the next active agent.

On the goods side, an agent who becomes inactive has normalized value exactly $\frac1n$. If agent $i$ with $G_i>0$ is active at the end, each part of another agent $j$'s bundle was given to $j$ while $i$ was active, so $i$'s normalized value of $j$'s parts is at most $j$'s, which is at most $\frac1n$. Since $i$'s normalized values add up to $1$, her own parts have normalized value at least $\frac1n$. On the chores side, every agent's normalized cost is at most $\frac1n$ while another agent is active. If $i$ is the only active agent at the end, the other agents have normalized cost $\frac1n$ each, and $i$'s normalized cost of their parts is at least as large. Since $i$'s normalized costs of the items on the chores side add up to at most $1$, her own normalized cost is at most $\frac1n$. Hence every agent $i$ has goods of value at least $\frac{G_i}n$ and chores of cost at most $\frac{C_i}n$ in the fractional allocation, where we ignore chores on the goods side.

\emph{Losses.} Suppose that an item is split, and let $f_i$ be agent $i$'s part of it, where $f_i=0$ if she has no part. If the item is given to agent $r$, then on the goods side, every agent $i\neq r$ \emph{loses} $f_i$, and on the chores side, only $r$ loses $1-f_r$. Let $\ell_i^g$ and $\ell_i^c$ be the sums of agent $i$'s losses on the two sides. Put $\delta=\min\big\{\frac3{2n},\frac1{n-2}\big\}$ and $\beta=1-2\delta$, so that $1+\beta=2-\min\big\{\frac3n,\frac2{n-2}\big\}$ is the number $b$ in \cref{thm:three}. Since $\delta\le\frac12$, we have $\beta\ge0$. The algorithm will ensure that every agent $i$ satisfies
\begin{equation}\label{eq:loss-limits}
\ell_i^g\le1,\quad\ell_i^c\le1\quad\text{and}\quad\ell_i^g+\ell_i^c\le1+\beta.
\end{equation}
An agent who loses a part of a good does not receive this good, so $G_i(A_i)\ge\frac{G_i}n-\ell^g_ig_i$. For a split chore given to agent $i$, she holds $1-f_i$ more of it than in the fractional allocation, so $C_i(A_i)\le\frac{C_i}n+\ell^c_ic_i$. Hence \eqref{eq:loss-limits} implies PROP1 on goods and on chores, and $v_i(A_i)\ge\frac{V_i}n-\ell^g_ig_i-\ell^c_ic_i\ge\frac{V_i}n-(1+\beta)\max\{g_i,c_i\}$.

\emph{Keeping the losses small.} If an item is split, all agents with a part of it except the last one become inactive on this side, and later items of this side are only split among the agents who are still active. If only one agent is left, no further item of this side is split; for the analysis, we then count her as inactive, too. For each side $s\in\{g,c\}$, let $\bar s$ be the other side and $N_s$ the set of agents active on side $s$ in this sense, and let $(x)_+=\max\{x,0\}$. For $i\in N_s$, let $e_i^s=\ell_i^s$ if $i\in N_{\bar s}$, and $e_i^s=\ell_i^s+(\ell_i^{\bar s}-\beta)_+$ otherwise. By \eqref{eq:loss-limits}, an agent who is active only on side $s$ can still lose exactly $1-e_i^s$. Let $E^s=\sum_{i\in N_s}e_i^s$, and let $k=|N_g\cap N_c|$ be the number of agents who are active on both sides. The algorithm maintains \eqref{eq:loss-limits} for every agent and
\begin{equation}\label{eq:loss-condition}
E^g\le1,\quad E^c\le1\quad\text{and, if $k\ge1$,}\quad E^g+E^c\le\sigma_k,
\end{equation}
where $\sigma_1=1+\beta$ and $\sigma_k=(n-k)\delta$ for $k\ge2$. This holds in the beginning, since $\sigma_n=0$. Since $\sigma_2=(n-2)\delta\le1$, the bound $\sigma_k$ is nonincreasing in $k$: the fewer agents are active on both sides, the larger the losses can be.

\begin{algorithm}[ht]
\caption{Algorithm for three or more agents with known totals (input: $G_i$ and $C_i$)}
\label{alg:three-totals}
\begin{algorithmic}[1]
\STATE all agents are active on both sides; $\ell_i^g\gets0$ and $\ell_i^c\gets0$ for each agent $i$
\FOR{each arriving item $o$}
  \IF{$o$ belongs to neither side}
    \STATE give $o$ to an agent who values it at $0$
  \ELSE
    \STATE extend the fractional allocation of the respective side by $o$, and update the sets of active agents
    \STATE let $r$ be an agent with a part of $o$ such that if $o$ is given to $r$ and the losses are updated, \eqref{eq:loss-limits} and \eqref{eq:loss-condition} hold
    \STATE update the losses; give $o$ to $r$, unless $o$ is a chore for $r$ on the goods side, in which case give $o$ to an agent who values it positively
  \ENDIF
\ENDFOR
\end{algorithmic}
\end{algorithm}

If $o$ is not split, the only agent with a part of it can be chosen, since no agent loses anything. The exception in the last step can only reduce losses. Hence it remains to show that for every split item, a suitable agent $r$ exists in \cref{alg:three-totals}.

\emph{It suffices to consider losses of single agents.} Let an item of side $s$ be split between the agents in $S\subseteq N_s$, where $|S|\ge2$, and suppose that \eqref{eq:loss-limits} and \eqref{eq:loss-condition} hold before. Let $\mathcal D$ be the set of vectors $d\ge0$ such that they still hold afterwards if every agent $i\in S$ loses $d_i$. We will see that $\mathcal D$ is convex and contains the zero vector. For $i\in S$, let $\mu_i\ge0$ be the smallest number such that $\mathcal D$ contains the vector in which $i$ loses $1-\mu_i$ and no other agent loses anything. We will show that $\sum_{i\in S}\mu_i\le1$. Then a suitable agent $r$ exists. For a chore, some agent $r\in S$ has $f_r\ge\mu_r$, since the parts $f_i$ add up to $1$. If she receives the chore, she loses $1-f_r\le1-\mu_r$, and no other agent loses anything. For a good, if $\mu_r=1$ for some $r$, then $\mu_i=0$ for all other agents, and we give the good to $r$. Otherwise, choose probabilities $p_i\ge\mu_i$ with $\sum_{i\in S}p_i=1$. If agent $r$ were drawn with these probabilities, the expected value of $\sum_{i\in S\setminus\{r\}}\frac{f_i}{1-\mu_i}$ would be $\sum_{i\in S}\frac{(1-p_i)f_i}{1-\mu_i}\le\sum_{i\in S}f_i=1$, so some agent $r$ satisfies $\sum_{i\ne r}\frac{f_i}{1-\mu_i}\le1$, and she receives the good. For a good, the vector of losses is thus a convex combination of the zero vector and the vectors in which a single agent $i\ne r$ loses $1-\mu_i$. For a chore, it lies on the segment between the zero vector and the vector in which only $r$ loses $1-\mu_r$. In both cases, it lies in $\mathcal D$.

\emph{The numbers $\mu_i$.} We write $e_i=e_i^s$, $E=E^s$ and $E'=E^{\bar s}$ for the values before the item. Let $L$ be the set of agents who become inactive on side $s$, and let $M=N_s\setminus L$. If $S=N_s$, then $L=N_s$ and $M=\emptyset$. Otherwise, $L$ consists of all agents in $S$ except the last one, $z$, and $z\in M$. We treat $M$ as a single \emph{unit}: let $e_M=\sum_{i\in M}e_i$ and $d_M=d_z$, or $e_M=0$ if $M=\emptyset$. Let $u_i=e_i+d_i$ for $i\in L$ and for $i=M$. Let $Q=L\cap N_{\bar s}$ and $p=|Q|$, so that $k'=k-p$ agents are active on both sides afterwards. An agent in $Q$ is afterwards active only on side $\bar s$, and $e_i^{\bar s}$ increases by $(u_i-\beta)_+$. Therefore, after the item, \eqref{eq:loss-limits} and \eqref{eq:loss-condition} hold if and only if
\begin{itemize}
\item[(a)] $u_i\le1$ for every $i\in L$ and for $i=M$ (if $M\neq\emptyset$),
\item[(b)] $E'+\sum_{i\in Q}(u_i-\beta)_+\le1$, and
\item[(c)] $u_M+E'+\sum_{i\in Q}(u_i-\beta)_+\le\sigma_{k'}$ if $k'\ge1$.
\end{itemize}
Indeed, for the agents in $L\setminus Q$, \eqref{eq:loss-limits} is equivalent to~(a). For an agent who is active on exactly one side afterwards, it follows from the bound on $E^g$ or $E^c$ and, if she is in $Q$, from~(a); for an agent who is active on both sides, it follows from \eqref{eq:loss-condition}, as $\sigma_{k'}\le1+\beta$. The left-hand sides in (a)--(c) are convex in $d$, so $\mathcal D$ is convex.

Since $\beta\ge0$, nonnegative numbers $x_1,x_2,\dots$ satisfy $\sum_j(x_j-\beta)_+\le\big(\sum_jx_j-\beta\big)_+$, which we use repeatedly. If $d=0$, then (a) holds as $E\le1$, the left-hand side of (b) is at most $\max\{E',E+E'-\beta\}\le1$ if $k\ge1$ and equal to $E'$ if $k=0$, and that of (c) is at most $E+E'\le\sigma_k\le\sigma_{k'}$. So $\mathcal D$ contains the zero vector. For $i\in Q$, let $R_i=\sum_{j\in Q\setminus\{i\}}(e_j-\beta)_+$, and let $R=\sum_{j\in Q}(e_j-\beta)_+$. The loss of an agent in $L\setminus Q$ only affects~(a), so $\mu_i=e_i$ for her. Solving (a)--(c) for the loss of a single agent gives $\mu_i=e_i+h_i$ for $i\in Q$ and $\mu_z=e_M+h_M$ if $M\ne\emptyset$, where, since $1-\beta=2\delta$,
\[
h_i=\max\{0,\ E'+R_i-\beta,\ e_M+E'+R_i+2\delta-\sigma_{k'}\}\quad\text{and}\quad h_M=\max\{0,\ 1+E'+R-\sigma_{k'}\},
\]
and the terms with $\sigma_{k'}$ are omitted if $k'=0$. As $\sum_{i\in L}e_i+e_M=E$, the inequality $\sum_{i\in S}\mu_i\le1$ that we want to show says that
\begin{equation}\label{eq:sum-h}
E+\textstyle\sum_{i\in Q}h_i+h_M\le1,
\end{equation}
where $h_M=0$ if $M=\emptyset$.

\emph{Proof of \eqref{eq:sum-h}.} The definition of $\delta$ gives $n\delta\le\frac32$ and $(n-2)\delta\le1$, and thus $(n-1)\delta\le\frac54$ and $(n+1)\delta\le2$. Since $E+E'\le\sigma_k$ for $k\ge1$ and $\beta=1-2\delta$, we obtain $E+E'\le\beta+\frac12$ if $k\ge2$, $E+E'\le\min\{\beta+\frac14,\,\beta+\delta,\,2\beta\}$ if $k\ge3$, and $E+E'\le\beta$ if $k\ge4$.

\emph{Case $p=0$.} Then $Q=\emptyset$. If $k'=0$, \eqref{eq:sum-h} is $E\le1$. Otherwise, $k'=k$, and $E+h_M=\max\{E,\,1+E+E'-\sigma_k\}\le1$.

\emph{Case $p\ge1$ and $k'\le1$.} Let $U$ consist of the agents in $Q$ and, if $k'=1$, the unit $M$, so that $U$ has $k$ elements. For $i\in U$, let $T_i=\sum_{j\in U\setminus\{i\}}(e_j-\beta)_+$. Since $\sigma_1=1+\beta$ and $2\delta-\sigma_1=-2\beta$, we have $h_i=(E'+T_i-\beta)_+$ for every $i\in U$, and $h_M=0$ if $k'=0$. Thus, \eqref{eq:sum-h} says that $E+\sum_{i\in U}(E'+T_i-\beta)_+\le1$, where $T_i\le(E-\beta)_+$. This follows from the bounds on $E+E'$ above:
\begin{itemize}
\item If $k=1$, then $T_i=0$, and $E+(E'-\beta)_+=\max\{E,\,E+E'-\beta\}\le1$.
\item If $k=2$, let $U=\{i,j\}$; then $T_i+T_j\le(E-\beta)_+$. If both terms of the sum are positive, we get $E+2E'-2\beta+T_i+T_j\le\max\{E+2E'-2\beta,\,2E+2E'-3\beta\}\le2(E+E'-\beta)\le1$. If only one of them is positive, we get at most $E+E'-\beta+(E-\beta)_+\le\max\{E+E'-\beta,\,2(E+E'-\beta)\}\le1$. If none is positive, we get $E\le1$.
\item If $k=3$, then $E'+T_i-\beta\le\max\{E'-\beta,\,E+E'-2\beta\}\le(E'-\beta)_+$, so we get at most $E+3(E'-\beta)_+\le\max\{E,\,3(E+E'-\beta)\}\le1$.
\item If $k\ge4$, then $E$ and $E'$ are at most $\beta$, so all terms of the sum are $0$, and we get $E\le1$.
\end{itemize}

\emph{Case $p\ge1$ and $k'\ge2$.} Then $k\ge3$, $M\ne\emptyset$ and $\sigma_{k'}=\sigma_k+p\delta$. If $p\ge2$, then $k\ge4$, so $E$ and $E'$ are at most $\beta$ and $R_i=R=0$. Since $e_M+E'\le\sigma_k$, this gives $h_i=0$ for every $i\in Q$, and $E+h_M=\max\{E,\,1+E+E'-\sigma_k-p\delta\}\le1$.

It remains to consider $p=1$. Let $Q=\{i\}$; then $R_i=0$ and $R=(e_i-\beta)_+\le(E-\beta)_+\le\delta$. If $h_M=0$, then \eqref{eq:sum-h} holds because $E\le1$, $E+E'-\beta\le\delta$ and $E+(e_M+E'+\delta-\sigma_k)\le e_M+\delta\le\sigma_3+\delta=(n-2)\delta\le1$. Now let $h_M>0$, so that $E+h_M=1-\delta+R+(E+E'-\sigma_k)\le1-\delta+R$.
\begin{itemize}
\item If $h_i=0$, then \eqref{eq:sum-h} follows from $R\le\delta$.
\item If $h_i=E'-\beta>0$, then $E\le2\beta-E'<\beta$, so $R=0$, and \eqref{eq:sum-h} follows from $E'-\beta\le\delta$.
\item If $h_i=e_M+E'+\delta-\sigma_k$, then $E+h_i+h_M=1+(E+E'-\sigma_k)+(e_M+R+E'-\sigma_k)\le1$, since $e_M+R\le e_M+e_i\le E$.
\end{itemize}

Hence \eqref{eq:loss-limits} holds at the end, which proves \cref{thm:three}. The algorithm takes $O(n^2)$ time per item.\qed

\paragraph{Lower bound.} We derive \cref{thm:five} from the following bound, in which the guarantee on goods uses a fraction $a$ of the removed good.

\begin{theorem}\label{thm:trade}
Let $a\in[0,1]$ and $b\ge0$, and suppose that the algorithm knows $G_i$ and $C_i$ for each agent. If an online algorithm guarantees an allocation in which every agent $i$ satisfies $G_i(A_i)+a\,g_i\ge\frac{G_i}{n}$ and $v_i(A_i)+b\max\{g_i,c_i\}\ge\frac{V_i}{n}$, then $n(1-a)+r\max\{0,\,1-\frac rn-b+a\}\le1$ for every integer $r$ with $1\le r<n$. The same holds with $C_i(A_i)-a\,c_i\le\frac{C_i}{n}$ in place of the first inequality. Both statements hold even if the number of items is known, all agents have the same totals, every item either is worth between $1-\varepsilon$ and $1$ to every agent or costs every agent between $1-\varepsilon$ and $1$, for a given $\varepsilon>0$, and all goods and chores totals are larger than a given number.
\end{theorem}

\begin{proof}[Proof of \cref{thm:five}]
For PROP1 on goods, let $a=1$. The condition of \cref{thm:trade} becomes $r\max\{0,2-\frac rn-b\}\le1$, that is, $b\ge2-\frac rn-\frac1r$. Since the totals can be arbitrarily large while every item has absolute value at most $1$, the items can be arbitrarily small relative to the totals. Chores are handled in the same way.
\end{proof}

\Cref{tab:bounds} lists the bounds for several values of $n$. It also contains the value $\frac{2(n-1)}n$ that the simpler \cref{alg:sep} achieves, since subtracting its two bounds in the proof of \cref{thm:separate} gives $v_i(A_i)+\frac{n-1}n(g_i+c_i)\ge\frac{V_i}n$. The improvement of \cref{alg:three-totals} is largest for few agents. PROP1 in all three senses corresponds to $b=1$, which can be achieved for $n=3$ but not for $n\ge5$. For $n=4$, the smallest possible $b$ is between $1$ and $1.25$. If we insist on the stronger guarantee of \cref{alg:sep} on goods, i.e., $a=\frac{n-1}n$, then \cref{thm:trade} with $r=1$ shows that its value $b=\frac{2(n-1)}n$ is the best possible.

\begin{table}[ht]
\centering
\small
\caption{Bounds on the smallest $b$ for which PROP1 on goods, PROP1 on chores and $v_i(A_i)+b\max\{g_i,c_i\}\ge\frac{V_i}n$ can be guaranteed when the totals are known. All numbers are rounded to two decimal places.}
\label{tab:bounds}
\vskip 0.05in
\begin{tabular}{@{}lcccccccc@{}}
\toprule
$n$ & $3$ & $4$ & $5$ & $6$ & $8$ & $10$ & $20$ & $100$\\
\midrule
lower bound (\cref{thm:five}) & $0.83$ & $1$ & $1.10$ & $1.17$ & $1.29$ & $1.37$ & $1.55$ & $1.80$\\
upper bound (\cref{thm:three}) & $1$ & $1.25$ & $1.40$ & $1.50$ & $1.67$ & $1.75$ & $1.89$ & $1.98$\\
\cref{alg:sep} & $1.33$ & $1.50$ & $1.60$ & $1.67$ & $1.75$ & $1.80$ & $1.90$ & $1.98$\\
\bottomrule
\end{tabular}
\end{table}

The proof of \cref{thm:trade} has three steps. First, $r$ chores of cost $1$ arrive, possibly together with further chores that can be divided equally. Since every good is worth at most $1$, each agent then needs some value of goods beyond what PROP1 on goods requires, and these extra needs add up to more than one good. Second, the next goods are worth almost $1$, with small differences chosen by the adversary, which shift parts of the needs between the agents as in the game below. Third, many goods worth almost $1$ follow, so that each agent must receive a whole number of goods that covers her need. The adversary arranges the needs so that rounding each of them up gives more goods than there are.

The second step uses the following game on a vector $x\in\mathbb R^n$. Fix $\varepsilon>0$, and let $I$ be one of the intervals $(-\varepsilon,0)$ and $(0,\varepsilon)$. In each round, the adversary chooses $h\in I^n$, the algorithm chooses an agent $i$, and $x$ becomes $x+h-nh_ie_i$, where $e_i$ is the $i$-th unit vector. Let $\mathbf 1$ denote the all-ones vector. Call an integer vector $z$ a \emph{target} if $z_1+\dots+z_n=n$ and $z_i\equiv1\pmod n$ for every $i$. By choosing an agent $i$ with the largest $h_i$, the algorithm can keep the sum of the coordinates of $x$ from increasing. Since $x_i>z_i$ can only hold for all $i$ if this sum exceeds $n$, the condition on the sum in the next lemma cannot be weakened.

\begin{lemma}\label{lem:push}
Let $X\subseteq\mathbb R^n$ be a finite set of vectors whose coordinates add up to more than $n$. There exist a positive integer $D$ and a number $\eta>0$ such that, starting from any vector in $X$, the adversary can ensure that after at most $D$ rounds, some target $z$ satisfies $x_i\ge z_i+\eta$ for every $i$.
\end{lemma}

\begin{proof}
Let $\delta>0$ be such that the coordinates of every vector in $X$ add up to at least $n(1+\delta)$. The adversary proceeds in attempts. Let $x$ be the vector at the start of an attempt, and let $\mu$ be the average of its coordinates, where we will see that $\mu\ge1+\delta$.

\emph{The target.} The numbers $(x_i-\mu)/n$ add up to $0$, so their fractional parts add up to an integer, which is at most the number of them that are not integers. Rounding all of them down, and then rounding this many of the non-integers up, gives integers $q_i$ with $\sum_iq_i=0$ and $|q_i-(x_i-\mu)/n|<1$. Then $z_i=1+nq_i$ defines a target, and $w_i=\mu+nq_i-x_i$ satisfies $|w_i|<n$, $\sum_iw_i=0$ and $x_i+w_i=z_i+\mu-1$. If $\mu\ge1+n+\delta$, then $x_i>z_i+\mu-1-n\ge z_i+\delta$ for every $i$, and the adversary has succeeded. Otherwise, the adversary tries to change $x$ by $w$, which would give $x_i=z_i+\mu-1\ge z_i+\delta$ for every $i$.

\emph{The plan.} Let $J=\lceil4n/\varepsilon\rceil$ and $L=nJ$, let $\tau=\pm\frac{\varepsilon}{2n}$ have the sign of the numbers in $I$, and let $t_i=\tau-\frac{w_i}{nJ}$. Since $\frac{|w_i|}{nJ}<\frac1J\le\frac{\varepsilon}{4n}$, every $t_i$ has the sign of $\tau$ and $\frac{\varepsilon}{4n}<|t_i|<\frac{3\varepsilon}{4n}$. The attempt has at most $L$ rounds, and the agent \emph{planned} for round $s$ is the agent $i$ with $i\equiv s\pmod n$. In round $s$ with planned agent $i$, the adversary chooses $h=t_i\mathbf 1+\eta_se_i$, where $\eta_s=\eta_*(2n+1)^{s-L}$ and $\eta_*=\min\{\frac{\delta}{4n},\frac{\varepsilon}{8n}\}$. Since $0<\eta_s\le\frac{\varepsilon}{8n}$, every coordinate of $h$ lies in $I$. If the algorithm chooses the planned agent $i$, then $x$ changes by $t_i(\mathbf 1-ne_i)-(n-1)\eta_se_i$.

\emph{If the algorithm follows the plan.} Since $\sum_it_i=n\tau$ and $nt_i=n\tau-\frac{w_i}{J}$, each block of $n$ rounds with planned agents $1,\dots,n$ changes $x$ by $\sum_it_i(\mathbf 1-ne_i)=\frac wJ$, apart from the terms with $\eta_s$. Hence after $L$ rounds, $x$ has changed by $w$, minus at most $(n-1)\sum_s\eta_s<n\eta_*\le\frac\delta4$ in each coordinate, and $x_i\ge z_i+\mu-1-\frac\delta4\ge z_i+\frac\delta2$ for every $i$.

\emph{If the algorithm deviates.} Suppose that in round $s$, the algorithm chooses an agent other than the planned agent $i$, for the first time in this attempt. In this round, the sum of the coordinates of $x$ changes by $\sum_jh_j-nt_i=\eta_s$, and in each earlier round $s'$ of the attempt, it changed by $-(n-1)\eta_{s'}$. Since $\sum_{s'<s}\eta_{s'}<\frac{\eta_s}{2n}$, the sum has increased by more than $\frac{\eta_s}{2}\ge\frac{\eta_1}{2}$ during the attempt, so $\mu$ has increased by more than $\frac{\eta_1}{2n}$. The adversary then starts a new attempt.

Hence $\mu$ never decreases from one attempt to the next, and it increases by more than $\frac{\eta_1}{2n}$ in every attempt that does not succeed. Since the adversary succeeds once $\mu\ge1+n+\delta$, there are at most $\lceil2n^2/\eta_1\rceil+1$ attempts, each with at most $L$ rounds. These bounds depend only on $n$, $\varepsilon$ and $\delta$, so the lemma holds with $\eta=\frac\delta2$.
\end{proof}

\begin{proof}[Proof of \cref{thm:trade}]
We prove the statement for goods and describe the changes for chores at the end. Fix $\varepsilon\in(0,1)$ and an integer $r$ with $1\le r<n$, and suppose that $n(1-a)+r\max\{0,1-\frac rn-b+a\}>1$. Let $s\ge0$ be an integer, which can be chosen arbitrarily large. The first $r+sn$ items are chores of cost $1$ to every agent; let $u_i$ be the number of them that agent $i$ receives. All later items are goods worth between $1-\varepsilon$ and $1$ to every agent, and every agent's goods have the same total $G$, chosen below. Thus $C_i=r+sn$ and $V_i=G-r-sn$ for every $i$. Since $g_i\le1$ and $c_i\le1$, the two guarantees in the theorem require $G_i(A_i)+a\ge\frac Gn$ and $G_i(A_i)-u_i+b\ge\frac{G-r}{n}-s$, that is,
\begin{equation}\label{eq:need}
nG_i(A_i)-G\ge d_i-n,\quad\text{where }d_i=n\max\big\{1-a,\,1-b+u_i-s-\tfrac rn\big\}.
\end{equation}
Since $d_i$ is a convex function of $u_i$, moving a chore from an agent with $u_i\ge u_j+2$ to agent $j$ does not increase $\sum_id_i$. Hence $\sum_id_i$ is smallest when $r$ agents have $u_i=s+1$ and the others $u_i=s$. In that case, $d_i=n(1-a)+n\max\{0,1-\frac rn-b+a\}$ for the former and $d_i\ge n(1-a)$ for the latter, so in every case, $\sum_id_i\ge n\big(n(1-a)+r\max\{0,1-\frac rn-b+a\}\big)>n$. Let $X$ be the set of vectors $d=(d_1,\dots,d_n)$ over all possible allocations of the chores, and let $D$ and $\eta$ be given by \cref{lem:push} for $X$ and $I=(-\varepsilon,0)$. Let $K=D+1$, let $U=nD+\max\{d_j:d\in X,\,j\in\{1,\dots,n\}\}$, and choose $N\equiv-1\pmod n$ so large that $Q=N-D$ satisfies $Q\ge\frac K\varepsilon$ and $Q>\frac{n(D+U)K}{\eta}$. There are $N$ goods, and $G=N-K$.

\emph{The first $D$ goods.} These goods follow \cref{lem:push}, starting from the vector $x=d$ given by the allocation of the chores: when the adversary of the lemma chooses $h$, the next good is worth $1+h_j$ to each agent $j$, and the agent chosen in the game is its recipient. Once the lemma guarantees success, the remaining goods among the first $D$ are worth $1$ to every agent, as for $h=0$, which does not change $x$. Let $\Delta_j$ be the sum of $h_j$ over the first $D$ goods, and $p_j$ the same sum over those of them that $j$ receives. Then $x_j=d_j+\Delta_j-np_j$ at the end, and for some target $z$, every agent $j$ satisfies $d_j+\Delta_j-np_j\ge z_j+\eta$. Since $\Delta_j\le0$ and $p_j\ge-D$, we have $z_j<d_j+nD\le U$ for every $j$, and as $z_1+\dots+z_n=n$, also $|n-z_j|\le nU$.

\emph{The remaining goods.} Each of the remaining $Q$ goods is worth $y_j=1-\frac{K+\Delta_j}{Q}$ to agent $j$. Since $-D<\Delta_j\le0$, we have $0<K+\Delta_j\le K$, so $1-\varepsilon\le y_j<1$, and agent $j$'s goods are worth $D+\Delta_j+Qy_j=N-K=G$ in total.

\emph{Counting goods.} Let $k_i$ be the number of goods that agent $i$ receives, and $\ell_i$ the number of them among the first $D$. Then $G_i(A_i)=\ell_i+p_i+(k_i-\ell_i)y_i$. Writing $N-n\ell_i=Q+(D-n\ell_i)$ and using $1-y_i=\frac{K+\Delta_i}{Q}$, we obtain
\[
nG_i(A_i)-G=(nk_i-N)y_i-(N-n\ell_i)(1-y_i)+np_i+K=(nk_i-N)y_i-\Delta_i+np_i-E_i,
\]
where $E_i=\frac{(D-n\ell_i)(K+\Delta_i)}{Q}$ satisfies $|E_i|\le\frac{nDK}{Q}$. By \eqref{eq:need} and $d_i+\Delta_i-np_i\ge z_i+\eta$, we get $(nk_i-N)y_i\ge d_i+\Delta_i-np_i-n+E_i\ge z_i-n+\eta-\frac{nDK}{Q}$. If $nk_i-N\le z_i-n$, then multiplying by $y_i>0$ gives $(nk_i-N)y_i\le z_i-n+(n-z_i)(1-y_i)\le z_i-n+\frac{nUK}{Q}$, and together with the previous inequality, $\eta\le\frac{n(D+U)K}{Q}$, contrary to the choice of $N$. Hence $nk_i-N>z_i-n$. Both sides are congruent to $1$ modulo $n$, as $N\equiv-1\pmod n$, so $nk_i-N\ge z_i$. Summing over all agents gives $0=n\sum_ik_i-nN\ge\sum_iz_i=n$, a contradiction. Thus, some agent violates \eqref{eq:need}, and hence one of the two guarantees.

\emph{Chores.} Exchange the roles of goods and chores. The first $n-r+sn$ items are goods worth $1$ to every agent, and with $u_i$ the number of them that agent $i$ receives, \eqref{eq:need} becomes $C-nC_i(A_i)\ge d_i-n$ with $d_i=n\max\{1-a,1-b+s+\frac{n-r}{n}-u_i\}$, where $C$ is the common chores total; $\sum_id_i$ is smallest when $n-r$ agents receive $s+1$ goods each and the others $s$. Then $N$ chores follow, where $N\equiv1\pmod n$. For the first $D$ of them, we use \cref{lem:push} with $I=(0,\varepsilon)$, and a move $h$ gives a chore of cost $1-h_j$ to each agent $j$; the remaining chores cost $1-\frac{K-\Delta_j}{Q}$ to agent $j$. The same calculation, with $N-nk_i$ in place of $nk_i-N$ and $K-\Delta_i$ in place of $K+\Delta_i$, gives $N-nk_i\ge z_i$ for every $i$, and summing gives the same contradiction.
\end{proof}

\section{Proofs for Section~\ref{sec:freq}}\label{app:freq}

The algorithmic part of \cref{thm:freq} follows from the next theorem, which guarantees slightly more than PROP1.

\begin{theorem}\label{thm:freq-exact}
There exists an online algorithm that, given frequency predictions, returns an allocation in which every agent $i$ satisfies $G_i(A_i)+\frac{n-1}{n}g_i\ge\frac{G_i}{n}$, $C_i(A_i)-\frac{n-1}{n}c_i\le\frac{C_i}{n}$ and $v_i(A_i)+\frac{n-1}{n}\max\{g_i,c_i\}\ge\frac{V_i}{n}$. For two agents, it is EF1 for mixed manna, on goods and on chores.
\end{theorem}

By \cref{thm:trade} with $a=\frac{n-1}n$ and $r=1$, totals do not suffice for the first and the third inequality together, for any number of agents.

\paragraph{Implementing allocations of the ordered instance.} With frequency predictions, let $m$ be the number of items, and for each agent $i$, let her predicted values in decreasing order be her values for items $1,\dots,m$ of the \emph{ordered instance}. Every allocation $B$ of the ordered instance corresponds to a picking sequence \citep{BouveretLa11}, in which turn $t$ belongs to the agent who receives item $t$. \citet[Algorithm~2]{NeohPeTe26} implemented a picking sequence online: when an item arrives, the algorithm simulates the remaining picking sequence on the arriving item, with its true values, and on hypothetical items for the items still to come, with the remaining predicted values in decreasing order. It then gives the arriving item to the agent whose turn picks it, where ties are broken in favor of the arriving item. Since all agents order the hypothetical items in the same way, turn $t$ picks the $t$-th hypothetical item unless its agent prefers the arriving one, so each arrival takes $O(nm)$ time. \citet[Lemma~2.2]{NeohTe26freq} showed that for goods, the final allocation $A$ admits, for every agent $i$, a one-to-one map from $A_i$ onto $B_i$ such that each item of $A_i$ is worth at least as much to $i$ as its image in the ordered instance.

The same conclusion holds for values of any sign, since for each agent, we can add a constant to all her values that makes them positive. This changes neither her ordering of the items nor any simulated pick, so we can apply the result for goods to the shifted values and then subtract the constant from both sides of each comparison.

\begin{lemma}\label{lem:transfer}
Let $A$ and $B$ be as above, fix an agent $i$, and let $a,b\in[0,1]$. Then $G_i(A_i)+a\,g_i(A)\ge G_i(B_i)+a\,g_i(B)$ and $C_i(A_i)-b\,c_i(A)\le C_i(B_i)-b\,c_i(B)$, where $g_i(\cdot)$ and $c_i(\cdot)$ denote $g_i$ and $c_i$ in the respective allocation, and $B$ is evaluated in the ordered instance.
\end{lemma}

\begin{proof}
Agent $i$'s values of all items form the same multiset in both instances. For $t>0$, let $N(t)$ be the number of items worth more than $t$ to $i$, and $p_A(t)$ and $p_B(t)$ the number of those in $A_i$ and in $B_i$. The one-to-one map gives $p_A(t)\ge p_B(t)$. Moreover, $G_i(A_i)=\int_0^\infty p_A(t)\,dt$, and $g_i(A)=\int_0^\infty[N(t)>p_A(t)]\,dt$, where $[\cdot]$ is $1$ if the condition holds and $0$ otherwise, and similarly for $B$. Hence $G_i(A_i)+a\,g_i(A)$ is the integral of $p_A(t)+a[N(t)>p_A(t)]$, which is nondecreasing in $p_A(t)$ because $a\le1$. This proves the first inequality. For the second, let $q_A(t)$ and $q_B(t)$ be the numbers of items in $A_i$ and in $B_i$ that are worth less than $-t$ to $i$. The map gives $q_A(t)\le q_B(t)$, and $C_i(A_i)-b\,c_i(A)$ is the integral of $q_A(t)-b[q_A(t)\ge1]$, which is nondecreasing in $q_A(t)$ because $b\le1$.
\end{proof}

\paragraph{Double round-robin.} The following variant of the double round-robin algorithm of \citet{AzizCaIg22}, similar to the modified double round-robin algorithm of \citet{AleksandrovWa20mm}, works for any instance with known items. First, every item that some agent values at $0$ and no agent values positively goes to such an agent. Next, the items that are chores for every agent are picked in rounds in the order $1,2,\dots,n$, each agent taking a least costly remaining one. Before this, fewer than $n$ dummy items worth $0$ to everyone are added so that the number of picks is a multiple of $n$. These dummy items are picked first and discarded afterwards. Finally, the remaining items, each of which some agent values positively, are picked in rounds in the order $n,n-1,\dots,1$: each agent takes a most valuable remaining item if she values it positively, and otherwise skips her turn.

\begin{lemma}\label{lem:drr}
The double round-robin allocation $B$ is EF1, EF1 on goods and EF1 on chores. Moreover, every agent $i$ satisfies $nG_i(B_i)+(n-i)g_i\ge G_i$ and $nC_i(B_i)-(i-1)c_i\le C_i$, where $g_i$ and $c_i$ refer to $B$.
\end{lemma}

\begin{proof}
We use the standard pairing argument for round-robin \citep{CaragiannisKuMo19,AzizCaIg22}. An agent receives items that are goods for her only in the last stage, chores for her only in the second stage, and in the first stage only items that she values at $0$. Items of the first stage are worth at most $0$ to every agent. Fix agents $i$ and $j$.

\emph{If $i<j$.} In each round of the second stage, $i$ picks before $j$, and every agent picks the same number of times. Pairing each pick of $i$ with the pick of $j$ in the same round shows that $i$'s chores cost her at most what $j$'s chores of the second stage cost her, so $C_i(B_i)\le C_i(B_j)$. In the last stage, $j$ picks before $i$. Pairing each pick of $j$ except her first with the preceding pick of $i$ shows that $i$'s goods in $B_i$ are worth at least her goods in $B_j$ minus the value of $j$'s first pick, so $G_i(B_i)+g_i\ge G_i(B_j)$. If $i$ skips a turn, no item that she values positively remains, so the later picks of $j$ do not matter to her.

\emph{If $i>j$.} Now $i$ picks before $j$ in the last stage, which gives $G_i(B_i)\ge G_i(B_j)$, and after $j$ in the second stage. Since $i$ always takes a least costly remaining chore, her last chore is a most costly one. Pairing each other pick of $i$ with the pick of $j$ in the next round, which is not a dummy item, gives $C_i(B_i)-c_i\le C_i(B_j)$.

In both cases, $i$ is EF1 on goods and on chores toward $j$. She is also EF1 for mixed manna: since $v_i(B_i)-v_i(B_j)=\big(G_i(B_i)-G_i(B_j)\big)+\big(C_i(B_j)-C_i(B_i)\big)$, removing $j$'s first pick of the last stage if it is a good of $i$ (when $i<j$), or $i$'s last chore (when $i>j$), eliminates her envy. Summing the comparisons of $i$ with all other agents, the goods side gives $nG_i(B_i)+(n-i)g_i\ge G_i$ and the chores side gives $nC_i(B_i)-(i-1)c_i\le C_i$.
\end{proof}

\begin{proof}[Proof of \cref{thm:freq-exact}]
Let $B$ be the double round-robin allocation of the ordered instance, and implement it online as above. By \cref{lem:drr,lem:transfer} with $a=\frac{n-i}{n}$ and $b=\frac{i-1}{n}$, agent $i$ satisfies $G_i(A_i)+\frac{n-i}{n}g_i\ge\frac{G_i}{n}$ and $C_i(A_i)-\frac{i-1}{n}c_i\le\frac{C_i}{n}$. Since both $\frac{n-i}{n}$ and $\frac{i-1}{n}$ are at most $\frac{n-1}{n}$, this gives the first two inequalities, and subtracting the second from the first gives $v_i(A_i)+\frac{n-i}{n}g_i+\frac{i-1}{n}c_i\ge\frac{V_i}{n}$, which implies the third, as $\frac{n-i}{n}+\frac{i-1}{n}=\frac{n-1}{n}$. For two agents, agent~$1$ has $C_1(A_1)\le\frac{C_1}{2}$, so she is envy-free on chores, and $G_1(A_1)+\frac12g_1\ge\frac{G_1}2$, which is EF1 on goods by \cref{lem:two}; together, these give $2v_1(A_1)+g_1\ge V_1$, which is EF1. Agent~$2$ is symmetric.
\end{proof}

The double round-robin allocation can be computed by checking all remaining items at each turn, so the entire algorithm takes $O(nm^2)$ time.

\paragraph{EF1 for three or more agents.} We now prove the impossibility results in \cref{thm:freq}.

\begin{proof}[Proof of \cref{thm:freq}, impossibility]
\emph{EF1 on chores.} Let $n\ge3$ and $H=n+3$. Every agent's multiset consists of $H$, $n-2$ copies of $-1$, and $-2$ and $-3$, so there are one good and $n$ chores. If some agent holds two or more chores and another agent holds none, the first agent violates EF1 on chores up to any factor, since her chores minus the most costly one cost her more than $0$ while the other bundle contains none of her chores. Hence every agent receives exactly one chore. In that case, consider an agent $i$ other than the recipient $a$ of the good, let $x$ be the cost of her chore to her, and $y$ the cost of $a$'s chore to her. Her bundle is worth $-x$ and $a$'s bundle $H-y$ to her, and the largest item that she may remove is the good, since $H>3$. Therefore, she is EF1 toward $a$ if and only if $x\le y$.

The good arrives first, followed by a chore of cost $2$ to every agent. Let $r$ be the recipient of this chore. If $r=a$, chores of costs $1$ and $3$ to every agent follow, and then $n-3$ chores of cost $1$. The agent who takes the chore of cost $3$ then has $x=3>2=y$. If $r\ne a$, a chore $p$ with cost $3$ to $r$ and $1$ to every other agent follows, then a chore $q$ with cost $1$ to $r$ and $3$ to every other agent, and then $n-3$ chores of cost $1$, so every agent's multiset is as announced. If $a$ takes $p$, the recipient of $q$, who is neither $a$ nor $r$, has $x=3>1=y$. If $a$ takes another chore, $r$ has $x=2>1=y$.

\emph{EF1 on goods.} Every agent's multiset consists of $n-1$ copies of $-3$, and $1$, $2$ and $n-2$ copies of $3$, so there are $n-1$ chores and $n$ goods, and EF1 on goods up to any factor forces every agent to receive exactly one good. The chores arrive first, each with cost $3$ to every agent. If some agent receives two or more of them, the goods arrive with the same value to every agent, and at least two agents have no chore. The bundle of an agent without a chore is worth at least $1$ to an agent with two chores, whose own bundle is worth at most $3-6=-3$, while every item that she may remove is worth at most $3$ in absolute value, so she is not EF1. Otherwise, exactly one agent $a$ has no chore. A good worth $2$ to every agent arrives. Let $r$ be its recipient. If $r=a$, a good worth $1$ and $n-2$ goods worth $3$ follow, all with the same value to every agent. The recipient of the good worth $1$ has a chore and values her bundle at $-2$ and $a$'s at $2$, and removing her chore or $a$'s good leaves envy. If $r\neq a$, a good $p$ worth $1$ to $r$ and $3$ to every other agent follows, then a good $q$ worth $3$ to $r$ and $1$ to every other agent, and then $n-3$ goods worth $3$ to every agent. If $a$ takes $p$, the recipient of $q$, who is neither $a$ nor $r$, values her bundle at $1-3$ and $a$'s at $3$. If $a$ takes another good, $r$ values her bundle at $2-3$ and $a$'s at $3$. In both cases, removing her chore or $a$'s good leaves envy.

Offline, allocations that are EF1 and EF1 on goods and on chores exist by \cref{lem:drr}.
\end{proof}

\end{document}